\documentclass{aa}  
\usepackage{overpic}
\usepackage{graphicx}
\usepackage{txfonts}
\usepackage{lipsum}
\usepackage{booktabs}
\usepackage{subcaption}         
\usepackage{lscape}             
\usepackage{placeins}           

\usepackage[colorlinks=true, linkcolor=blue, citecolor=blue, urlcolor=blue]{hyperref}

\newcommand{\citetco}[1]{\citetalias{#1} (\citeyear{#1})}
\newcommand{\citepco}[1]{(\citetalias{#1} \citeyear{#1})}
\defcitealias{Sarrouh2025}{Sarrouh \& Asada et al.}
\begin{document}

   \title{Do little red dots evolve into little blue dots?\\ On the hunt for transitioning objects}

\titlerunning{Do little red dots evolve into little blue dots?}
%
%
%

      \author{Rosa M. Mérida\inst{1}\corrauth{Rosa.MeridaGonzalez@smu.ca}
        \and Marcin Sawicki\inst{1,2} \and Maru\v{s}a Brada\v{c}\inst{3,4} \and Kartheik G. Iyer\inst{5} \and Nicholas S. Martis\inst{3} \and Adam Muzzin\inst{6} \and\\ Ga\"el Noirot\inst{7} \and Gregor Rihtar\v{s}i\v{c}\inst{8} \and Chris J. Willott\inst{2} \and Jacqueline Antwi-Danso\inst{9} \and Gaia Gaspar\inst{1,10} \and Anishya Harshan\inst{11,12} \and Jon Jude\v{z}\inst{3} \and Vladan Markov\inst{3} \and Maya Merchant\inst{6} \and Visal Sok\inst{13}
        }

   \institute{  
            Institute for Computational Astrophysics and Department of Astronomy and Physics, Saint Mary's University, 923 Robie Street, Halifax, NS B3H 3C3, Canada \and National Research Council of Canada, Herzberg Astronomy \& Astrophysics Research Centre, 5071 West Saanich Road, Victoria, BC, V9E 2E7, Canada \and University of Ljubljana, Faculty of Mathematics and Physics, Jadranska ulica 19, SI-1000 Ljubljana, Slovenia \and Department of Physics and Astronomy, University of California Davis, 1 Shields Avenue, Davis, CA 95616, USA \and Columbia Astrophysics Laboratory, Columbia University, 550 West 120th Street, New York, NY 10027, USA \and Department of Physics and Astronomy, York University, 4700 Keele St. Toronto, Ontario, M3J 1P3, Canada \and Space Telescope Science Institute, 3700 San Martin Drive, Baltimore, Maryland 21218, USA \and European Space Agency (ESA), European Space Research and Technology Centre (ESTEC), Keplerlaan 1, 2201 AZ Noordwijk, The Netherlands  \and David A. Dunlap Department of Astronomy and Astrophysics, University of Toronto, 50 St. George Street, Toronto, Ontario, M5S 3H4, Canada \and Observatorio Astronómico de Córdoba, Universidad Nacional de Córdoba, Laprida 854, X5000, Córdoba, Argentina \and Kavli Institute for Cosmology, University of Cambridge, Madingley Road, Cambridge, CB3 0HA, United Kingdom \and Cavendish Laboratory - Astrophysics Group, University of Cambridge, 19 JJ Thomson Avenue, Cambridge, CB3 0HE, United Kingdom \and Department of Astrophysical and Planetary Sciences, University of Colorado, 2000 Colorado Ave, Boulder, CO 80309, USA
            }

   \date{Received September 30, 20XX}

 
  \abstract
  {The discovery of little blue dots (LBDs) adds another layer of complexity to the ongoing debate surrounding the physical nature of little red dots (LRDs). Both populations share their compactness, X-ray and radio weakness, and blue UV continua, but LBDs lack the characteristic red optical slopes of LRDs. Their similarities raise the question of whether these populations are physically connected. Within the black hole star (BH*) scenario, LBDs would represent a later evolutionary stage of LRDs, emerging as the column density of the gaseous envelope decreases and the underlying accretion disk becomes progressively exposed. This scenario predicts the existence of transitional objects (tLRDs) with characteristic blackbody-like continua, temperatures evolving from $\sim6,000$ to $16,000$~K, and lifetimes potentially comparable to those of LRDs. This suggests that tLRDs could be as numerous as LRDs under comparable selection completeness. To test this evolutionary scenario, we conduct a search for such missing-link objects. However, we identify only three tLRD candidates in the spectroscopic DAWN JWST Archive, spanning a redshift range of $2<z<5$. We also develop a photometric diagnostic to identify further candidates, although its effectiveness is severely limited by degeneracies with galaxies exhibiting Balmer breaks and quiescent galaxies. Remarkably, all three spectroscopically identified candidates exhibit significant X-ray emission, and two show substantially higher dust masses than those typically inferred for LRDs. Their low number density and contrasting physical properties question whether LRDs evolve into LBDs through such a transitional phase.}


   \maketitle
  \nolinenumbers

\section{Introduction}
\label{sec:intro}

Few populations have challenged our understanding of galaxy–black hole (BH) coevolution as persistently as little red dots (LRDs; \citealt{Labbe2023,Perez-Gonzalez2023,Barro2024,Greene2024,Matthee2023}). On the one hand, the physical mechanisms responsible for their characteristic V-shaped spectral energy distributions (SEDs), extreme compactness, X-ray weakness, and apparent lack of a dusty torus and radio emission \citep[e.g.,][]{Ananna2024,Casey2024,Kokorev2024,Perez-Gonzalez2024,Williams2024,Akins2025,Hviding2025,Kocevski2024,Labbe2025,Maiolino2025,Perger2024,Setton2025} remain a matter of intense debate. On the other hand, their subsequent evolution and their potential connection to the broader galaxy population \citep[e.g.,][]{Ma2025,Ma2026c,Kapoor2026,Loiacono2026,Zhang2026,Zhuang2025} raise the question of whether LRDs represent a transient evolutionary phase or an exotic population mostly confined to the early Universe. Remarkably, the identification of a population of compact Type I AGN, now known as Little blue dots (LBDs; \citealt{Asada2026,Barrufet2026,Brazzini2026,Geris2026,Scholtz2026}), sharing the UV slopes and X-ray and radio weakness of LRDs but exhibiting much shallower optical slopes, further complicates this picture. Do LRDs and LBDs trace an evolutionary pathway towards classical active galaxies? Are they manifestations of the same physical configuration? Or do they represent fundamentally distinct populations? Models attempting to explain the nature of LRDs must now also account for their possible connection to LBDs.

One of the leading scenarios proposed to explain the nature of LRDs is the BH star (BH*) or BH envelope (BHE) framework \citep{Inayoshi2024,Ji2025,Naidu2025}. In this framework, LRDs host accreting BHs whose radiation is reprocessed by a dense envelope or cocoon of neutral gas (${n_H \sim 10^{9-11}\,\mathrm{cm}^{-3}}$, $N_H \sim 10^{24-26}\,\mathrm{cm}^{-2}$). The gas envelope behaves as a photosphere near the Hayashi limit, with temperatures of $\sim 5,000-7,000$ K (e.g., \citealt{Inayoshi2024}, \citealt{Kido2025}, \citealt{Inayoshic}).  While early implementations of the BH* model considered envelopes with near-unity covering factors, more recent variations have explored partially open geometries (see \citealt{Ando2026,Naidu2026,Sneppen2026b}), potentially allowing ultraviolet (UV) radiation powered by the active galactic nuclei (AGN) to escape \citep{Labbe2024environment,Tang2025,Tang2026,Treiber2025,Tripodi2025,Cai2026,Merida2026b,Sok2026,Sneppen2026d}.

In the BH* scenario, LRDs and LBDs may represent successive phases of early galaxy--BH coevolution. LRDs would correspond to gas-enshrouded configurations in which radiation from the central engine is reprocessed by the surrounding envelope, producing their characteristic red optical continua and, in some cases, extreme breaks at the Balmer limit (e.g., The Cliff, \citealt{deGraaf2025}; MoM-BH*-1, \citealt{Naidu2025}; CAPERS-LRD-z9, \citealt{Taylor2025}). As the envelope dissipates or its gas column density decreases, the central engine becomes progressively exposed, potentially giving rise to an LBD-like SED \citep{Mascia2026,Sneppen2026c}.

\citet{Merida2025_stingray} proposed an interpretation of the LRD--LBD transition within the BH* framework in which galaxy-galaxy interactions trigger a central starburst capable of dispersing the envelope gas reservoir \citep{Inayoshic}, leading to the disappearance of the red optical continuum (i.e., an LBD). In this context, transitional LRDs (tLRDs) would then be identified as compact objects retaining blue UV slopes and optical slopes closer to those of LRDs than LBDs (see also \citealt{Asada2026}). However, \citet{Sun2026} showed that similar spectral properties can also arise from variations in the relative contributions of the LRD BH envelope--stellar emission, with a larger stellar contribution producing a bluer optical continuum (see also \citealt{Merida2026b}).

An alternative path for the LRD--LBD transition is discussed in \cite{Wang2026b}. According to their interpretation of the BH* model, as the gas supply declines, due to stellar activity and feedback, the envelope undergoes Kelvin-Helmholtz contraction \citep{Kippenhahn2012} and heats up, progressively exposing the accretion disk and giving rise to an LBD-like SED. This contraction of the gaseous envelope produces an intermediate phase characterized by a tLRD whose continuum is dominated by a ${\sim6,000 - 16,000}$~K blackbody (BB), resembling the SED of the $z=1.715$ Blackbody Quasar and Radio Source (BBQSORS) presented in \cite{Zhong2026}. As the envelope contracts and heats up, the peak of the thermal continuum shifts towards shorter wavelengths, modifying the rest-frame UV and optical slopes and producing a characteristic excursion in the $\beta_{\rm UV}$--$\beta_{\rm opt}$ plane (i.e., rest-frame UV vs. optical slopes). The predicted duration of this transition ranges from $\sim5$ to 50 Myr, depending on the interplay between the gas supply and BH feedback. Crucially, this predicted excursion does not correspond to a gradual change from red to blue optical slopes, but to a distinct continuum shape that could allow tLRDs to be clearly identified with respect to LRDs and LBDs. 

However, rather than forming an evolutionary sequence, LRDs and LBDs could be linked by invoking viewing-angle effects. In the super-Eddington Unification Model \citep{Madau2026,Madau2026b} LRDs and LBDs host a supermassive BH accreting at a super-Eddington rate. Under these conditions, the accretion flow becomes geometrically thick, making the observed properties strongly dependent on orientation. At low inclinations, radiation from the central engine escapes through the polar funnel, producing an LBD-like appearance. At higher inclinations, self-shadowing by the geometrically thick disk results in an LRD-like SED. In this scenario, LRDs and LBDs would not therefore represent different stages of an evolutionary sequence, but rather different observational manifestations of the same anisotropic physical configuration. 

This model provides a natural explanation for UV leaks from the central engine and offers a possible interpretation for the presence of polarized optical continuum and H$\alpha$ emission \citep{DEugenio2026b,Madau2026c} as seen in the local LRD \textit{The Egg}/LORD (\citealt{Ji2025b,RLin2025}). Additionally \citet{Madau2026d} was able to reproduce the different Balmer-line widths, exponential-like wings, and Balmer decrement of this local analog without invoking electron scattering (see also \citealt{Madau2026e}).

However, the super-Eddington Unification Model faces some observational challenges. \cite{Rodriguez2026} reported a radio detection of The Egg (see also \citealt{Tao2026}), contrasting with the radio weakness generally observed among high-$z$ LRDs. Furthermore, \citet{Barrufet2026} found that LRDs exhibit lower H$\alpha$ equivalent widths than LBDs despite having higher H$\alpha$ luminosities, a difference that may be difficult to reconcile with a purely orientation-driven scenario. Combined with the lower [O\,III]/H$\beta$ ratios measured in their LRD sample, these findings could favor a gas-enshrouded origin for LRDs and LBDs. 

Nevertheless, the BH* interpretation also faces its own challenges. The object BBQSORS, proposed to be an example of a tLRD in this gas-enshrouded scenario, emits in both X-rays and radio, despite the medium being optically thick in the modeling of \cite{Wang2026b}, and LRDs and LBDs being widely X-ray and radio-weak.
As a result, distinguishing between these scenarios, in which the LRD--LBD connection arises either from an evolutionary sequence or from viewing-angle effects, requires testing multiple observational predictions and interpreting the results collectively. 

In this work, we investigate one such prediction from the BH* scenario by searching for transitional tLRDs following the evolutionary pathway presented in \citet{Wang2026b}. Not only would finding tLRDs be key to testing the LRD--LBD evolutionary channel, but their abundance relative to the LRD population could also provide constraints on the relative durations of the LRD and tLRD phases and, consequently, on the strength of the BH feedback. According to \citet{Wang2026b}, stronger feedback can produce longer LRD and tLRD phases, of potentially comparable duration. Conversely, weak feedback can shorten the LRD phase and lead to a rapid transition towards an LBD, making the intermediate phase more difficult to identify observationally. In the latter case, even assuming high selection completeness, the absence of a detectable population of tLRDs would not necessarily rule out the proposed evolutionary pathway, thereby limiting the discriminating power of this observational test.

This paper is structured as follows. We look for spectroscopic tLRD candidates in Sect.~\ref{sec:spec_sel}. Section~\ref{sec:phot_sel} provides a photometric-based selection for the identification of additional tLRD candidates. In Sect.~\ref{sec:test} we test the ability of photometry to assess the nature of our candidates.
In Sect.~\ref{sec:results}, we discuss our findings on the properties of our tLRD candidates and the tLRD number counts, and provide possible interpretations in the context of the BH* and other scenarios. Finally, Sect.~\ref{sec:conclusions} summarizes our main results and conclusions.
Throughout this paper, we assumed $\Omega_\mathrm{M,0}=0.3$, $\Omega_{\Lambda,0}=0.7$, and H$_0=70$ km s$^{-1}$ Mpc$^{-1}$, and used AB magnitudes \citep{Oke1983}. Stellar mass ($M_\star$) and star formation rate (SFR) estimates assumed a \citet{Chabrier2003} initial mass function.

\section{Spectroscopic tLRD candidates}
\label{sec:spec_sel}

In this section, we search for spectroscopic tLRD candidates based on the observational signatures expected during the contraction and heating of the gaseous envelope in the evolutionary scenario proposed by \citet{Wang2026b}. Our selection combines spectroscopic and morphological criteria with continuum modeling to identify sources exhibiting the characteristic hot BB-like continuum shape.

\subsection{Sample}
The spectroscopic sample used in this work is based on archival James Webb Space Telescope (JWST; \citealt{Gardner2023})  Near
Infrared Spectrograph (NIRSpec; \citealt{Jakobsen2022}) data observed with PRISM (i.e., $0.6-5.3\,\mu$m spectral coverage), using the micro-shutter assembly (MSA). The data were obtained from version four of the DAWN JWST Archive (DJA; \citealt{Brammer2025}). We selected \texttt{grade=3} sources (i.e., sources with the highest spectral quality flag based on visual inspection) and imposed no cut on the signal-to-noise ratio (S/N). This resulted in a parent sample of 37,290 NIRSpec spectra at $0.1 < z < 11$.

\subsection{Selection}

The selection was motivated by the predictions of \cite{Wang2026b} and the spectral properties of BBQSORS, proposed as a tLRD candidate in \cite{Wang2026b}. In this framework, tLRDs exhibit a positive UV continuum slope ($F_\lambda\propto\lambda^\beta$), in contrast to LRDs and LBDs, followed by a negative optical slope. The transition between these two regimes is not expected to occur at the Balmer limit, as observed in LRDs, but rather near the peak of a hot blackbody (BB) spectrum. For BBQSORS, this BB spectrum shows a characteristic peak temperature of $\sim10^4$~K, but a wide span of temperatures is predicted during this transitional phase. It can reach up to $\sim16,000$~K in the low-BH-feedback regime explored in Fig.~6 of \citet{Wang2026b}. However, at such high temperatures, the BB contribution to the SED becomes much less pronounced, making the resulting SED difficult to distinguish from that of an LBD. We therefore caution that, if they exist, these hot transitional stages may be difficult to identify through observations. In this work, we restricted our search to BBQSORS-like objects, i.e., stages corresponding to a BB-like component of $T\lesssim10^4$~K.

As with LRDs and LBDs, we assumed that tLRDs also exhibit broad Balmer emission lines. However, we note that \citet{Wang2026b} do not explicitly discuss how the emission-line properties are expected to evolve throughout this transitional phase. We performed an initial spectroscopic screening to identify sources exhibiting broad Balmer emission, following the procedure described in \citealt{Merida2026b}, which is based on measuring the full widths at half maximum of the lines and setting a 1,000 km/s threshold. We then required a continuum turnover characterized by a rising leftward slope and a declining rightward slope. 

To account for the expected evolution of the BB temperature as the gas envelope contracts, shifting the thermal peak from the rest-frame optical ($T\sim5,000$ K) towards the UV, we explored turnover wavelengths corresponding to temperatures between 6,000 and 10,000 K in steps of 500 K (i.e., spanning $\lambda_{\rm BB,\,peak}\sim2,900-4,830$~\AA\, using the Wien law). We masked the main emission lines and then, for each turnover wavelength, fitted two power laws to the continuum in log-log space, over two adjacent 500~\AA\, windows. Sources were selected if they exhibited a positive slope on the blue side and a negative slope on the red side of the turnover wavelengths for at least one temperature. In addition, we required a median continuum S/N~$\geq2$ per spectral pixel in both windows. This initial selection yielded a sample of 2,267 galaxies spanning $0.3<z<8.6$.

We also assumed that tLRDs are compact sources, like LRDs and LBDs. To remove non-compact galaxies, we used the flux in the $F444W$ band of the Near Infrared Camera (NIRCam; \citealt{Rieke2023}), imposing $f_{0.5"}/f_{0.3"}<1.7$, with $f$ being the flux in this band measured in 0.5\arcsec\, and 0.3\arcsec\, diameter apertures, respectively \citep{Kokorev2024,Merida2026b}. For this purpose, we used JWST/NIRCam image mosaics from the DJA (version seven; pixel scale of 0.04\arcsec) when available; otherwise, we relied on the image repositories of the surveys listed in Table~\ref{tab:surveys} in Appendix~\ref{app0}. We performed background subtraction using \texttt{photutils} \citep{Bradley2016} when background-subtracted images were not provided.
NIRCam coverage in these surveys was available for 2,027/2,267 sources in the sample, of which 1,506 passed the compactness screening.

At this stage, further screening is required, as Balmer break galaxies (BBGs), some LRDs, star-forming galaxies exhibiting prominent blends of nebular emission lines in the vicinity of the Balmer break, and evolved quiescent galaxies can mimic the targeted slope change at these wavelengths. Moreover, since this initial selection does not impose a statistical significance threshold on the fitted slopes, small continuum fluctuations can lead to spurious candidates. 
To identify and remove potential contaminants, we fitted the spectra using \texttt{Bagpipes} \citep{Carnall2018}. Following the approach of \cite{Merida2026,Merida2026b}, we modified the code to incorporate a BB component resembling the continuum of BBQSORS. For the stellar model, we adopted a nonparametric star formation history (SFH) using the \texttt{continuity} mode \citep{Leja2019}. We assumed a Small Magellanic Cloud (SMC; \citealt{Gordon2003}) dust attenuation law, following \citet{Wang2026b}, which is applied to both stellar and nebular components.
The AGN was modeled as a broken power law, with $\alpha_\lambda$ and $\beta_\lambda$ controlling the UV and optical slopes, respectively, and \texttt{f5100A} setting the flux at 5,100~\AA. The strength of the Balmer emission lines is set via \texttt{hanorm}, whose widths were fixed to the H$\alpha$ line width measured from each spectrum. We modified the AGN module to incorporate broad components for the Paschen series as well. In addition to accounting for the broad emission lines, the inclusion of an AGN component allows for possible AGN contributions to the rest-frame UV continuum, which is sometimes necessary to reproduce the UV emission of some LRDs within the BH* framework \citep{Merida2026b}.
Given that the physical origin of emission lines in LRDs and LBDs remains uncertain \citep{Asada2026,Madau2026e,Modelevsky2026,Rusakov2025,Scholtz2026,Sok2026}, we decided to focus on fitting the continuum and masked the main narrow emission lines.

To assess the nature of the candidates, we performed two fits for each object: one including stellar, nebular, and AGN components, and another incorporating an additional BB component. The priors adopted for both \texttt{Bagpipes} runs are provided in Appendix~\ref{app1}. Examples of galaxies discarded at this stage of the selection are displayed in Appendix~\ref{app1b}. We computed the reduced chi-squared values ($\chi^2_\nu$), the Bayesian information criterion (BIC), and the fractional contribution of the BB component to the total model. We selected those objects for which the inclusion of the BB component yielded lower $\chi^2_\nu$ and BIC values while showing a fractional BB contribution $>30$\%. This last criterion removes cases where the BB component was negligible in the fit. This selection yielded a sample of 71 galaxies.

However, there are instances where the BB component is included as a cold BB component at longer wavelengths in order to reproduce fluctuations in the optical continuum. Sometimes it is included to reduce the stellar/AGN contribution to the fit at specific wavelengths. In other cases, improvements reported by the $\chi^2_\nu$ and BIC statistics and residuals provide a degenerate scenario in which solutions that do not invoke a blackbody component could also be valid. Consequently, visual inspection of the fits and their residuals for these 71 sources remains necessary until we can fit the SEDs of these objects more accurately. 

We therefore visually inspected the fit residuals and focused on cases in which the inclusion of a hot ($>5,000$~K) BB component improved the continuum fit with respect to a BB-less solution. This procedure resulted in a final sample of three tLRD candidates. Given the limited exploration of this potential tLRD population to date, this work is intended as a pilot study aimed at investigating the feasibility of identifying such objects, rather than establishing a complete census of the population. We acknowledge that additional potential candidates may have been overlooked owing to the limitations of our current approach.

\subsection{Properties of the three tLRD candidates}

\begin{figure*}[!htp]
\centering
\sidecaption
        \parbox{0.48\textwidth}{
    \includegraphics[width=\linewidth]{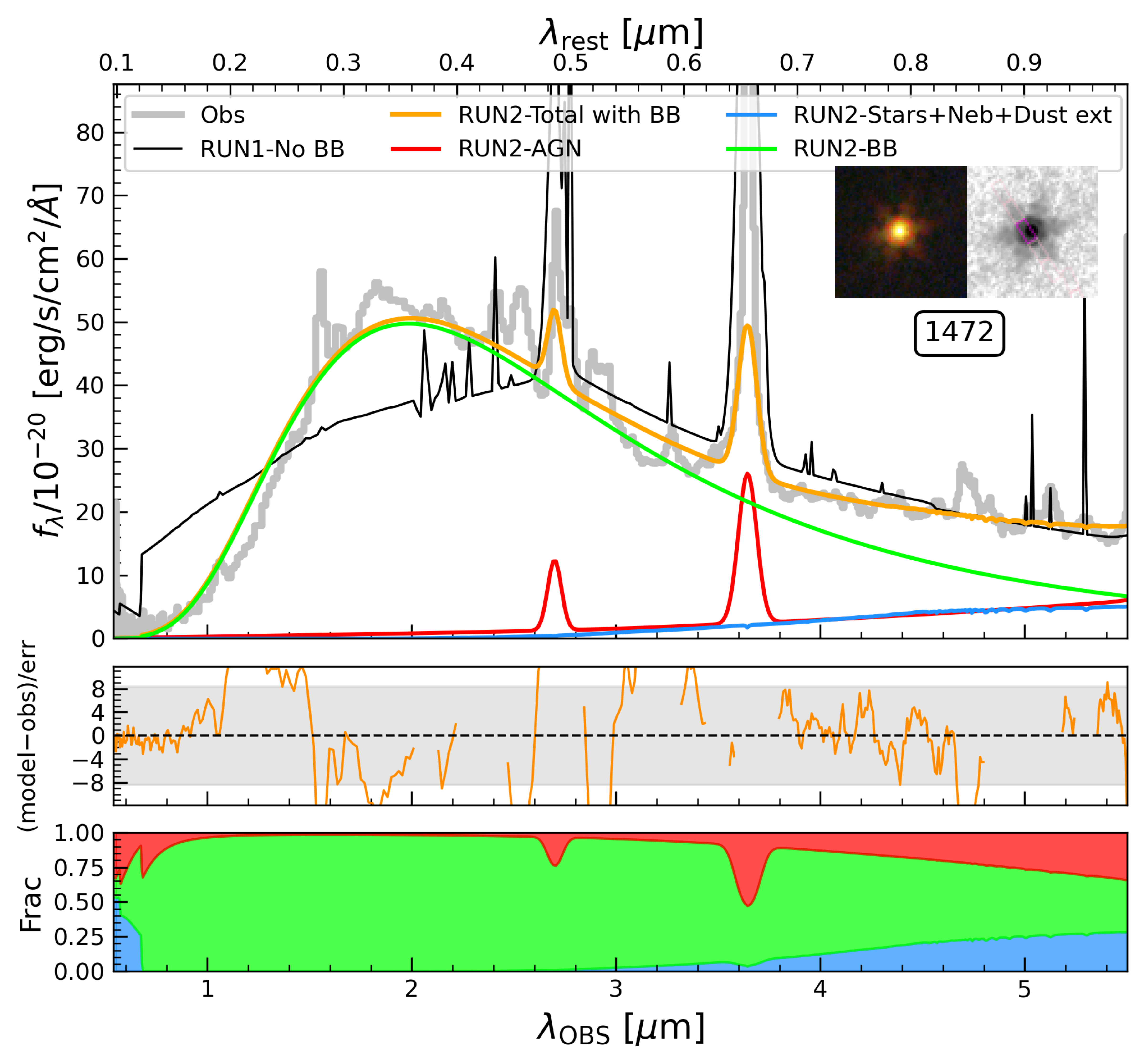}\\[-2mm]
    \includegraphics[width=\linewidth]{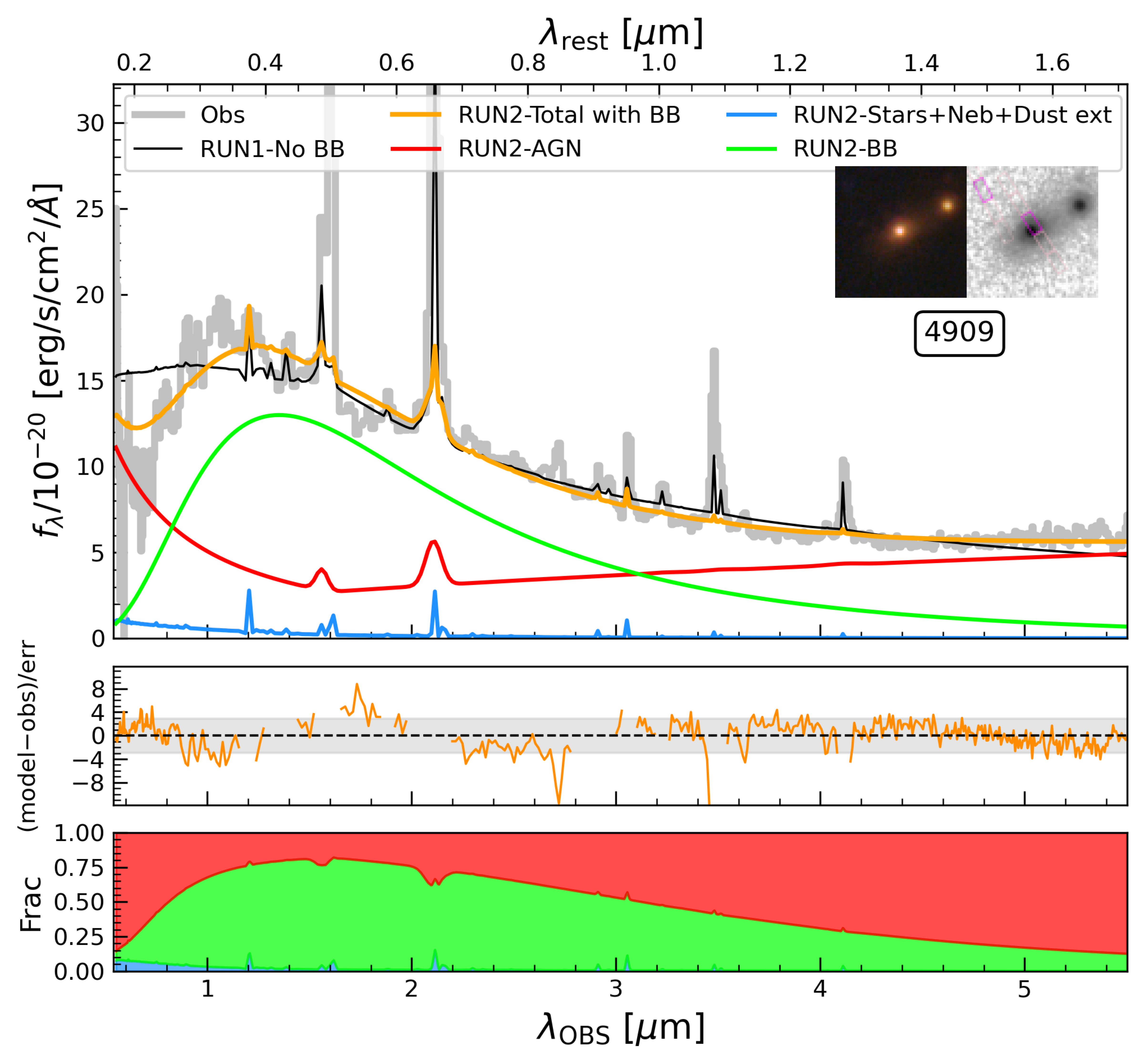}\\[-2mm]
    \includegraphics[width=\linewidth]{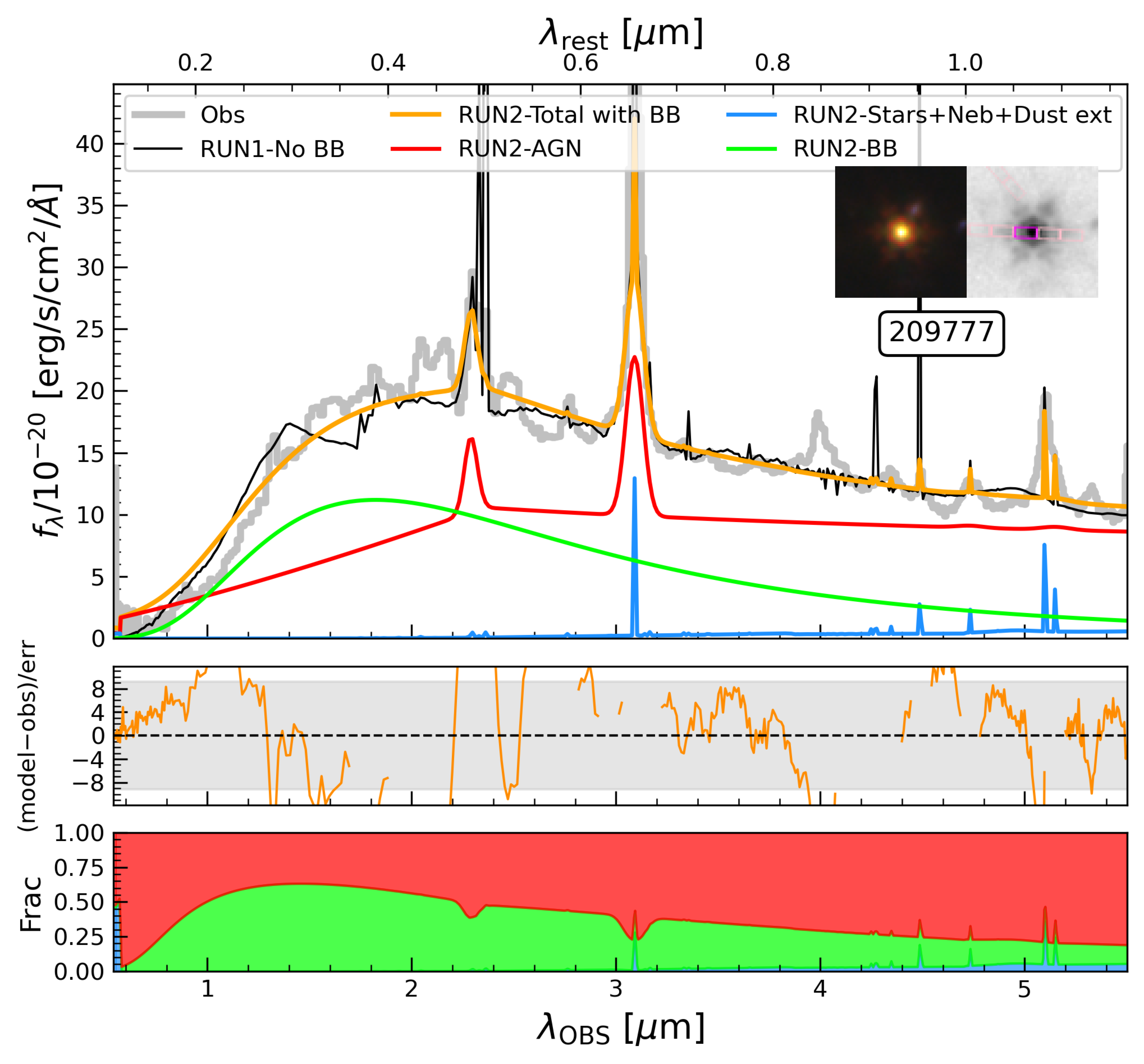}
}
    \caption{PRISM spectra of objects with DJA IDs 1472 (top), 4909 (middle), and 209777 (bottom). For each galaxy, the top panel shows the observed PRISM spectrum (gray), the \texttt{Bagpipes} best-fitting model from the first run (i.e., stars + nebular emission + dust + AGN; black), and the best-fitting model from the second run (i.e., incorporating the BB component; orange). The best-fitting model from the second run is decomposed into its stellar + nebular (blue), AGN (red), and BB (green) components. Insets show the MSA slit position overlaid on the $F444W$ NIRCam image and an RGB composite built from the $F115W$, $F277W$, and $F444W$ NIRCam bands. Each cutout covers an area of $3\arcsec\times3\arcsec$. The middle panels display the residuals of the second-run fits relative to the observed continuum, with the $\pm 1\sigma$ region shaded in gray. The main narrow lines are masked, as they were not considered during the fitting. The bottom panels show the fractional contribution of each component to the total best-fitting model from the second run, using the same color coding as in the top panel. In all cases, we see a flux excess at rest-frame $0.25-0.40\,\mu$m that a BB-less model cannot account for.}
    \label{fig:spectra}
\end{figure*}

Figure~\ref{fig:spectra} presents the PRISM spectra of our spectroscopically identified tLRD candidates, corresponding to galaxies with DJA IDs 1472, 4909, and 209777. 
Galaxies 1472 and 4909 were observed in the Ultra-Deep Survey field as part of the NIRSpec GTO-Wide (GTO-1211; PI: Isaak; \citealt{Maseda2024}), while galaxy 209777 is included in JADES, observed in the Great Observatories Origins Deep Survey South field. 

For all three objects, the first \texttt{Bagpipes} run fails to reproduce the excess at $0.25-0.40~\mu\rm{m}$ rest-frame. Introducing a BB component provides a possible way to account for this excess. However, these fits should be regarded as exploratory and as an assessment of the tLRD nature of the candidates, rather than definitive descriptions of these objects. In particular, the $\chi^2_{\nu}$ values remain high ($\chi^2_{\nu}>10$) and significant residuals persist. Furthermore, an additional component appears to be required to reproduce the continuum at longer optical wavelengths \citep{Boonmee2026,Sneppen2026,Wang2026}, which is currently dominated by the AGN + stellar components in our fits.

\begin{itemize}
    \item GTO-1472
\end{itemize}

This galaxy, at $z_{\rm spec}=4.555610$ as reported in the DJA, was previously studied by \citet{Stevenson2026}, who investigated massive quiescent galaxies at $2<z<5$ in PRIMER and JADES and identified galaxy 1472 as an X-ray source (XUDS-270 in \citealt{Kocevski2018}) with an AGN-dominated rest-frame optical continuum. \citet{Gillman2026} also investigated this object using JWST/NIRSpec and Atacama Large Millimeter/submillimeter Array (ALMA) Band~7 observations, deriving a dust mass of $10^{8.91}\,M_\odot$, substantially higher than the typical dust masses reported for LRDs ($\sim10^6\,M_\odot$; \citealt{Casey2025,Setton2025}), but not atypical for quasars \citep{Andreani1999,Schumacher2012,Banerji2017,Nguyen2020}.

Further evidence for a complex dust distribution in this galaxy comes from \citet{Li2026}, who investigated this source as a steep-extinction quasar. By comparing its spectrum with quasar templates, they inferred an exceptionally steep far-UV extinction curve, with $\rm A_{1500}/\rm A_V\sim8$ and $A_V=0.72\pm0.15$~mag (with $\rm A_{1500}$ being the attenuation at rest-frame 1,500~\AA\, and $\rm A_{v}$ the visual attenuation). They also reported the absence of a significant 2,175~\AA\ extinction bump, which they interpreted as evidence for a dust population dominated by small silicate grains.

Our \texttt{Bagpipes} second run fit (i.e., including a BB component) to galaxy 1472 favors a very massive and heavily obscured galaxy: $M_\star\sim10^{12}\,M_\odot$, $A_V\sim5$~mag, with both parameters reaching the upper boundaries of their respective priors. The inferred SFR (log SFR [$M_\odot$/yr] = $0.69$) places the galaxy $\sim2$~dex below the star-forming main sequence (MS) derived in \citet{Merida2025_ms}.
\texttt{Bagpipes} fits from \citet{Gillman2026}, adopting a double power-law SFH without an AGN component, also yielded a high stellar mass for this object ($M_\star=10^{11.44}\,M_\odot$). However, they obtained very low visual attenuation ($A_V=0.01$~mag). 

Regarding the BB component, \texttt{Bagpipes} reports a ${\sim8,000}$~K best-fitting temperature for this object.
In this context, \citet{Boonmee2026} independently identified galaxy 1472 as a potential tLRD candidate. They performed UV-to-mid-infrared SED fitting using two modified blackbody components following \citet{deGraaf_review}, AGN-heated dust, and a power law with a fixed slope to reproduce the UV excess at $\lambda_{\rm rest}\leq2,500$~\AA. They obtained a temperature of 10,336~K for the UV-to-optical modified BB component, somewhat higher than the $\sim8,000$~K inferred from our simpler BB prescription. Despite the differences in the adopted models, both analyzes identify a hot BB-like component as a possible explanation for the unusual continuum shape.

\begin{itemize}
    \item GTO-4909
\end{itemize}

We have not found any previous reports on galaxy 4909, located at $z_{\rm spec}=2.210092$.
We searched for X-ray counterparts of this object in the \textit{Chandra} Source Catalog (CSC; \citealt{Evans2024}) and identified source 2CXO J021729.6-051106 only ${\sim0.03}$\arcsec\, from the JWST position of galaxy 4909 reported in the DJA. Assuming that the X-ray emission originates from galaxy 4909, its inferred luminosity in the $0.5$--$7$~keV band is consistent with an AGN interpretation. However, given the angular resolution of \textit{Chandra}, we cannot rule out contamination from a neighboring source located $\sim1.22$\arcsec\, from galaxy 4909 (see Sect.~\ref{sec:environment}). 

Unlike the other two candidates, which appear point-spread function(PSF)-dominated in the NIRCam images (Fig.~\ref{fig:spectra}), galaxy 4909 exhibits a more prominent extended component surrounding its compact central source. However, \citet{Ma2026} reported extended emission in galaxy 209777 as well, most prominently at shorter wavelengths, with the host galaxy being fainter than the quasar in all bands redder than $F115W$. Thus, the morphological differences between our candidates may partly reflect variations in the relative contributions of the compact central source and the underlying host galaxy, as well as differences in $z$, with extended host emission being easier to detect at lower redshifts.

On the other hand, galaxy 4909 also lies only $\sim0.27$\arcsec\, from the pointing center of archival ALMA Band 7 observations targeting object NB209-10 (project 2013.1.00566.S; PI: Tadaki). Unlike the other two tLRD candidates, no continuum detection was reported in the original ALMA data reduction for this potential ALMA counterpart. 

Our \texttt{Bagpipes} fit to galaxy 4909 favors a dusty, low-mass galaxy ($M_\star\sim10^{7.55}\,M_\odot$, $A_v\sim1$~mag), lying $\sim0.45$~dex above the MS (log SFR [$M_\odot$/yr] = $-0.60$). This offset is slightly larger than the typical MS scatter ($\sim0.3$~dex; \citealt{Speagle2014}), but remains consistent with the statistical scatter at this $z$ reported by \citet{Merida2025_ms}. The BB component has a best-fit temperature of $\sim6,800$~K, lower than those inferred for the other two tLRD candidates.

\begin{itemize}
    \item JADES-209777
\end{itemize}

This object, located at $z_{\rm spec}=3.709447$, was 
included as a non-LBD, compact Type I AGN in the sample of \cite{Geris2026}. It was classified as a reddened AGN and X-ray emitter.

The galaxy was also presented as a potential tLRD candidate in \cite{Ma2026}, nicknamed \textit{The Hatchling}. They described this source as hosting a visible active nucleus still embedded in a dense gas- and dust-rich environment, showing X-ray emission but no radio activity. They estimated a dust mass of $2.1 - 9.9\times 10^7\,M_\odot$, which is $1-2$~dex higher than the average LRD dust mass. 

Our \texttt{Bagpipes} fit to source 209777 favors a massive, heavily obscured galaxy ($M_\star\sim10^{9.9},M_\odot$, A$_v\sim5$~mag) lying on the MS. As in the case of galaxy 1472, the inferred $\rm{A}_v$ reaches the upper boundary of the adopted prior. The BB component has a best-fitting temperature of 7,500~K.

The host-galaxy modeling in \cite{Ma2026} for this galaxy, which included stellar populations, dust attenuation, metallicity, and nebular emission, yielded ${M_\star=10^{10.3}\,M_\odot}$ and ${\log_{10}(\mathrm{SFR}/M_\odot\,\mathrm{yr}^{-1})=1.73}$, averaged over the past 30~Myr. For comparison, our fit yielded $\log_{10}(\mathrm{SFR}/M_\odot\,\mathrm{yr}^{-1})=1.49$, averaged over the past 100~Myr. \cite{Ma2026} also fitted this object with a BB component, obtaining a best-fitting temperature of 7,233~K. A fit incorporating a modified BB component instead \citep{deGraaf_review} resulted in a best-fitting temperature of 5,899~K, which was preferred on the basis of its lower BIC. 
Galaxy 209777 was also studied in \cite{Boonmee2026}, who measured a BB temperature of 7,613~K using the same technique as that described for object 1472.

In summary, the three tLRD candidates are detected in the X-rays, with luminosities consistent with an AGN interpretation. Two of them also show high dust and stellar masses. Depending on the modeling, BB temperatures span $\sim7,000-10,000$~K across the three tLRDs.

\subsection{Local environment}
\label{sec:environment}

The end of the LRD phase according to the \cite{Wang2026b} predictions is governed by the changing balance between gas inflows and feedback. Stellar feedback from nuclear starbursts could expel the gas feeding the envelope \citep{Inayoshic}, potentially driving the transition into a tLRD and eventually an LBD. \citet{Merida2025_stingray} discussed the potential role of interactions in triggering these nuclear starbursts, proposing them as a possible evolutionary pathway from LRDs to more conventional AGN systems. This scenario is plausible given the growing number of reported companions around LRDs (e.g., \citealt{Chen2025,Merida2025,Rinaldi2025,Baggen2026,DEugenio2026c,Golubchik2025,Pacucci2026b,Tanaka2026,Yanagisawa2026}). \citet{Baggen2026}, analyzing a sample of 83 LRDs, found that $\sim43$\% have companions at projected separations of $0.5 \leq d \leq 5$ kpc, with this fraction rising to $\geq85$\% among the most luminous LRDs.
It is therefore important to characterize the environments in which our tLRD candidates reside.

We searched for potential companions within a radius of 5\arcsec\, (${\sim30-40}$~proper kpc) around each tLRD candidate. Around galaxy 1472, we identified a source at a projected angular separation of $\sim2.34$\arcsec\, ($\sim15.8$~proper kpc away at $z=4.55$), whose photometric properties are consistent with those of a BBG at $z_{\rm phot}=4.57-4.85$. We derived this photometric redshift using \texttt{EAzY} \citep{Brammer2008}, based on aperture photometry performed across all available Hubble Space Telescope (HST) and JWST/PRIMER bands. The range in the photo-$z$ reflects variations in the photometric aperture diameter (0.3\arcsec\, and 0.5\arcsec) and the adopted template set. Specifically, we tested the standard \texttt{EAzY} templates supplemented with those of \citet{Larson2023}, as well as the \texttt{agn\_blue\_sfhz\_13} template set, which includes an AGN template based on the spectrum presented by \citet{Killi2024}. 

Galaxy 4909 has a close companion at a projected angular separation of $\sim1.22$\arcsec\, ( $\sim10.4$ proper kpc at $z\sim2.2$), with a photometric redshift of $z_{\rm{phot}}=2.09-2.29$ according to \texttt{EAzY}. Its SED is consistent with that of an evolved galaxy with a prominent Balmer break. We also identified two additional potential companions with less secure photometric redshifts: one at ${z_{\rm{phot}}=1.85-2.24}$, located $\sim4.35$\arcsec\, away from the source ($\sim37$ proper kpc), and another at $z_{\rm{phot}}=2.31-2.44$, located $\sim4.76$\arcsec\, away ($\sim40$ proper kpc).

For galaxy 209777, we identified two nearby sources with photometric redshifts consistent with that of the tLRD. The closest is galaxy 419032 from the JADES DR5 \citep{Robertson2026} (SAT1 in Appendix~\ref{app2}). It lies at a projected angular separation of $\sim1.26$\arcsec\, ($\sim9.25$ proper kpc at $z=3.7$). Its photo-$z$ according to the JADES DR5 is $z_{\rm{phot}}=3.62$, and its SED exhibits a potential Balmer break. The second neighbor, galaxy 209775 (SAT2 in Appendix~\ref{app2}), is located $\sim1.75$\arcsec\, ($\sim13$~proper kpc) away from the tLRD. Its photometric redshift is $z_{\rm phot}=3.70$, and its SED is consistent with that of a star-forming galaxy. Galaxy 209775 was also identified as a potential companion to 209777 by \citet{Ma2026}, together with another galaxy, 210435, at $z_{\rm phot}=3.72$, located at a projected separation of $\sim66$ proper kpc from the tLRD. They suggested that this galaxy association may be connected to a known larger-scale overdensity in the GOODS-S field \citep{Sun2026b}.

Appendix~\ref{app2} presents cutouts of the tLRDs' vicinity including these companions and provides their sky coordinates. In summary, all three tLRD candidates have nearby galaxies with photometric redshifts consistent with the spectroscopic redshifts of the tLRDs, suggesting that they may reside in relatively rich local environments. If the transitional nature of these candidates was confirmed, these findings would be consistent with a scenario in which galaxy interactions can contribute to the evolution of LRDs.

\section{Photometric tLRD candidates}
\label{sec:phot_sel}

As described in Sect.~\ref{sec:spec_sel}, only three spectroscopic tLRD candidates were selected based on the available data from DJA v4. The lack of objects could be due to very high gas retention and feedback efficiencies \citep{Wang2026b}, lack of current spectroscopic coverage for tLRD-like objects, a highly incomplete selection, or simply a general lack of these objects in the Universe.
In this section, we explore an imaging-based selection to target additional tLRD candidates for spectroscopic follow-up.

\subsection{Sample}

To search for additional tLRD candidates, we compiled an extensive photometric dataset combining deep JWST broad- and medium-band observations across multiple independent fields, including both blank and gravitationally lensed fields. This combination provides a large statistical sample while enabling us to probe intrinsically faint sources. The catalogs considered in this work include data from the surveys CANUCS/Technicolor \citepco{Sarrouh2025}, UNCOVER/MegaScience \citep{Suess2024}, JADES \citep{Robertson2026}, Silver Bullet for Dark Matter (GO-4598; PIs: Brada\v{c} \& Rihtar\v{s}i\v{c}; \citealt{Gregor2026}), and CEERS \citep{Cox2026}. Further details on these surveys are provided in Table~\ref{tab:surveys} in Appendix~\ref{app0}. 

We restricted the sample to galaxies at ${2<z<5}$ based on photo-$z$s, spanning the redshifts of the spectroscopic tLRD candidates. The parent sample consists of 124,770 sources. Following Sect.~\ref{sec:spec_sel}, we removed non-compact objects based on the $F444W$ flux, yielding a sample of 76,903 sources. We measured compactness using the fluxes in 0.5 and 0.3\arcsec\, apertures for all cases except for UNCOVER, for which the photometry measured in 0.32 and 0.48\arcsec\, apertures is available instead. Given the compact nature of LRDs and the expected compactness of their potential transitional counterparts, throughout the following analysis we used photometry measured within 0.3\arcsec\, (or 0.32\arcsec) apertures. For sources in cluster fields, we corrected the fluxes for magnification using the values reported in the catalogs.

\subsection{Selection}

\subsubsection{The $\beta_{\rm{UV}}-\beta_{\rm{opt}}$ diagram}

We aim to establish a selection criterion that can distinguish tLRD candidates from LRDs, LBDs, and other compact galaxies at these redshifts. Early LRD selections relied on quasi-redshift-agnostic color$-$color diagrams designed to capture their overall V-shaped SEDs (e.g., \citealt{Greene2024,Barro2024,Kokorev2024,Perez-Gonzalez2024}). Here, instead, we aim to identify a turnover in the continuum consistent with the presence of a BB-like component.

We first adopted the slope-based approach introduced by \citet{Kocevski2024}, in which the rest-frame UV and optical continuum slopes are measured by linearly fitting the photometry on either side of the Balmer break, using predefined, redshift-dependent combinations of broad-band filters (see Table 2 in \citealt{Kocevski2024}).
Their selection of LRDs relies on a combination of slope (${-2.8<\beta_{\rm UV}<-0.37}$ and $\beta_{\rm opt}>0$), compactness, and S/N (${{\rm S/N}_{\rm F444W}>12}$) criteria. To minimize contamination from sources whose red optical slopes are driven by strong emission lines, the authors impose additional color constraints, namely $F277W-F356W>-1$ at $z<8$ and $F277W-F410M>-1$ when $F410M$ photometry is available. 

In this case, we are interested in sources occupying the opposite region of the $\beta_{\rm UV}-\beta_{\rm opt}$ diagram, i.e., those exhibiting $\beta_{\rm UV}>0$ and $\beta_{\rm opt}<0$. We accounted for potential emission-line contamination on a source-by-source basis by identifying filters affected by strong emission lines at the photometric redshift of each source as reported in the catalogs. Whenever possible, we replaced these filters with nearby medium-band filters, allowing for a maximum difference of 20\% in their central wavelengths. Otherwise, the contaminated filters were excluded from the slope measurements. For instance, if the $F277W$ filter is contaminated, we search for medium-band filters free of emission lines with central wavelengths between 2.22 and 3.32~$\mu$m. If several medium-band filters are free of emission-line contamination, we selected the closest one.

We required an $\mathrm{S/N}>3$ in all filters entering the slope measurements and kept only sources for which the original number of filters prescribed by \citet{Kocevski2024} could be recovered (i.e., three filters in both UV and optical for $z<8$ sources). Although these adaptations to the original method (i.e., the S/N requirement and the treatment of emission-line contamination) reduce the number of sources for which both slopes can be measured, they are intended to minimize the number of spurious tLRD candidates arising from noisy photometry, while also recovering galaxies whose emission lines can artificially boost the measurement of the slope of a declining optical continuum.

For comparison, we also considered the spectroscopically identified LRDs common to the samples of \citet{deGraaf_review} and \citet{Merida2026b} for which the BH* model yielded statistically good fits ($\chi^2_\nu<3$) in \citet{Merida2026b}. The LBDs of \citet{Geris2026} were also included in this comparison sample.
Synthetic photometry for the tLRDs, LRDs, and LBDs was generated by convolving the PRISM spectra with the transmission curves of all JWST NIRCam medium and broad bands and HST bands. Given the wavelength coverage of the PRISM spectra, which does not include the bluest HST filters, we relaxed the minimum number of filters to two per slope for these spectroscopically identified populations. For all the galaxies, the slopes were measured by fitting a power law weighted by the photometric uncertainties in logarithmic space.

\begin{figure}
    \centering
    \includegraphics[width=\linewidth]{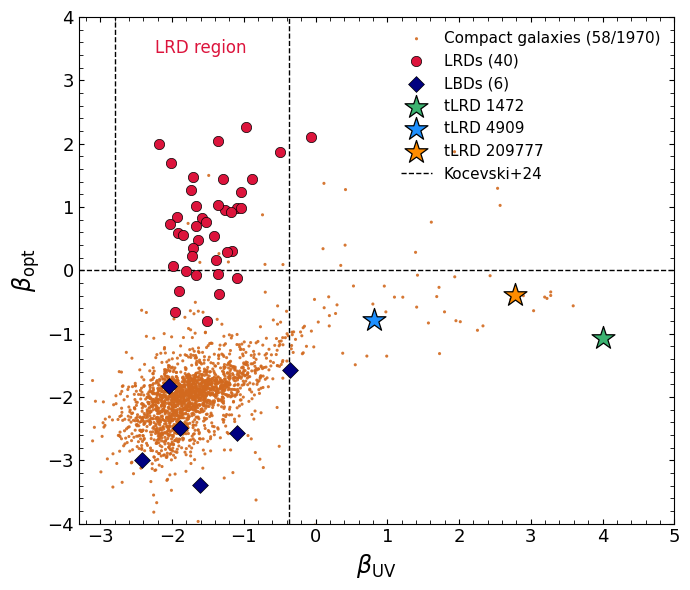}
    \caption{$\beta_{\rm UV}-\beta_{\rm opt}$ diagram built following \cite{Kocevski2024} using photometric bands on each side of the Balmer break. The demarcation lines are also extracted from \citet{Kocevski2024}. The tLRDs are shown as stars; LRDs and LBDs are displayed as red circles and navy diamonds, respectively. Our sample of compact galaxies is shown in brown. 1,970 galaxies of the total compact galaxy sample have enough photometric points to derive both slopes, of which 58 satisfy $\beta_{\rm opt}<0$ and $\beta_{\rm UV}>-0.37$.}
    \label{fig:kocevski}
\end{figure}

Figure~\ref{fig:kocevski} shows the position of compact galaxies, LRDs, LBDs, and spectroscopic tLRD candidates in the $\beta_{\rm UV}-\beta_{\rm opt}$ diagram. Most LBDs and LRDs are located in their corresponding locus. However, eight LRDs show negative values of the optical slope. These correspond to cases where including longer-wavelength filters would boost the values of the slopes, or cases where the exclusion of filters contaminated by emission lines reduces the slope measurement to a few filters and additional continuum coverage is required to confirm the positive optical slopes. The revised selection criteria proposed by \cite{Kocevski2026c} relax the optical slope threshold to $\beta_{\rm opt}>-0.52$, thereby recovering most of the LRDs that fail to satisfy the original $\beta_{\rm opt}$ criterion.

\begin{figure*}[htp!]
    \centering
    \includegraphics[width=0.95\linewidth]{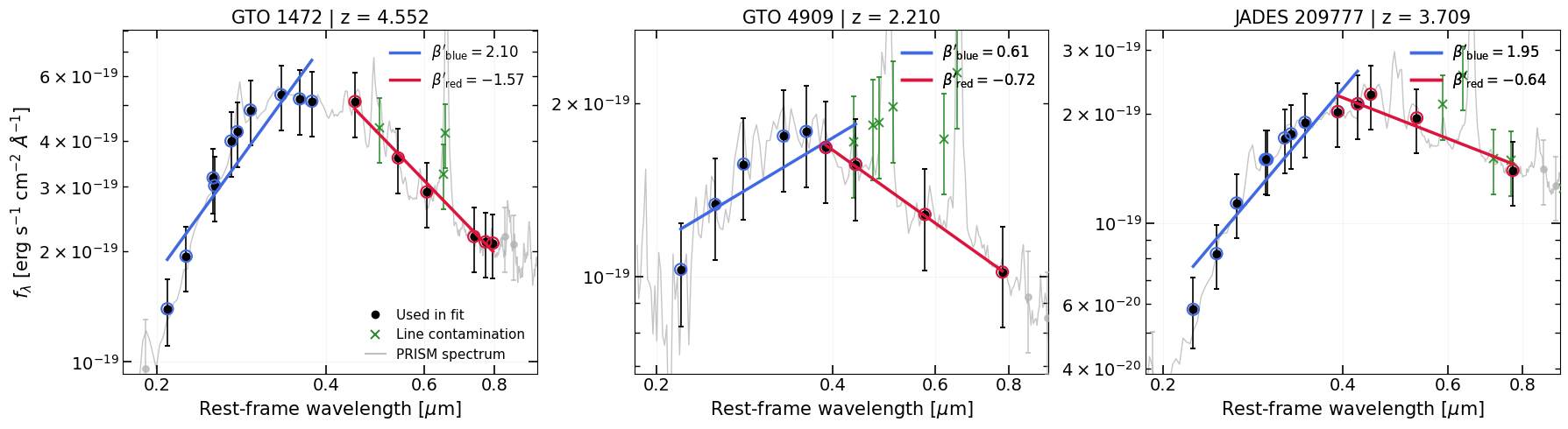}
    \caption{Slopes $\beta'_{\rm blue}$ (blue) and
    $\beta'_{\rm red}$ (red) measurements for the three spectroscopic tLRD candidates based on synthetic photometry derived assuming an S/N = 5. The spectra are represented in gray. Photometric points polluted by emission lines are depicted as green crosses.}
    \label{fig:slopes_tlrds}
\end{figure*}

The tLRDs are located at $\beta_{\rm UV}>0$, $\beta_{\rm opt}<0$. A similar position was derived for galaxies 1472 and 209777 in \cite{Boonmee2026}. 
Of the total compact sample of 76,903 objects, 1,970 have the photometric data and data quality required to compute the UV and optical slopes. Out of these 1,970 sources, 58 lie at $\beta_{\rm UV}>-0.37$ and $\beta_{\rm opt}<0$. Of these 58 candidates, 33 are UNCOVER/MegaScience sources, 18 are located in the CANUCS/Technicolor flanking fields, and 7 are in JADES. Common to all these galaxies is the availability of medium bands, which were used to replace contaminated filters (e.g., $F210M$ instead of $F200W$ in all JADES candidates). As a result, surveys with less medium-band coverage, such as CEERS or the observations of the Bullet cluster, do not provide additional candidates.

26 of these photometrically selected tLRD candidates show $\beta_{\rm UV}<0.5$, of which 18 have $-0.37<\beta_{\rm UV}<0$. This would mean that most selected galaxies do not show a clear rise in the UV continuum toward the Balmer limit.
However, visual inspection of these candidates reveals that the measured UV slopes often underestimate the steepness of the continuum rise toward the Balmer limit, as the adopted filter combinations extend to shorter rest-frame UV wavelengths, where the continuum can flatten.
Furthermore, at $z<4.75$, and particularly at $z<3.25$, the filter combinations adopted by \citet{Kocevski2024} rely heavily on HST photometry to constrain the rest-frame UV slope, which is not always available or sufficiently deep across the fields.
These limitations motivate a more flexible approach to the selection of filters and a redefinition of the rest-frame wavelength ranges over which the continuum slopes are measured.

\begin{figure}[htp]
    \centering
    \includegraphics[width=\linewidth]{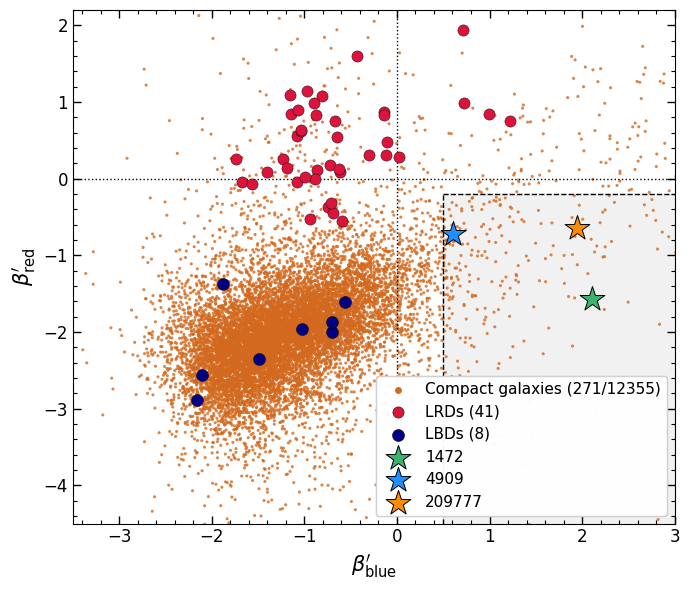}
    \caption{$\beta'_{\rm blue}-\beta'_{\rm red}$ diagram representing the spectroscopic tLRD candidates (green, blue, and yellow stars), LRDs (red circles), LBDs (navy circles), and compact galaxies that have valid measurements of both slopes (i.e., 12,355 galaxies, in orange). The shaded region highlights the locus occupied by the tLRDs, together with 271 compact objects.}
    \label{fig:slopes}
\end{figure}

\subsubsection{The $\beta'_{\rm{blue}}-\beta'_{\rm{red}}$ diagram}

In this section, we explore a modification of the $\beta_{\rm UV}-\beta_{\rm opt}$ diagram that can allow better tracing of the tLRDs' continuum shape.
We constructed a slope$-$slope diagnostic which we named $\beta'_{\rm blue}-\beta'_{\rm red}$, where the prime notation is introduced to distinguish these slopes from those used in the $\beta_{\rm UV}$–$\beta_{\rm opt}$ diagram. In this case, the two slopes are derived by fitting power laws in logarithmic space to the photometric data blueward and redward of the expected peak of a BB component with a temperature of $\sim7,000$~K (i.e., $\lambda_{\rm{BB,\,peak}}\sim0.414\,\mu$m). We considered both JWST broad- and medium-band and HST broad-band photometry in the slope measurements, and the bands used for the fits were selected on a per-galaxy basis according to their photo-$z$s while excluding bands contaminated by emission lines. 

To restrict this diagnostic to the spectral region of interest, we only considered filters with central rest-frame wavelengths below 0.8~$\mu$m, imposing an additional lower wavelength limit of 0.2~$\mu$m. Filters probing the BB peak were allowed to contribute to both slope measurements.  
These wavelength restrictions may limit our sensitivity to significantly hotter or cooler BB-like components, whose emission peaks at shorter/longer wavelengths. However, our selection criterion is designed using the currently known tLRDs (1472, 4909, 209777) as empirical references and is therefore primarily aimed at identifying sources with similar continuum properties. We excluded filters potentially contaminated by strong nebular emission lines and restricted the fits to bands with $\rm {S/N >3}$, requiring a minimum of three photometric measurements on either side of the peak.

The resulting blue and red slopes measured for the spectroscopically identified tLRDs are shown in Fig.~\ref{fig:slopes_tlrds}. 
Overall, our approach successfully captures the continuum shape of these galaxies.
The positions of the tLRDs in the $\beta'_{\rm blue}$–$\beta'_{\rm red}$ diagram are shown in Fig.~\ref{fig:slopes}. Guided by the location of the spectroscopic tLRD candidates, we defined the tLRD locus by adopting $\beta'_{\rm blue}>0.5$ and $\beta'_{\rm red}<-0.2$. By imposing these limits rather than simply requiring a change in the sign of the slopes, we aim to prioritize sample purity, minimizing contamination from sources with relatively flat continua.

Some LRDs also occupy the $\beta'_{\rm blue}>0$ region in this diagram. This is the case of LRDs showing large breaks at the Balmer limit (e.g., The Cliff), which boosts the blue slope that is defined to probe a smooth $\sim7,000$~K BB-like shape instead. Nevertheless, the positive optical slopes of LRDs make them clearly distinguishable from the tLRDs in this diagnostic. 

12,355 compact galaxies are represented in this diagram, $\sim6$ times more than what was recovered with the previous $\beta_{\rm UV}-\beta_{\rm opt}$ approach. This increase stems from the flexibility of our approach, which relies on the photometric coverage available for each individual galaxy rather than on predefined filter combinations, and, importantly, from the inclusion of medium-band photometry.

696 galaxies are located at $\beta'_{\rm blue}>0$ and $\beta'_{\rm opt} < 0$, and 271 (located at median $z\sim2.5$) survive the $\beta'_{\rm blue}>0.5$ and $\beta'_{\rm opt} < -0.2$ cuts. Out of the 271 candidates, 112 belong to UNCOVER, 92 are found in the CANUCS flanking fields, 66 are part of JADES, and one is located in the Abell 370 CANUCS cluster field.

45 out of 58 of the candidates selected using the $\beta_{\rm UV}-\beta_{\rm opt}$ method land on $\beta'_{\rm blue}>0$ and $\beta'_{\rm opt} < 0$, 30 of which lie within the further imposed cuts. The 13 remaining objects were not selected due to either a lack of filters to compute the slopes or overall flat slopes when a wider wavelength range is considered for the slope measurements.

\section{Assessing the nature of photometrically selected tLRD candidates}
\label{sec:test}

Once a sample of tLRD candidates has been selected, spectroscopic follow-up is key to confirming the BB-like continuum shape. Alternatively, the information encoded in the photometry may provide further confirmation of the nature of these galaxies through SED fitting. Key for the identification of the spectroscopic tLRD candidates was the model comparison obtained using different \texttt{Bagpipes} configurations. It is yet to be proved whether photometry alone can yield similar conclusions.

\subsection{The spectroscopic sample}
\label{sec:spec_bp}

\begin{figure*}
    \centering
    \includegraphics[width=.9\linewidth]{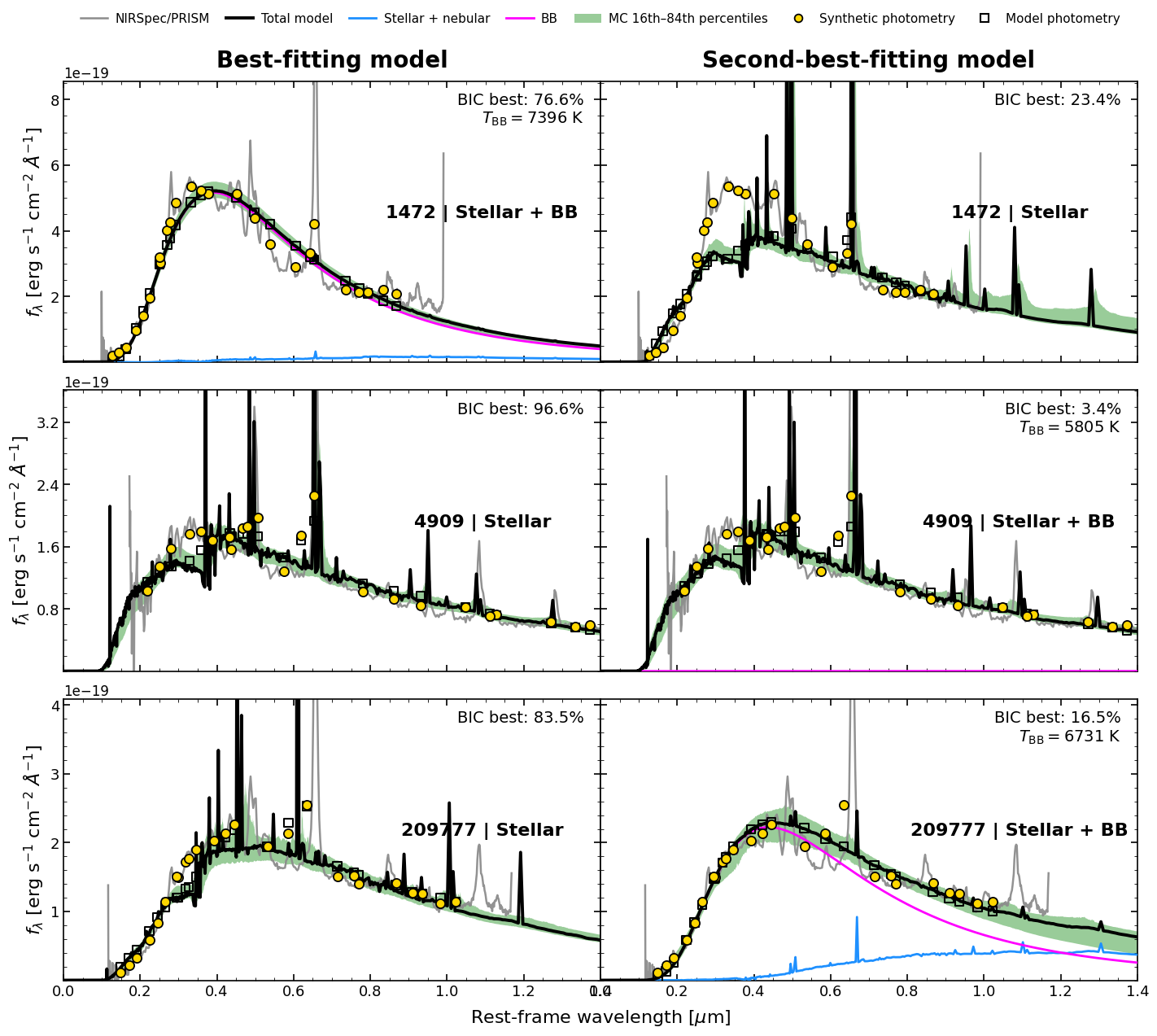}
    \caption{Best-fitting (left) and second-best-fitting (right) model families for the three spectroscopically selected tLRD candidates after performing 1,000 Monte Carlo (MC) realizations of their synthetic medium- and broad-band photometry. Model families are ranked according to the fraction of realizations in which they minimize the BIC. For each model family, we show the individual realization whose predicted photometry is closest to the median predicted photometry across all realizations, together with its decomposition into stellar (blue; including nebular emission) and BB (magenta) components, where applicable. In this case, models with an AGN component were not preferred according to the BIC. The BB component in the second-best-fitting model of galaxy 4909 is negligible, with a flux contribution close to zero across the entire wavelength range. The green shaded regions encompass the 16th–84th percentiles of the model SED distributions across the MC realizations. The original NIRSpec/PRISM spectra are shown in grey, the synthetic photometry is displayed as yellow circles, and the model-predicted photometry is shown as open squares. Each panel indicates the percentage of realizations in which the corresponding model family minimizes the BIC.}
    \label{fig:mcmc}
\end{figure*}

First, we checked whether the spectroscopically identified tLRD candidates could have been selected photometrically on an individual basis through SED fitting. This is an idealized case, as our synthetic photometry comprises all medium- and broad-band JWST filters. In order to account for real fluctuations in the photometry, synthetic photometry was varied by assuming an ${\rm S/N = 5}$ per band, which is a conservative value for some of the bands and surveys here considered. We drew values from a Gaussian distribution 1,000 times per galaxy. We fitted the data using \texttt{Bagpipes} with (a) stars, (b) stars + AGN, (c) stars + BB, and (d) stars + AGN + BB. Priors can be consulted in Appendix~\ref{app1}. For each realization, we computed the BIC per model and ranked them accordingly. 
Figure~\ref{fig:mcmc} shows the median best- and second-best-fitting models based on the BIC criterion using photometry for each spectroscopically identified tLRD candidate. 

The inclusion of a BB component is favored for galaxy 1472, with models incorporating this component being preferred in ${\sim77}$\% of the realizations according to the BIC. The median model corresponds to a BB-dominated system with a temperature of $\sim7,400$~K. The second-best-fitting model is the stellar one, which cannot account for the flux at $0.25-0.40\,\mu$m, as seen in the spectroscopic fits earlier in Sect.~\ref{sec:spec_sel}.

However, galaxy 4909 is fitted by \texttt{Bagpipes} using a stellar model in 100\% of the cases, despite the flux excess at ${0.25-0.40\,\mu}$m. The median BB component incorporated in the stars + BB scenario for the second-best-fitting model is negligible. As such, objects such as 4909 would be challenging to identify and characterize from photometry alone.

Galaxy 209777 lies in between the previous results. $\sim84$\% of realizations preferred a stellar model, still showing the same excess at $0.25-0.40\,\mu$m. However, the second-best-fitting model incorporates a non-negligible BB component of $\sim6,700$~K.
These results suggest that, while sources resembling galaxy 1472 could potentially be identified through photometric SED fitting alone, the identification and characterization of sources resembling galaxies 209777 and 4909 would require spectroscopic information.

\subsection{The photometric sample}
\label{sec:phot_bp}

Bearing in mind that photometry may not yield conclusive results for the tLRD-like nature of galaxies resembling objects like 4909 and 209777, in this subsection we fitted our photometrically selected candidates using the four \texttt{Bagpipes} configurations described in Sect.~\ref{sec:spec_bp}. In this case, given that the photometric coverage varies from galaxy to galaxy, only configurations where the number of valid data points exceeds the number of parameters were considered.

In this exploratory exercise, from the total of 271 galaxies, 242 were successfully fitted by \texttt{Bagpipes} with at least one of these configurations. 211 could be fitted with at least two models. 76 out of these 211 galaxies show a preference for a model including a BB according to the BIC. 144 galaxies show a BB component as the second best-fitting model while 20 show best- and second-best-fitting models that include a BB component.

However, the statistical preference for a model incorporating a BB component does not necessarily imply that such a component is required to reproduce the observed SED, as previously discussed in Sect.~\ref{sec:spec_sel}. Given the limited number of photometric data points, the two additional free parameters associated with the BB component (i.e., its temperature and normalization) provide \texttt{Bagpipes} with greater flexibility to explore a wider range of solutions. This can lead to non-physical solutions or solutions in which the BB contribution is marginal (like in the second-best-fitting solution for galaxy 4909 in Sect.~\ref{sec:spec_bp}). In this sense, models without the BB component can, in most cases, reproduce the observed continuum with a comparable quality of fit, as evidenced by the residuals. We therefore inspected the best- and second-best-fitting solutions on a case-by-case basis to assess whether the fits align with what we observe in Figs.~\ref{fig:spectra} and \ref{fig:mcmc}.

\begin{figure*}[htp]
    \centering
    \includegraphics[width=0.85\linewidth]{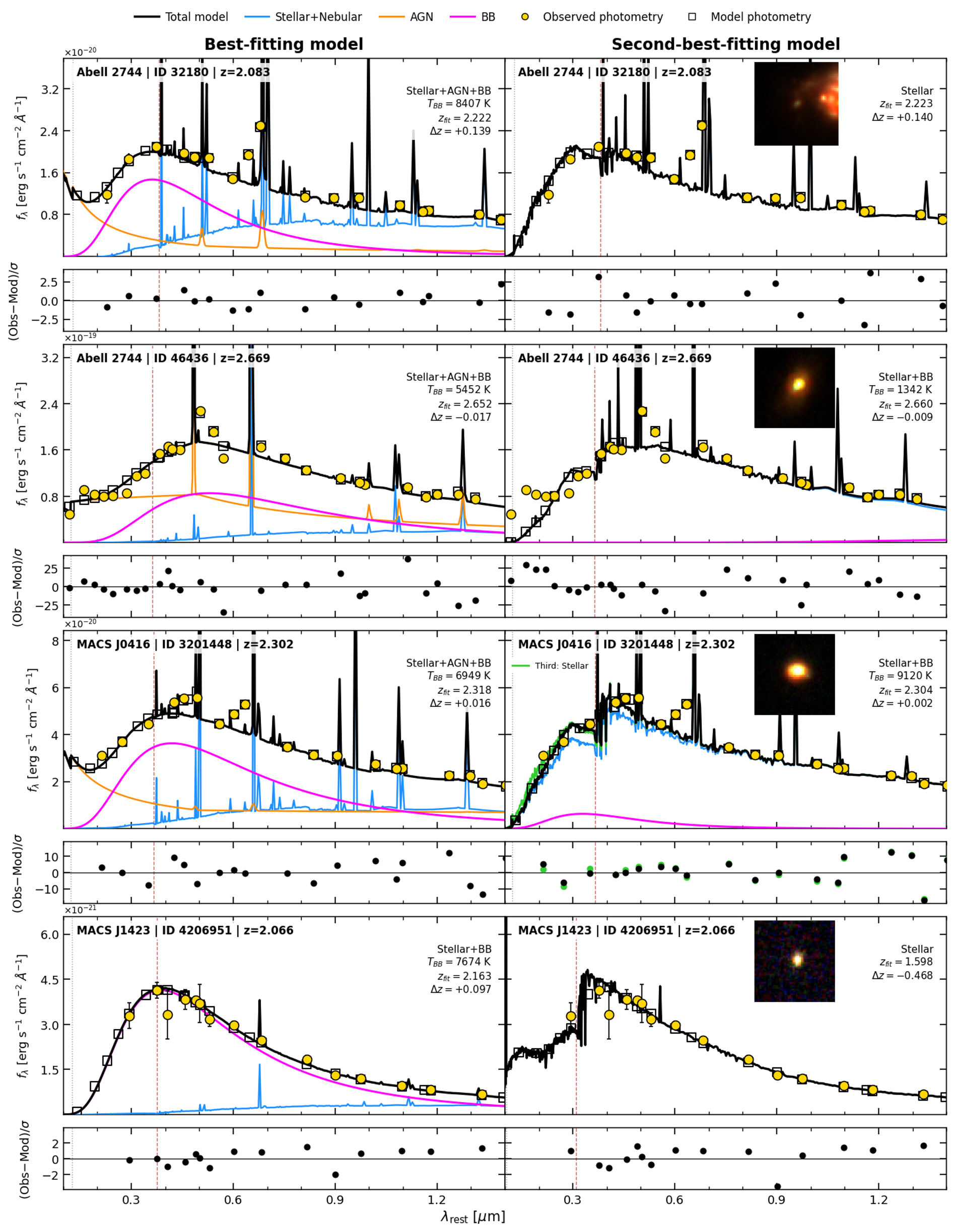}
    \caption{SED fitting of four photometrically selected tLRD candidates based on the $\beta'_{\rm blue}-\beta'_{\rm red}$ diagram. The first and second columns show the best- and second-best-fitting models for each galaxy, respectively. The total model is shown in black, decomposed into the stellar + nebular (blue), AGN (orange), and BB (magenta) components, if applicable. The observed photometry is displayed as yellow points, while the photometry from the model is represented as black squares. The lower panels show the residuals associated with each model. For galaxy 3201448, we also include the third-best-fitting model and associated residuals in green, corresponding to the stellar model. The dashed vertical lines highlight the Balmer break at the redshift fitted by \texttt{Bagpipes}, whose difference with respect to the photo-$z$ from the original catalogs is displayed in the legend ($\Delta$z). The right panels include a $2\times2$~arcsec$^2$ cutout of the galaxies based on the $F115W$, $F200W$ ($F277W$ for galaxy 4206951), and $F444W$ NIRCam bands.}
    \label{fig:candidates_phot_bp}
\end{figure*}

We report a full list of candidates in Appendix~\ref{app2}, as well as fits for some candidates whose best-fitting model requires only stars or stars + AGN components, but whose second-best-fitting model includes a non-negligible BB component. We also include cases with best-fitting models including a BB where the photometry is especially noisy.
Here, we focus on four tLRD candidates whose SEDs exhibit particularly distinctive features consistent with the expected properties of this transitional population. Two of these candidates (UNCOVER IDs 32180 and 40253) are located in the Abell 2744 cluster field, while the other two are located in the CANUCS/Technicolor MACS-J0416 and MACS-J1423 flanking fields (IDs 3201448 and 4206951). 

Figure~\ref{fig:candidates_phot_bp} shows the best- and second-best-fitting models associated with each of these galaxies. These examples highlight the degeneracy in the fits, as residuals show marginal differences in some parts of the wavelength coverage but are usually consistent between both runs. Moreover, a statistical preference for models including a BB component does not necessarily imply that the latter is physically meaningful. This is particularly evident in the case of source 3201448, for which we additionally show the third-best-fitting model (stellar-only). The inclusion of a subdominant BB component in the second-best-fitting model provides \texttt{Bagpipes} with additional flexibility to adjust the stellar contribution, yielding only marginal differences in the residuals relative to the stellar-only solution. Conversely, galaxy 4206951 may be a more compelling candidate in terms of SED fitting. Its BB component dominates the emission around the peak of the SED, while the competing stellar-only solution requires a substantial shift from the input redshift ($\Delta z=-0.468$) to reproduce the observed spectral shape.

The best-fitting model for galaxy 32180 provides lower residuals leftward of the Balmer break, especially for the $F115W$ photometric point, favoring a BB solution. However, imaging of this source reveals a small clump likely connected to a larger structure, and thus subject to contamination, even after passing the compactness criterion.

For galaxy 46436, both the best- and second-best-fitting models invoke a BB component. However, this component is negligible in the second-best-fitting model. The advantage of the best-fitting model over the second-best is its ability to reproduce the photometry leftward of the Balmer break, especially at $\lambda_{\rm rest}<0.2\,\mu$m. However, this is achieved through a combination of an AGN component in the UV and a relatively cool BB component ($T\sim5,000$~K, at the lower end of the temperature range expected for tLRDs).
Its NIRCam imaging shows a compact source and a potential companion clump, resembling the UV counterparts described in \cite{Chen2025} for LRDs. A cross-match with the CSC reveals an X-ray counterpart to this galaxy (2CXO J001421.6-302155), located only 0.07\arcsec\, from the position reported for galaxy 46436 in the UNCOVER catalog. Its magnification-corrected X-ray luminosity supports the presence of an AGN in this galaxy. No counterpart was found for this or any of the other candidates described in this section in the ALMA Science Archive. The remaining galaxies do not have an X-ray counterpart in the CSC.

In the case of galaxy 3201448, it is less clear whether the inclusion of a BB component improves the fit over a purely stellar model. NIRCam photometry also reveals a more extended source than that seen for galaxies 46436 and 4206951.
Finally, the best-fitting model of galaxy 4206951 resembles that obtained for the spectroscopically identified tLRD 1472. However, this galaxy has fewer photometric points and is the faintest of these four photometrically selected candidates. The blue slope is based on just two JWST points and the $F125W$ HST band, which lies below the fit.

This exploratory work highlights the caveats of tLRD selections, as the SED features we look for can be mimicked by other compact populations. Moreover, a more sophisticated morphological study is required to confirm the compact nature of these objects. 

\subsection{Spectroscopic counterparts of photometrically selected candidates}
\label{sec:dja}

Given the degeneracies encountered in the photometric SED fitting, we further investigated the nature of our photometrically selected tLRD candidates using available spectroscopic observations. To this end, we cross-matched the positions of the 271 candidates with the full DJA v4 spectroscopic catalog. 

Out of the 112 candidates from UNCOVER, eight have PRISM counterparts within 0.2\arcsec. Two of them did not pass the \texttt{grade=3} selection criterion and correspond to quiescent galaxies (e.g., DJA ID 12697; UNCOVER ID 23699; \texttt{grade=nan}). Three of them were already analyzed in Sect.~\ref{sec:spec_sel} and were discarded during the \texttt{Bagpipes} screening. The remaining three sources did not pass the broad Balmer-line criterion. 

From the 66 sources found in JADES, seven have PRISM counterparts within 0.2\arcsec. Two of them show \texttt{grade=nan}; from the remaining five sources, three did not pass the slope selection, and two were rejected by the broad Balmer-line criterion. None of the candidates from CANUCS show a PRISM counterpart. Table~\ref{tab:phot_dja} lists the DJA and photometric catalog identifiers of all these candidates.

Overall, the current spectroscopic coverage of our photometrically selected sample is very limited, with only 15 out of 271 sources ($\sim$5.5\%) having PRISM counterparts, four of which do not satisfy our spectroscopic quality criterion. Among the remaining sources, three were already discarded through spectral fitting with \texttt{Bagpipes}, while five did not meet our broad Balmer-line criterion. Further high-quality spectroscopic observations are thus required to characterize both the continuum shape and the Balmer-line profiles of the photometrically selected candidates.

\section{Results and discussion}
\label{sec:results}

\subsection{tLRD number counts}

As emphasized earlier, this work is intended as a pilot study rather than a complete census of the tLRD population. In the absence of a quantitative characterization of our selection function and completeness, the observed relative numbers of tLRDs and LRDs cannot be directly translated into intrinsic population fractions or used to place robust constraints on their relative lifetimes. 
The availability of NIRSpec/MSA spectroscopy depends on the target selection strategies of individual observing programs, which were not specifically designed to target tLRDs. This can significantly limit the number of tLRDs with available spectroscopic observations. 

Future wide-field slitless spectroscopic surveys with the Nancy Grace Roman Space Telescope could allow the identification of additional tLRD candidates at $z\sim2$. At higher redshifts, where the rest-frame optical coverage of PRISM is more limited, the rising optical continuum of LRDs makes them easier to identify than tLRDs, whose declining optical continuum may limit their detection to the brightest sources.

Despite these caveats, it is worth exploring the potential implications of the observed scarcity of tLRD candidates in the context of the proposed evolutionary scenario of \cite{Wang2026b}.
In this work, we found three tLRD candidates based on a parent sample of 37,290 NIRSpec PRISM spectra at $0.1<z<11$ from the DJA. In a previous paper, we identified 99 LRDs at $2<z<6$ based on the same parent sample and using the same selection criteria for compactness and broad Balmer line detection \citep{Merida2026b}. Given the potentially high contamination of our photometrically selected sample, we restrict the following analysis of the relative abundance of LRDs and tLRDs to our spectroscopic sample. We restrict this comparison to LRDs and tLRDs, as \citet{Wang2026b} do not provide predictions for the expected abundance with respect to LBDs.

Under the assumption of a statistical steady state, in which LRDs continuously form and evolve through the same evolutionary sequence, the relative abundance of LRDs and tLRDs should approximately reflect the ratio of the time spent in each phase (see Sect. 5.1 and Fig. 9 of \citealt{Wang2026b}).
Assuming comparable selection efficiencies for both populations (i.e., the most optimistic scenario), this yields $n_{\rm tLRD}/{n_{\rm LRD}}\simeq t_{\rm tLRD}/{t_{\rm LRD}}={1}/{33}$.
The fiducial model of \cite{Wang2026b}, adopting a BH feedback efficiency of $\eta_{\rm fbk}=0.01$ and an envelope retention efficiency of $f_{\rm env}=0.5$, predicts LRD and tLRD lifetimes of $\sim$10 and $\sim20$~Myr, respectively. This would translate into an expected population of approximately 198 tLRDs, nearly two orders of magnitude larger than the number of candidates identified in this work.
Reconciling the observed number counts with the fiducial model would therefore require a recovery efficiency for transitional systems of only $\sim1.5\%$ relative to that of LRDs. 

Alternatively, if selection effects were not responsible for this discrepancy, the models that come closest to reproducing the observed number ratio are those with high $\eta_{\rm fbk}$ and $f_{\rm env}$ (i.e., efficient BH feedback and high gas retention efficiencies). This regime would also predict relatively low BH masses during the LRD phase.

A further consideration is that the definition of the tLRD phase adopted by \citet{Wang2026b} does not necessarily coincide with the spectral signatures targeted in this work. In particular, the characteristic BB-like continuum may only be identifiable during a fraction of the predicted transitional phase. 

\subsection{Multi-wavelength properties of tLRD candidates}

Regardless of the uncertainties affecting the inferred number counts of tLRDs and the incompleteness of the selection, the physical properties of the identified candidates provide an additional avenue for testing the proposed evolutionary connection between LRDs and LBDs within the BH* framework.

All three of our spectroscopically identified tLRD candidates, as well as one of our photometrically identified candidates, are detected in the X-rays, with luminosities consistent with AGN activity. This is particularly meaningful given the characteristic X-ray weakness of both LRDs and LBDs \citep{Ananna2024,Maiolino2024,Scholtz2025}. Interestingly, \citet{Hviding2026} recently presented an X-ray-luminous source at $z=3.28$, dubbed the X-ray dot (XRD), as a potential LRD undergoing a transition towards a more conventional AGN. Its inferred effective temperature ($T\sim6,400$~K) is broadly compatible with temperatures expected during the evolution of the gaseous envelope proposed by \citet{Wang2026b}, although its overall spectral shape does not resemble the characteristic continuum predicted for the transitional phase explored in this work. \citet{Hviding2026} proposed that the X-ray emission could escape through optically thin sightlines while the gaseous envelope still dominates the rest-frame optical continuum. This theory would align with the interpretations provided for galaxies 1472 and 209777 in \cite{Ma2026} and \cite{Boonmee2026}, as well as for the object BBQSORS in \cite{Rodriguez2026b}.

If X-ray emission proves to be a common property of tLRDs, this would pose an interesting challenge to the proposed LRD--tLRD--LBD evolutionary sequence. In particular, it would require an explanation for why X-ray emission becomes observable during the transitional phase but is subsequently suppressed during the LBD phase. This is particularly relevant in light of recent radiative transfer models suggesting that LBDs represent lower-column-density counterparts of LRDs, while retaining sufficiently large gas column densities to suppress X-ray emission \citep{Sneppen2026c}.

An alternative possibility is that at least a fraction of LRDs directly evolve towards more conventional AGNs without undergoing an LBD phase. In this scenario, LBDs may trace a different evolutionary pathway or a different configuration of the gas surrounding the accreting BH, rather than representing a compulsory subsequent stage in LRD evolution.

However, a further potential challenge, this time concerning the evolutionary connection between LRDs and tLRD candidates themselves, arises from their dust content. Two of our three candidates exhibit inferred dust masses one to three orders of magnitude above the upper limit derived from stacked ALMA observations of LRDs \citep{Casey2025,Setton2025}. If these sources are indeed descendants of LRDs, their high dust reservoirs would need to be accounted for within the proposed evolutionary framework, potentially requiring significant dust enrichment or growth of the host galaxy during the transition. 

Another relevant difference concerns the bolometric luminosities of tLRDs. \citet{Geris2026} estimated a bolometric luminosity of $10^{46.31\pm0.55}$~erg~s$^{-1}$ for the tLRD candidate 209777, exceeding by $1-2$~dex the median bolometric luminosities of LRDs and LBDs in their sample ($10^{44.9}$ and $10^{44}$~erg~s$^{-1}$, respectively). Furthermore, the virial BH masses estimated by \citet{Boonmee2026} and \citet{Ma2026} for galaxies 209777 and 1472 ($\sim10^8-10^9$~$M_\odot$) are substantially higher than those reached during the transitional phase in the models explored by \citet{Wang2026b} ($\sim10^6-10^7$~$M_\odot$).

Taken together, the X-ray nature of these galaxies, their high bolometric luminosities, BH masses, and dust masses may indicate that these sources constitute a physically distinct population of AGN-hosting galaxies.
Although the small number of candidates identified in this exploratory study prevents us from drawing population-wide conclusions, their multi-wavelength properties highlight potential tensions with a simple, universal evolutionary sequence connecting LRDs and LBDs. 

\subsection{Alternative interpretations}

In light of the previous discussion, an alternative interpretation of these tLRD-like objects, independent of an evolutionary connection with LRDs or the presence of a gaseous envelope, is that they are dust-reddened AGN with unusual extinction curves, as also discussed by \citet{Boonmee2026} and \citet{Li2026}. In particular, a dust grain size distribution skewed towards very small grains could give rise to an extremely steep extinction curve in the UV, strongly suppressing the emission at shorter wavelengths while preserving the negative optical continuum slope of the underlying AGN. Under these circumstances, the resulting UV-to-optical continuum could mimic the characteristic BB-like shape expected from a gaseous envelope undergoing contraction and heating.

One possibility is that the population of tLRD-like objects is physically heterogeneous, comprising both genuine transitioning systems and dust-reddened AGN whose continua mimic the expected signatures of this evolutionary phase. However, alternative evolutionary pathways for LRDs that do not involve such a transitional phase should also be explored. In this regard, \citet{Ramos-Almeida2026} recently showed that the optical-to-infrared SED of a stack of LRDs can be reproduced within a conventional AGN framework by invoking a dust-reddened accretion disk and a dusty torus with a relatively low reprocessing efficiency compared to those of local Seyfert 1 galaxies. In this scenario, the apparent dust deficiency of LRDs does not necessarily require an alternative origin for their red optical continua. If such an interpretation holds, the subsequent evolution of LRDs may instead be governed by changes in the properties and geometry of the obscuring material, together with the growth of their host galaxies, rather than by the contraction and heating of an optically thick gaseous envelope.
Along similar lines, anisotropic geometries, such as those invoked in the super-Eddington Unification scenario, in which LRDs and LBDs are interpreted as the same underlying population viewed from different angles, may offer a promising alternative for understanding the nature of these enigmatic sources.

\section{Conclusions}
\label{sec:conclusions}

In this work, we investigated the potential evolutionary connection between LRDs and LBDs within the BH* framework by searching for transitional objects (tLRDs) following the predictions of \citet{Wang2026b}. In this scenario, the contraction and heating of the gaseous envelope surrounding the accreting BH give rise to an intermediate evolutionary phase characterized by a distinctive hot BB-like continuum. We explored the feasibility of identifying such objects using both spectroscopic and photometric data, investigated their physical properties, and discussed the implications of our findings for the proposed LRD--LBD evolutionary sequence. Our main results and conclusions are summarized below.

\begin{itemize}

\item Based on a parent sample of 37,290 JWST/NIRSpec PRISM spectra from the DAWN JWST Archive, we identified three tLRD candidates at $2<z<5$. Their spectra exhibit a flux excess at rest-frame $0.25-0.40\,\mu$m that cannot be reproduced by a combination of stellar, nebular, and AGN emission under our adopted modeling assumptions. The inclusion of a hot BB component provides a possible explanation for this excess, with temperatures of $\sim7,000-10,000$~K across the three candidates, depending on the adopted modeling.

\item We developed a photometric diagnostic, the $\beta'_{\rm blue}-\beta'_{\rm red}$ diagram, to select tLRD candidates. Applying this diagnostic to a sample of compact galaxies at $2<z<5$, we identified 271 photometric tLRD candidates. However, contamination from galaxies exhibiting Balmer breaks and evolved stellar populations severely limits the purity of this selection.

\item We investigated whether photometric SED fitting could help assess the tLRD nature of these photometrically-selected candidates. However, even under idealized photometric coverage, our Monte Carlo analysis of the three spectroscopically identified candidates reveals significant degeneracies between models with and without a BB component. Furthermore, a statistical preference for models incorporating a BB component does not necessarily imply that such a component is physically required. Our results highlight the importance of spectroscopy in establishing a reliable census of this population.

\item Under the assumption of a universal evolutionary sequence and comparable selection efficiencies, the ratio of LRDs to tLRDs is substantially lower than that expected from the fiducial model of \citet{Wang2026b}. Models invoking very efficient BH feedback and high gas retention efficiencies would be necessary to reproduce the observed ratio. However, the incompleteness of our selection and the potentially limited duration of the identifiable BB-like phase prevent us from drawing further conclusions.

\item All three spectroscopically identified tLRD candidates, as well as one of our photometric candidates, have X-ray counterparts with luminosities consistent with AGN activity, contrasting with the characteristic X-ray weakness of both LRDs and LBDs. Two of the spectroscopic candidates also exhibit dust masses one to three orders of magnitude above the upper limit derived from stacked ALMA observations of LRDs. Moreover, their high inferred BH masses ($\sim10^8-10^9\,M_\odot$) substantially exceed those reached during the transitional phase in the models explored by \citet{Wang2026b}.

\end{itemize}

Taken together, the low observed abundance of tLRD candidates and their contrasting physical properties raise questions about whether the contraction and heating of a gaseous envelope constitute a common evolutionary pathway connecting LRDs and LBDs. While our results do not rule out this scenario, they motivate the exploration of alternative scenarios.

\begin{acknowledgements}
This research was enabled by Canadian Space Agency grants 18JWST-GTO1 and 24JWGO3A12 and Natural Sciences and Engineering Research Council (NSERC) of Canada grants RGPIN-2020-06023, RGPAS-2020-00065, and RGPIN-2026-08047. MB acknowledges support from the ERC Grant FIRSTLIGHT, the Slovenian national research agency ARIS through grants N1-0238 and P1-0188, and the program HST-GO-16667, provided through a grant from the STScI under NASA contract NAS5-26555. GN acknowledges support from the Canadian Space Agency under a contract with NRC Herzberg Astronomy and Astrophysics.
This research used the Canadian Advanced Network For Astronomy Research (CANFAR) platform operated in partnership by the Canadian Astronomy Data Center and The Digital Research Alliance of Canada with support from the National Research Council of Canada, the
Canadian Space Agency, CANARIE, and the Canada Foundation for Innovation.
This work is based on observations made with the NASA/ESA/CSA \textit{James Webb} Space Telescope. The data were obtained from the Mikulski Archive for Space Telescopes at the Space Telescope Science Institute, which is operated by the Association of Universities for Research in Astronomy, Inc., under NASA contract NAS 5-03127 for JWST. 
These observations are associated with programs ERS-1345; GTO-1180, 1181, 1210, 1286, GO-1895, 1963; GO-4598; GO-1837; GO-7814; GO-4750, 6434; GO-5398; GO-2079; GO-6882; GO-1433; GO-2073; ERS-1324; GO-2028; GTO-1176, 2738; GTO-1208, GO-3362; GO-2561; GO-5105; GO-2514; GO-4233; GTO-1211; GO-6398; GO-5224; GO-2198; DD-6585; DD-2750; GO-4106; and 2013.1.00566.S. JADES DR5 includes NIRCam data from JWST programs 1176, 1180, 1181, 1210, 1264, 1283, 1286, 1287, 1895, 1963, 2079, 2198, 2514, 2516, 2674, 3215, 3577, 3990, 4540, 4762, 5398, 5997, 6434, 6511, and 6541. The data products presented herein were retrieved from the Dawn JWST Archive (DJA). DJA is an initiative of the Cosmic Dawn Center (DAWN), which is funded by the Danish National Research Foundation under grant DNRF140.
\end{acknowledgements}

\bibliographystyle{aa}
\bibliography{tlrds}

@ARTICLE{Kocevski2018,
       author = {{Kocevski}, Dale D. and {Hasinger}, Guenther and {Brightman}, Murray and {Nandra}, Kirpal and {Georgakakis}, Antonis and {Cappelluti}, Nico and {Civano}, Francesca and {Li}, Yuxuan and {Li}, Yanxia and {Aird}, James and et al.},
        title = "{X-UDS: The Chandra Legacy Survey of the UKIDSS Ultra Deep Survey Field}",
      journal = {\apjs},
         year = 2018,
        month = jun,
       volume = {236},
       number = {2},
          eid = {48},
        pages = {48},
          doi = {10.3847/1538-4365/aab9b4},
archivePrefix = {arXiv},
       eprint = {1809.08240},
 primaryClass = {astro-ph.GA},
       adsurl = {https://scixplorer.org/abs/2018ApJS..236...48K}
}

@ARTICLE{Zhang2026,
       author = {{Zhang}, Chenxuan and {Zhang}, Huanian and {Wu}, Qingwen and {Ho}, Luis C. and {Wang}, Jian-Min},
        title = "{Reduced incidence of little red dots at z < 3 based on number density and halo mass evolution}",
      journal = {Nature Astronomy},
         year = 2026,
        month = oct,
          doi = {10.1038/s41550-026-03001-6},
archivePrefix = {arXiv},
       eprint = {2606.02773},
 primaryClass = {astro-ph.GA},
       adsurl = {https://scixplorer.org/abs/2026NatAs.tmp..229Z}
}

@ARTICLE{Zhong2026,
       author = {{Zhong}, Yuxing and {Chen}, Xiaoyang and {Ichikawa}, Kohei and {Kong}, Youwen and {Aoki}, Kentaro and {Yamada}, Satoshi and {Nagao}, Tohru and {Kido}, Daisaburo and {Kawaguchi}, Toshihiro and {Matsuoka}, Yoshiki and et al.},
        title = "{Blackbody Quasar and Radio Source (BBQSORS): A Candidate of Transitional Little Red Dots with a T {\ensuremath{\sim}} {}10$^{4}$ K Blackbody Spectrum}",
      journal = {\apjl},
         year = 2026,
        month = jun,
       volume = {1004},
       number = {1},
          eid = {L2},
        pages = {L2},
          doi = {10.3847/2041-8213/ae633b},
archivePrefix = {arXiv},
       eprint = {2603.13736},
 primaryClass = {astro-ph.GA},
       adsurl = {https://ui.adsabs.harvard.edu/abs/2026ApJ..1004L...2Z}
}

@ARTICLE{Madau2026b,
       author = {{Madau}, Piero and {Maiolino}, Roberto},
        title = "{Little red dots as obscured little blue dots: Relative abundances, luminosities, and black hole masses}",
      journal = {\aap},
         year = 2026,
        month = oct,
       volume = {715},
          eid = {A15},
        pages = {A15},
          doi = {10.1051/0004-6361/202660815},
archivePrefix = {arXiv},
       eprint = {2605.05074},
 primaryClass = {astro-ph.GA},
       adsurl = {https://ui.adsabs.harvard.edu/abs/2026A&A...715A..15M}
}

@ARTICLE{Wang2026b,
       author = {{Wang}, Zihao and {Inayoshi}, Kohei},
        title = "{How Little Red Dots Turn Blue: Evolution of Kelvin-Helmholtz Contracting Black Hole Envelopes and Observational Diagnostics}",
      journal = {arXiv e-prints},
         year = 2026,
        month = oct,
          eid = {arXiv:2610.20709},
        pages = {arXiv:2610.20709},
          doi = {10.48550/arXiv.2610.20709},
archivePrefix = {arXiv},
       eprint = {2610.20709},
 primaryClass = {astro-ph.GA},
       adsurl = {https://ui.adsabs.harvard.edu/abs/2026arXiv261020709W}
}

@ARTICLE{Geris2026,
       author = {{Geris}, Sophia and {Maiolino}, Roberto and {Ji}, Xihan and {Risaliti}, Guido and {Lanzuisi}, Giorgio and {D'Eugenio}, Francesco and {Isobe}, Yuki and {Jones}, Gareth and {Harshan}, Anishya and {Brazzini}, Matilde and et al.},
        title = "{Little Red and Blue Dots: AGN-excited narrow lines, Lyman-$α$ emission, and resemblance to standard quasars}",
      journal = {arXiv e-prints},
         year = 2026,
        month = jun,
          eid = {arXiv:2606.21614},
        pages = {arXiv:2606.21614},
          doi = {10.48550/arXiv.2606.21614},
archivePrefix = {arXiv},
       eprint = {2606.21614},
 primaryClass = {astro-ph.GA},
       adsurl = {https://ui.adsabs.harvard.edu/abs/2026arXiv260621614G},
      note={submitted}
}

@ARTICLE{Sok2026,
       author = {{Sok}, Visal and {Nelson}, Erica J. and {Begelman}, Mitchell C. and {Dexter}, Jason and {D'Eugenio}, Francesco and {Greene}, Jenny E. and {Leja}, Joel and {Whitaker}, Katherine E. and {Bunker}, Andrew J. and {P{\'e}rez-Gonz{\'a}lez}, Pablo G. and {Rinaldi}, Pierluigi and {Torralba}, Alberto and {{\"U}bler}, Hannah},
        title = "{Constraints on the Gas Geometry Surrounding Little Red Dots through Narrow-Line Diagnostics}",
      journal = {arXiv e-prints},
         year = 2026,
        month = jun,
          eid = {arXiv:2606.23778},
        pages = {arXiv:2606.23778},
          doi = {10.48550/arXiv.2606.23778},
archivePrefix = {arXiv},
       eprint = {2606.23778},
 primaryClass = {astro-ph.GA},
       adsurl = {https://ui.adsabs.harvard.edu/abs/2026arXiv260623778S},
      note = {submitted to ApJ}
}

@ARTICLE{Maiolino2025,
       author = {{Maiolino}, Roberto and {Risaliti}, Guido and {Signorini}, Matilde and {Trefoloni}, Bartolomeo and {Juod{\v{z}}balis}, Ignas and {Scholtz}, Jan and {{\"U}bler}, Hannah and {D'Eugenio}, Francesco and {Carniani}, Stefano and {Fabian}, Andy and {Ji}, Xihan and {Mazzolari}, Giovanni and {Bertola}, Elena and {Brusa}, Marcella and {Bunker}, Andrew J. and {Charlot}, Stephane and {Comastri}, Andrea and {Cresci}, Giovanni and {DeCoursey}, Christa Noel and {Egami}, Eiichi and {Fiore}, Fabrizio and {Gilli}, Roberto and {Perna}, Michele and {Tacchella}, Sandro and {Venturi}, Giacomo},
        title = "{JWST meets Chandra: a large population of Compton thick, feedback-free, and intrinsically X-ray weak AGN, with a sprinkle of SNe}",
      journal = {\mnras},
         year = 2025,
        month = apr,
       volume = {538},
       number = {3},
        pages = {1921-1943},
          doi = {10.1093/mnras/staf359},
archivePrefix = {arXiv},
       eprint = {2405.00504},
 primaryClass = {astro-ph.GA},
       adsurl = {https://ui.adsabs.harvard.edu/abs/2025MNRAS.538.1921M}
}

@ARTICLE{Ma2026,
       author = {{Ma}, Zheng and {Zhu}, Yongda and {Ji}, Zhiyuan and {Egami}, Eiichi and {Rieke}, Marcia J. and {Fan}, Xiaohui and {Lyu}, Jianwei and {Rieke}, George H. and {Sun}, Fengwu and {Sun}, Yang and et al.},
        title = "{A quasar hatching from a buried red phase at z = 3.7}",
      journal = {arXiv e-prints},
         year = 2026,
        month = jul,
          eid = {arXiv:2607.22966},
        pages = {arXiv:2607.22966},
          doi = {10.48550/arXiv.2607.22966},
archivePrefix = {arXiv},
       eprint = {2607.22966},
 primaryClass = {astro-ph.GA},
       adsurl = {https://ui.adsabs.harvard.edu/abs/2026arXiv260722966M}
}

@book{Kippenhahn2012,
    author    = {Kippenhahn, Rudolf and Weigert, Alfred and Weiss, Achim},
    title     = {Stellar Structure and Evolution},
    year      = {2012},
    publisher = {Springer},
    edition   = {2},
    doi       = {10.1007/978-3-642-30304-3}
}

@ARTICLE{Naidu2026,
       author = {{Naidu}, Rohan P. and {Matthee}, Jorryt and {de Graaff}, Anna and {Torralba}, Alberto and {Ashall}, Chris and {Katz}, Harley and {Chisholm}, John and {Brammer}, Gabriel and {Dessart}, Luc and {Eilers}, Anna-Christina and et al.},
        title = "{Little Red Dots as Intermediate Mass, Super-Eddington Engines: Insights from Type IIn Supernovae and The 1837-1856 Great Eruption of $η$ Carinae}",
      journal = {arXiv e-prints},
         year = 2026,
        month = jun,
          eid = {arXiv:2606.30711},
        pages = {arXiv:2606.30711},
          doi = {10.48550/arXiv.2606.30711},
archivePrefix = {arXiv},
       eprint = {2606.30711},
 primaryClass = {astro-ph.GA},
       adsurl = {https://ui.adsabs.harvard.edu/abs/2026arXiv260630711N},
      note = {Submitted to the Open Journal of Astrophysics}
}

@ARTICLE{Sneppen2026d,
       author = {{Sneppen}, Albert and {Watson}, Darach and {Ivey}, Lucy R. and {Heintz}, Kasper E. and {Cameron}, Alex J. and {Witstok}, Joris and {Rusakov}, Vadim and {Matthews}, James H. and {Damgaard}, Rasmus and {Nikopoulos}, Georgios and et al.},
        title = "{UV spectra of little red dots: Broad-line N/C, gas recycling and black hole masses}",
      journal = {arXiv e-prints},
         year = 2026,
        month = nov,
          eid = {arXiv:2611.05349},
        pages = {arXiv:2611.05349},
          doi = {10.48550/arXiv.2611.05349},
archivePrefix = {arXiv},
       eprint = {2611.05349},
 primaryClass = {astro-ph.GA},
       adsurl = {https://scixplorer.org/abs/2026arXiv261105349S}
}

@ARTICLE{Sneppen2026b,
       author = {{Sneppen}, A. and {Watson}, D. and {Matthews}, J.~H. and {Nikopoulos}, G. and {Allen}, N. and {Brammer}, G. and {Damgaard}, R. and {Heintz}, K.~E. and {Knigge}, C. and {Long}, K.~S. and {Rusakov}, V. and {Sim}, S.~A. and {Witstok}, J.},
        title = "{Inside the cocoon: a comprehensive explanation of the spectra of Little Red Dots}",
      journal = {arXiv e-prints},
         year = 2026,
        month = jan,
          eid = {arXiv:2601.18864},
        pages = {arXiv:2601.18864},
          doi = {10.48550/arXiv.2601.18864},
archivePrefix = {arXiv},
       eprint = {2601.18864},
 primaryClass = {astro-ph.GA},
       adsurl = {https://ui.adsabs.harvard.edu/abs/2026arXiv260118864S},
      note = {Accepted for publication in A\&A}
}

@ARTICLE{Hviding2026,
       author = {{Hviding}, Raphael E. and {de Graaff}, Anna and {Liu}, Hanpu and {Goulding}, Andy D. and {Ma}, Yilun and {Greene}, Jenny E. and {Boogaard}, Leindert A. and {Bunker}, Andrew J. and {Cleri}, Nikko J. and {Franx}, Marijn and {Hirschmann}, Michaela and {Leja}, Joel and {Matthee}, Jorryt and {Naidu}, Rohan P. and {Setton}, David J. and {{\"U}bler}, Hannah and {Venturi}, Giacomo and {Wang}, Bingjie},
        title = "{The X-Ray Dot: Exotic Dust or a Late-stage Little Red Dot?}",
      journal = {\apjl},
         year = 2026,
        month = mar,
       volume = {1000},
       number = {1},
          eid = {L18},
        pages = {L18},
          doi = {10.3847/2041-8213/ae4c88},
archivePrefix = {arXiv},
       eprint = {2601.09778},
 primaryClass = {astro-ph.GA},
       adsurl = {https://ui.adsabs.harvard.edu/abs/2026ApJ..1000L..18H}
}

@ARTICLE{Hviding2025,
       author = {{Hviding}, Raphael E. and {de Graaff}, Anna and {Miller}, Tim B. and {Setton}, David J. and {Greene}, Jenny E. and {Labb{\'e}}, Ivo and {Brammer}, Gabriel and {Bezanson}, Rachel and {Boogaard}, Leindert A. and {Cleri}, Nikko J. and {Leja}, Joel and {Maseda}, Michael V. and {McConachie}, Ian and {Matthee}, Jorryt and {Naidu}, Rohan P. and {Oesch}, Pascal A. and {Wang}, Bingjie and {Whitaker}, Katherine E. and {Williams}, Christina C.},
        title = "{RUBIES: A spectroscopic census of little red dots: All point sources with v-shaped continua have broad lines}",
      journal = {\aap},
         year = 2025,
        month = oct,
       volume = {702},
          eid = {A57},
        pages = {A57},
          doi = {10.1051/0004-6361/202555816},
archivePrefix = {arXiv},
       eprint = {2506.05459},
 primaryClass = {astro-ph.GA},
       adsurl = {https://ui.adsabs.harvard.edu/abs/2025A&A...702A..57H}
}

@ARTICLE{Merida2025,
       author = {{M{\'e}rida}, Rosa M. and {Gaspar}, Gaia and {Sawicki}, Marcin and {Asada}, Yoshihisa and {Desprez}, Guillaume and {Rihtar{\v{s}}i{\v{c}}}, Gregor and {Antwi-Danso}, Jacqueline and {Tripodi}, Roberta and {Willott}, Chris J. and {Brada{\v{c}}}, Maru{\v{s}}a and {Brammer}, Gabriel B. and {Iyer}, Kartheik G. and {Martis}, Nicholas S. and {Muzzin}, Adam and {Noirot}, Ga{\"e}l and {Sarrouh}, Ghassan T.~E. and {Markov}, Vladan},
        title = "{Possible environmental quenching in an interacting little red dot pair at z {\ensuremath{\sim}} 7}",
      journal = {\aap},
         year = 2025,
        month = jun,
       volume = {698},
          eid = {A317},
        pages = {A317},
          doi = {10.1051/0004-6361/202553943},
archivePrefix = {arXiv},
       eprint = {2501.17925},
 primaryClass = {astro-ph.GA},
       adsurl = {https://ui.adsabs.harvard.edu/abs/2025A&A...698A.317M}
}

@ARTICLE{Jakobsen2022,
       author = {{Jakobsen}, P. and {Ferruit}, P. and {Alves de Oliveira}, C. and {Arribas}, S. and {Bagnasco}, G. and {Barho}, R. and {Beck}, T.~L. and {Birkmann}, S. and {B{\"o}ker}, T. and {Bunker}, A.~J. and {Charlot}, S. and {de Jong}, P. and {de Marchi}, G. and {Ehrenwinkler}, R. and {Falcolini}, M. and {Fels}, R. and {Franx}, M. and {Franz}, D. and {Funke}, M. and {Giardino}, G. and {Gnata}, X. and {Holota}, W. and {Honnen}, K. and {Jensen}, P.~L. and {Jentsch}, M. and {Johnson}, T. and {Jollet}, D. and {Karl}, H. and {Kling}, G. and {K{\"o}hler}, J. and {Kolm}, M. -G. and {Kumari}, N. and {Lander}, M.~E. and {Lemke}, R. and {L{\'o}pez-Caniego}, M. and {L{\"u}tzgendorf}, N. and {Maiolino}, R. and {Manjavacas}, E. and {Marston}, A. and {Maschmann}, M. and {Maurer}, R. and {Messerschmidt}, B. and {Moseley}, S.~H. and {Mosner}, P. and {Mott}, D.~B. and {Muzerolle}, J. and {Pirzkal}, N. and {Pittet}, J. -F. and {Plitzke}, A. and {Posselt}, W. and {Rapp}, B. and {Rauscher}, B.~J. and {Rawle}, T. and {Rix}, H. -W. and {R{\"o}del}, A. and {Rumler}, P. and {Sabbi}, E. and {Salvignol}, J. -C. and {Schmid}, T. and {Sirianni}, M. and {Smith}, C. and {Strada}, P. and {te Plate}, M. and {Valenti}, J. and {Wettemann}, T. and {Wiehe}, T. and {Wiesmayer}, M. and {Willott}, C.~J. and {Wright}, R. and {Zeidler}, P. and {Zincke}, C.},
        title = "{The Near-Infrared Spectrograph (NIRSpec) on the James Webb Space Telescope. I. Overview of the instrument and its capabilities}",
      journal = {\aap},
         year = 2022,
        month = may,
       volume = {661},
          eid = {A80},
        pages = {A80},
          doi = {10.1051/0004-6361/202142663},
archivePrefix = {arXiv},
       eprint = {2202.03305},
 primaryClass = {astro-ph.IM},
       adsurl = {https://ui.adsabs.harvard.edu/abs/2022A&A...661A..80J}
}

@ARTICLE{Greene2024,
       author = {{Greene}, Jenny E. and {Labbe}, Ivo and {Goulding}, Andy D. and {Furtak}, Lukas J. and {Chemerynska}, Iryna and {Kokorev}, Vasily and {Dayal}, Pratika and {Volonteri}, Marta and {Williams}, Christina C. and {Wang}, Bingjie and {Setton}, David J. and {Burgasser}, Adam J. and {Bezanson}, Rachel and {Atek}, Hakim and {Brammer}, Gabriel and {Cutler}, Sam E. and {Feldmann}, Robert and {Fujimoto}, Seiji and {Glazebrook}, Karl and {de Graaff}, Anna and {Khullar}, Gourav and {Leja}, Joel and {Marchesini}, Danilo and {Maseda}, Michael V. and {Matthee}, Jorryt and {Miller}, Tim B. and {Naidu}, Rohan P. and {Nanayakkara}, Themiya and {Oesch}, Pascal A. and {Pan}, Richard and {Papovich}, Casey and {Price}, Sedona H. and {van Dokkum}, Pieter and {Weaver}, John R. and {Whitaker}, Katherine E. and {Zitrin}, Adi},
        title = "{UNCOVER Spectroscopy Confirms the Surprising Ubiquity of Active Galactic Nuclei in Red Sources at z > 5}",
      journal = {\apj},
         year = 2024,
        month = mar,
       volume = {964},
       number = {1},
          eid = {39},
        pages = {39},
          doi = {10.3847/1538-4357/ad1e5f},
archivePrefix = {arXiv},
       eprint = {2309.05714},
 primaryClass = {astro-ph.GA},
       adsurl = {https://ui.adsabs.harvard.edu/abs/2024ApJ...964...39G}
}

@ARTICLE{Larson2023,
       author = {{Larson}, Rebecca L. and {Hutchison}, Taylor A. and {Bagley}, Micaela and {Finkelstein}, Steven L. and {Yung}, L.~Y. Aaron and {Somerville}, Rachel S. and {Hirschmann}, Michaela and {Brammer}, Gabriel and {Holwerda}, Benne W. and {Papovich}, Casey and {Morales}, Alexa M. and {Wilkins}, Stephen M.},
        title = "{Spectral Templates Optimal for Selecting Galaxies at z > 8 with the JWST}",
      journal = {\apj},
         year = 2023,
        month = dec,
       volume = {958},
       number = {2},
          eid = {141},
        pages = {141},
          doi = {10.3847/1538-4357/acfed4},
archivePrefix = {arXiv},
       eprint = {2211.10035},
 primaryClass = {astro-ph.GA},
       adsurl = {https://ui.adsabs.harvard.edu/abs/2023ApJ...958..141L}
}

@ARTICLE{Williams2024,
       author = {{Williams}, Christina C. and {Alberts}, Stacey and {Ji}, Zhiyuan and {Hainline}, Kevin N. and {Lyu}, Jianwei and {Rieke}, George and {Endsley}, Ryan and {Suess}, Katherine A. and {Sun}, Fengwu and {Johnson}, Benjamin D. and {Florian}, Michael and {Shivaei}, Irene and {Rujopakarn}, Wiphu and {Baker}, William M. and {Bhatawdekar}, Rachana and {Boyett}, Kristan and {Bunker}, Andrew J. and {Cameron}, Alex J. and {Carniani}, Stefano and {Charlot}, Stephane and {Curtis-Lake}, Emma and {DeCoursey}, Christa and {de Graaff}, Anna and {Egami}, Eiichi and {Eisenstein}, Daniel J. and {Gibson}, Justus L. and {Hausen}, Ryan and {Helton}, Jakob M. and {Maiolino}, Roberto and {Maseda}, Michael V. and {Nelson}, Erica J. and {P{\'e}rez-Gonz{\'a}lez}, Pablo G. and {Rieke}, Marcia J. and {Robertson}, Brant E. and {Saxena}, Aayush and {Tacchella}, Sandro and {Willmer}, Christopher N.~A. and {Willott}, Chris J.},
        title = "{The Galaxies Missed by Hubble and ALMA: The Contribution of Extremely Red Galaxies to the Cosmic Census at 3 < z < 8}",
      journal = {\apj},
         year = 2024,
        month = jun,
       volume = {968},
       number = {1},
          eid = {34},
        pages = {34},
          doi = {10.3847/1538-4357/ad3f17},
archivePrefix = {arXiv},
       eprint = {2311.07483},
 primaryClass = {astro-ph.GA},
       adsurl = {https://ui.adsabs.harvard.edu/abs/2024ApJ...968...34W}
}

@ARTICLE{Labbe2023,
       author = {{Labb{\'e}}, Ivo and {van Dokkum}, Pieter and {Nelson}, Erica and {Bezanson}, Rachel and {Suess}, Katherine A. and {Leja}, Joel and {Brammer}, Gabriel and {Whitaker}, Katherine and {Mathews}, Elijah and {Stefanon}, Mauro and {Wang}, Bingjie},
        title = "{A population of red candidate massive galaxies  600 Myr after the Big Bang}",
      journal = {\nat},
         year = 2023,
        month = apr,
       volume = {616},
       number = {7956},
        pages = {266-269},
          doi = {10.1038/s41586-023-05786-2},
archivePrefix = {arXiv},
       eprint = {2207.12446},
 primaryClass = {astro-ph.GA},
       adsurl = {https://ui.adsabs.harvard.edu/abs/2023Natur.616..266L}
}

@ARTICLE{Labbe2025,
       author = {{Labbe}, Ivo and {Greene}, Jenny E. and {Bezanson}, Rachel and {Fujimoto}, Seiji and {Furtak}, Lukas J. and {Goulding}, Andy D. and {Matthee}, Jorryt and {Naidu}, Rohan P. and {Oesch}, Pascal A. and {Atek}, Hakim and {Brammer}, Gabriel and {Chemerynska}, Iryna and {Coe}, Dan and {Cutler}, Sam E. and {Dayal}, Pratika and {Feldmann}, Robert and {Franx}, Marijn and {Glazebrook}, Karl and {Leja}, Joel and {Maseda}, Michael and {Marchesini}, Danilo and {Nanayakkara}, Themiya and {Nelson}, Erica J. and {Pan}, Richard and {Papovich}, Casey and {Price}, Sedona H. and {Suess}, Katherine A. and {Wang}, Bingjie and {Weaver}, John R. and {Whitaker}, Katherine E. and {Williams}, Christina C. and {Zitrin}, Adi},
        title = "{UNCOVER: Candidate Red Active Galactic Nuclei at 3 < z < 7 with JWST and ALMA}",
      journal = {\apj},
         year = 2025,
        month = jan,
       volume = {978},
       number = {1},
          eid = {92},
        pages = {92},
          doi = {10.3847/1538-4357/ad3551},
archivePrefix = {arXiv},
       eprint = {2306.07320},
 primaryClass = {astro-ph.GA},
       adsurl = {https://ui.adsabs.harvard.edu/abs/2025ApJ...978...92L}
}

@ARTICLE{Maiolino2024,
       author = {{Maiolino}, Roberto and {Scholtz}, Jan and {Curtis-Lake}, Emma and {Carniani}, Stefano and {Baker}, William and {de Graaff}, Anna and {Tacchella}, Sandro and {{\"U}bler}, Hannah and {D'Eugenio}, Francesco and {Witstok}, Joris and {Curti}, Mirko and {Arribas}, Santiago and {Bunker}, Andrew J. and {Charlot}, St{\'e}phane and {Chevallard}, Jacopo and {Eisenstein}, Daniel J. and {Egami}, Eiichi and {Ji}, Zhiyuan and {Jones}, Gareth C. and {Lyu}, Jianwei and {Rawle}, Tim and {Robertson}, Brant and {Rujopakarn}, Wiphu and {Perna}, Michele and {Sun}, Fengwu and {Venturi}, Giacomo and {Williams}, Christina C. and {Willott}, Chris},
        title = "{JADES: The diverse population of infant black holes at 4 < z < 11: Merging, tiny, poor, but mighty}",
      journal = {\aap},
         year = 2024,
        month = nov,
       volume = {691},
          eid = {A145},
        pages = {A145},
          doi = {10.1051/0004-6361/202347640},
archivePrefix = {arXiv},
       eprint = {2308.01230},
 primaryClass = {astro-ph.GA},
       adsurl = {https://ui.adsabs.harvard.edu/abs/2024A&A...691A.145M}
}

@MISC{Dunlop2021,
       author = {{Dunlop}, James S. and {Abraham}, Roberto G. and {Ashby}, Matthew L.~N. and {Bagley}, Micaela and {Best}, Philip N. and {Bongiorno}, Angela and {Bouwens}, Rychard and {Bowler}, Rebecca A.~A. and {Brammer}, Gabriel and {Bremer}, Malcolm and et al.},
        title = "{PRIMER: Public Release IMaging for Extragalactic Research}",
 howpublished = {JWST Proposal. Cycle 1, ID. \#1837},
         year = 2021,
        month = mar,
        pages = {1837},
       adsurl = {https://scixplorer.org/abs/2021jwst.prop.1837D}
}

@ARTICLE{Wang2024b,
       author = {{Wang}, Feige and {Yang}, Jinyi and {Hennawi}, Joseph F. and {Fan}, Xiaohui and {Yue}, Minghao and {Ba{\~n}ados}, Eduardo and {Bechtel}, Shane and {Bian}, Fuyan and {Bosman}, Sarah and {Champagne}, Jaclyn B. and et al.},
        title = "{A Massive Protocluster Anchored by a Luminous Quasar at z = 6.63}",
      journal = {\apjl},
         year = 2024,
        month = feb,
       volume = {962},
       number = {1},
          eid = {L11},
        pages = {L11},
          doi = {10.3847/2041-8213/ad20ef},
archivePrefix = {arXiv},
       eprint = {2402.01844},
 primaryClass = {astro-ph.GA},
       adsurl = {https://scixplorer.org/abs/2024ApJ...962L..11W}
}

@ARTICLE{Treu2022,
       author = {{Treu}, T. and {Roberts-Borsani}, G. and {Bradac}, M. and {Brammer}, G. and {Fontana}, A. and {Henry}, A. and {Mason}, C. and {Morishita}, T. and {Pentericci}, L. and {Wang}, X. and et al.},
        title = "{The GLASS-JWST Early Release Science Program. I. Survey Design and Release Plans}",
      journal = {\apj},
         year = 2022,
        month = aug,
       volume = {935},
       number = {2},
          eid = {110},
        pages = {110},
          doi = {10.3847/1538-4357/ac8158},
archivePrefix = {arXiv},
       eprint = {2206.07978},
 primaryClass = {astro-ph.GA},
       adsurl = {https://scixplorer.org/abs/2022ApJ...935..110T}
}

@MISC{Fujimoto2025,
       author = {{Fujimoto}, Seiji and {Coe}, Dan and {Abdurro'uf}, Abdurro'uf and {Abraham}, Roberto G. and {Adamo}, Angela and {Akins}, Hollis and {Amorin}, Ricardo and {Arrabal Haro}, Pablo and {Asada}, Yoshihisa and {Atek}, Hakim and et al.},
        title = "{Vast Exploration for Nascent, Unexplored Sources (VENUS)}",
 howpublished = {JWST Proposal. Cycle 4, ID. \#6882},
         year = 2025,
        month = mar,
        pages = {6882},
       adsurl = {https://scixplorer.org/abs/2025jwst.prop.6882F}
}

@ARTICLE{Bagley2024,
       author = {{Bagley}, Micaela B. and {Pirzkal}, Nor and {Finkelstein}, Steven L. and {Papovich}, Casey and {Berg}, Danielle A. and {Lotz}, Jennifer M. and {Leung}, Gene C.~K. and {Ferguson}, Henry C. and {Koekemoer}, Anton M. and {Dickinson}, Mark and et al.},
        title = "{The Next Generation Deep Extragalactic Exploratory Public (NGDEEP) Survey}",
      journal = {\apjl},
         year = 2024,
        month = apr,
       volume = {965},
       number = {1},
          eid = {L6},
        pages = {L6},
          doi = {10.3847/2041-8213/ad2f31},
archivePrefix = {arXiv},
       eprint = {2302.05466},
 primaryClass = {astro-ph.GA},
       adsurl = {https://scixplorer.org/abs/2024ApJ...965L...6B}
}

@MISC{Kartaltepe2024,
       author = {{Kartaltepe}, Jeyhan and {Rafelski}, Marc and {Alavi}, Anahita and {Amorin}, Ricardo and {Arrabal Haro}, Pablo and {Atek}, Hakim and {Bagley}, Micaela and {Barro}, Guillermo and {Battisti}, Andrew J. and {Burgasser}, Adam J. and et al.},
        title = "{POPPIES: The Public Observation Pure Parallel Infrared Emission-Line Survey}",
 howpublished = {JWST Proposal. Cycle 3, ID. \#5398},
         year = 2024,
        month = feb,
        pages = {5398},
       adsurl = {https://scixplorer.org/abs/2024jwst.prop.5398K}
}

@ARTICLE{Sun2025,
       author = {{Sun}, Fengwu and {Fudamoto}, Yoshinobu and {Lin}, Xiaojing and {Helton}, Jakob M. and {Hsiao}, Tiger Yu-Yang and {Egami}, Eiichi and {Akhtarkavan}, Arshia and {Bunker}, Andrew J. and {Cai}, Zheng and {DeCoursey}, Christa and et al.},
        title = "{Slitless Areal Pure-Parallel HIgh-Redshift Emission Survey (SAPPHIRES): Early Data Release of Deep JWST/NIRCam Images and Spectra in MACS J0416 Parallel Field}",
      journal = {arXiv e-prints},
         year = 2025,
        month = mar,
          eid = {arXiv:2503.15587},
        pages = {arXiv:2503.15587},
          doi = {10.48550/arXiv.2503.15587},
archivePrefix = {arXiv},
       eprint = {2503.15587},
 primaryClass = {astro-ph.GA},
       adsurl = {https://scixplorer.org/abs/2025arXiv250315587S},
      note = {Submitted to ApJS}
}

@ARTICLE{Madau2026d,
       author = {{Madau}, Piero and {Maiolino}, Roberto and {Ji}, Xihan and {Lin}, Xiaojing and {Fan}, Xiaohui},
        title = "{Lord/Egg of the LRDs: One geometry for its many faces}",
      journal = {arXiv e-prints},
         year = 2026,
        month = nov,
          eid = {arXiv:2611.22316},
        pages = {arXiv:2611.22316},
archivePrefix = {arXiv},
       eprint = {2611.22316},
 primaryClass = {astro-ph.GA},
       adsurl = {https://scixplorer.org/abs/2026arXiv261122316M},
      note = {submitted}
}

@ARTICLE{Mascia2026,
       author = {{Mascia}, Sara and {Matthee}, Jorryt and {Torralba}, Alberto and {Greene}, Jenny E. and {Eilers}, Anna-Christina and {Iani}, Edoardo and {Naidu}, Rohan P.},
        title = "{The ionizing properties of JWST's compact broad-line emitters}",
      journal = {arXiv e-prints},
         year = 2026,
        month = aug,
          eid = {arXiv:2608.25021},
        pages = {arXiv:2608.25021},
          doi = {10.48550/arXiv.2608.25021},
archivePrefix = {arXiv},
       eprint = {2608.25021},
 primaryClass = {astro-ph.GA},
       adsurl = {https://scixplorer.org/abs/2026arXiv260825021M},
      note = {Submitted to A\&A}
}

@ARTICLE{Tang2026,
       author = {{Tang}, Mengtao and {Stark}, Daniel P. and {Mason}, Charlotte A. and {Chen}, Zuyi and {Jones}, Tucker and {Searle Grannis}, Sarah and {Senchyna}, Peter and {Whitler}, Lily and {Keerthi Vasan G.}, C. and {Gelli}, Viola},
        title = "{SPURS: An Ultra-deep View Inside the Compact, Nitrogen-Enriched Nuclei of Little Red Dots}",
      journal = {arXiv e-prints},
         year = 2026,
        month = sep,
          eid = {arXiv:2609.11094},
        pages = {arXiv:2609.11094},
          doi = {10.48550/arXiv.2609.11094},
archivePrefix = {arXiv},
       eprint = {2609.11094},
 primaryClass = {astro-ph.GA},
       adsurl = {https://scixplorer.org/abs/2026arXiv260911094T},
      note = {submitted to ApJ}
}

@ARTICLE{Labbe2024environment,
       author = {{Labbe}, Ivo and {Greene}, Jenny E. and {Matthee}, Jorryt and {Treiber}, Helena and {Kokorev}, Vasily and {Miller}, Tim B. and {Kramarenko}, Ivan and {Setton}, David J. and {Ma}, Yilun and {Goulding}, Andy D. and {Bezanson}, Rachel and {Naidu}, Rohan P. and {Williams}, Christina C. and {Atek}, Hakim and {Brammer}, Gabriel and {Cutler}, Sam E. and {Chemerynska}, Iryna and {Cloonan}, Aidan P. and {Dayal}, Pratika and {de Graaff}, Anna and {Fudamoto}, Yoshinobu and {Fujimoto}, Seiji and {Furtak}, Lukas J. and {Glazebrook}, Karl and {Heintz}, Kasper E. and {Leja}, Joel and {Marchesini}, Danilo and {Nanayakkara}, Themiya and {Nelson}, Erica J. and {Oesch}, Pascal A. and {Pan}, Richard and {Price}, Sedona H. and {Shivaei}, Irene and {Sobral}, David and {Suess}, Katherine A. and {van Dokkum}, Pieter and {Wang}, Bingjie and {Weaver}, John R. and {Whitaker}, Katherine E. and {Zitrin}, Adi},
        title = "{An unambiguous AGN and a Balmer break in an Ultraluminous Little Red Dot at z=4.47 from Ultradeep UNCOVER and All the Little Things Spectroscopy}",
      journal = {arXiv e-prints},
         year = 2024,
        month = dec,
          eid = {arXiv:2412.04557},
        pages = {arXiv:2412.04557},
          doi = {10.48550/arXiv.2412.04557},
archivePrefix = {arXiv},
       eprint = {2412.04557},
 primaryClass = {astro-ph.GA},
       adsurl = {https://ui.adsabs.harvard.edu/abs/2024arXiv241204557L},
      note = {submitted to ApJ}
}

@ARTICLE{Li2026,
       author = {{Li}, Mingyu and {Cai}, Zheng and {Maiolino}, Roberto and {Sun}, Fengwu and {Ji}, Xihan and {Duan}, Qiao and {Emonts}, Bjorn H.~C. and {Fan}, Xiaohui and {Juod{\v{z}}balis}, Ignas and {Lin}, Xiaojing and et al.},
        title = "{A Steep-extinction Quasi-stellar Object at z = 4.6: JWST Evidence for Abundant Small Dust Grains}",
      journal = {\apjl},
         year = 2026,
        month = sep,
       volume = {1008},
       number = {1},
          eid = {L22},
        pages = {L22},
          doi = {10.3847/2041-8213/ae9863},
archivePrefix = {arXiv},
       eprint = {2606.02685},
 primaryClass = {astro-ph.GA},
       adsurl = {https://scixplorer.org/abs/2026ApJ..1008L..22L}
}

@ARTICLE{Boonmee2026,
       author = {{Boonmee}, Kristiphong and {Ichikawa}, Kohei and {Zhong}, Yuxing and {Chen}, Xiaoyang and {Yamada}, Satoshi and {Inoue}, Akio K. and {Wang}, Jialai and {Kong}, Youwen and {Obuchi}, Sakiko and {Schneider}, John and et al.},
        title = "{Hotter than Little Red Dots: Two Quasars with $T\sim10^4\,\mathrm{K}$ blackbody-like continua at $z\sim4$}",
      journal = {arXiv e-prints},
         year = 2026,
        month = nov,
          eid = {arXiv:2611.27856},
        pages = {arXiv:2611.27856},
          doi = {10.48550/arXiv.2611.27856},
archivePrefix = {arXiv},
       eprint = {2611.27856},
 primaryClass = {astro-ph.GA},
       adsurl = {https://scixplorer.org/abs/2026arXiv261127856B},
      note = {Submitted to AAS journal}
}

@ARTICLE{DEugenio2026c,
       author = {{D'Eugenio}, Francesco and {Juod{\v{z}}balis}, Ignas and {Ji}, Xihan and {Scholtz}, Jan and {Maiolino}, Roberto and {Carniani}, Stefano and {Perna}, Michele and {Mazzolari}, Giovanni and {{\"U}bler}, Hannah and {Arribas}, Santiago and et al.},
        title = "{JADES and BlackTHUNDER: rest-frame Balmer-line absorption and the local environment in a Little Red Dot at z = 5}",
      journal = {\mnras},
         year = 2026,
        month = jan,
       volume = {545},
       number = {3},
          eid = {staf2117},
        pages = {staf2117},
          doi = {10.1093/mnras/staf2117},
archivePrefix = {arXiv},
       eprint = {2506.14870},
 primaryClass = {astro-ph.GA},
       adsurl = {https://scixplorer.org/abs/2026MNRAS.545f2117D}
}

@ARTICLE{Sun2026b,
       author = {{Sun}, Fengwu and {Eisenstein}, Daniel J. and {D'Eugenio}, Francesco and {Hainline}, Kevin and {Helton}, Jakob M. and {Johnson}, Benjamin D. and {Lin}, Xiaojing and {Rieke}, Marcia and {Robertson}, Brant and {Tacchella}, Sandro and et al.},
        title = "{JADES: Discovery of Large Reservoirs of Small Dust Grains in the Circumgalactic Medium of Massive Galaxies at $z\sim3.5$ through Deep JWST/NIRCam Imaging and Grism Spectroscopy}",
      journal = {arXiv e-prints},
         year = 2026,
        month = jan,
          eid = {arXiv:2601.15961},
        pages = {arXiv:2601.15961},
          doi = {10.48550/arXiv.2601.15961},
archivePrefix = {arXiv},
       eprint = {2601.15961},
 primaryClass = {astro-ph.GA},
       adsurl = {https://scixplorer.org/abs/2026arXiv260115961S}
}

@ARTICLE{Robertson2026,
       author = {{Robertson}, Brant E. and {Johnson}, Benjamin D. and {Tacchella}, Sandro and {Eisenstein}, Daniel J. and {Hainline}, Kevin and {Alberts}, Stacey and {Arribas}, Santiago and {Baker}, William M. and {Bunker}, Andrew J. and {Cameron}, Alex J. and et al.},
        title = "{JWST Advanced Deep Extragalactic Survey (JADES) Data Release 5: Photometric Catalog}",
      journal = {arXiv e-prints},
         year = 2026,
        month = jan,
          eid = {arXiv:2601.15956},
        pages = {arXiv:2601.15956},
          doi = {10.48550/arXiv.2601.15956},
archivePrefix = {arXiv},
       eprint = {2601.15956},
 primaryClass = {astro-ph.GA},
       adsurl = {https://scixplorer.org/abs/2026arXiv260115956R},
      note = {Submitted to AAS Journals}
}

@ARTICLE{Brammer2008,
       author = {{Brammer}, Gabriel B. and {van Dokkum}, Pieter G. and {Coppi}, Paolo},
        title = "{EAZY: A Fast, Public Photometric Redshift Code}",
      journal = {\apj},
         year = 2008,
        month = oct,
       volume = {686},
       number = {2},
        pages = {1503-1513},
          doi = {10.1086/591786},
archivePrefix = {arXiv},
       eprint = {0807.1533},
 primaryClass = {astro-ph},
       adsurl = {https://ui.adsabs.harvard.edu/abs/2008ApJ...686.1503B}
}

@ARTICLE{Oke1983,
       author = {{Oke}, J.~B. and {Gunn}, J.~E.},
        title = "{Secondary standard stars for absolute spectrophotometry.}",
      journal = {\apj},
         year = 1983,
        month = mar,
       volume = {266},
        pages = {713-717},
          doi = {10.1086/160817},
       adsurl = {https://ui.adsabs.harvard.edu/abs/1983ApJ...266..713O}
}

@ARTICLE{Chabrier2003,
       author = {{Chabrier}, Gilles},
        title = "{Galactic Stellar and Substellar Initial Mass Function}",
      journal = {\pasp},
         year = 2003,
        month = jul,
       volume = {115},
       number = {809},
        pages = {763-795},
          doi = {10.1086/376392},
archivePrefix = {arXiv},
       eprint = {astro-ph/0304382},
 primaryClass = {astro-ph},
       adsurl = {https://ui.adsabs.harvard.edu/abs/2003PASP..115..763C}
}

@ARTICLE{Leja2019,
       author = {{Leja}, Joel and {Carnall}, Adam C. and {Johnson}, Benjamin D. and {Conroy}, Charlie and {Speagle}, Joshua S.},
        title = "{How to Measure Galaxy Star Formation Histories. II. Nonparametric Models}",
      journal = {\apj},
         year = 2019,
        month = may,
       volume = {876},
       number = {1},
          eid = {3},
        pages = {3},
          doi = {10.3847/1538-4357/ab133c},
archivePrefix = {arXiv},
       eprint = {1811.03637},
 primaryClass = {astro-ph.GA},
       adsurl = {https://ui.adsabs.harvard.edu/abs/2019ApJ...876....3L}
}

@ARTICLE{Gillman2026,
       author = {{Gillman}, Steven and {Ito}, Kei and {Valentino}, Francesco and {Brammer}, Gabe and {Araya Araya}, Pablo and {Magdis}, Georgios and {Dudzevi{\v{c}}i{\={u}}t{\.{e}}}, Ugn{\.{e}} and {Vijayan}, Aswin P. and {Lee}, Minju and {Gullberg}, Bitten and et al.},
        title = "{The ionised interstellar medium of DSFGs revealed by JWST/NIRSpec and ALMA: Super-solar metallicity, low ionisation parameters and, typical electron densities}",
      journal = {arXiv e-prints},
         year = 2026,
        month = feb,
          eid = {arXiv:2602.18558},
        pages = {arXiv:2602.18558},
          doi = {10.48550/arXiv.2602.18558},
archivePrefix = {arXiv},
       eprint = {2602.18558},
 primaryClass = {astro-ph.GA},
       adsurl = {https://scixplorer.org/abs/2026arXiv260218558G},
      note = {Accepted for publication in A\&A}
}

@ARTICLE{Casey2025,
       author = {{Casey}, Caitlin M. and {Akins}, Hollis B. and {Finkelstein}, Steven L. and {Franco}, Maximilien and {Fujimoto}, Seiji and {Liu}, Daizhong and {Long}, Arianna S. and {Magdis}, Georgios and {Manning}, Sinclaire M. and {McKinney}, Jed and {Shuntov}, Marko and {Tanaka}, Takumi S.},
        title = "{An Upper Limit of {}10$^{6}$ M$_{{\ensuremath{\odot}}}$ in Dust from ALMA Observations in 60 Little Red Dots}",
      journal = {\apjl},
         year = 2025,
        month = sep,
       volume = {990},
       number = {2},
          eid = {L61},
        pages = {L61},
          doi = {10.3847/2041-8213/adfa91},
archivePrefix = {arXiv},
       eprint = {2505.18873},
 primaryClass = {astro-ph.GA},
       adsurl = {https://ui.adsabs.harvard.edu/abs/2025ApJ...990L..61C}
}

@ARTICLE{Casey2024,
       author = {{Casey}, Caitlin M. and {Akins}, Hollis B. and {Kokorev}, Vasily and {McKinney}, Jed and {Cooper}, Olivia R. and {Long}, Arianna S. and {Franco}, Maximilien and {Manning}, Sinclaire M.},
        title = "{Dust in Little Red Dots}",
      journal = {\apjl},
         year = 2024,
        month = nov,
       volume = {975},
       number = {1},
          eid = {L4},
        pages = {L4},
          doi = {10.3847/2041-8213/ad7ba7},
archivePrefix = {arXiv},
       eprint = {2407.05094},
 primaryClass = {astro-ph.GA},
       adsurl = {https://ui.adsabs.harvard.edu/abs/2024ApJ...975L...4C}
}

@ARTICLE{Carnall2018,
       author = {{Carnall}, A.~C. and {McLure}, R.~J. and {Dunlop}, J.~S. and {Dav{\'e}}, R.},
        title = "{Inferring the star formation histories of massive quiescent galaxies with BAGPIPES: evidence for multiple quenching mechanisms}",
      journal = {\mnras},
         year = 2018,
        month = nov,
       volume = {480},
       number = {4},
        pages = {4379-4401},
          doi = {10.1093/mnras/sty2169},
archivePrefix = {arXiv},
       eprint = {1712.04452},
 primaryClass = {astro-ph.GA},
       adsurl = {https://ui.adsabs.harvard.edu/abs/2018MNRAS.480.4379C}
}

@ARTICLE{Cai2026,
       author = {{Cai}, Sijia and {Cai}, Zheng and {Lin}, Xiaojing and {Zhu}, Yongda and {Sun}, Fengwu and {Egami}, Eiichi and {Fan}, Xiaohui and {Bian}, Fuyan and {Bunker}, Andrew J. and {Hainline}, Kevin and et al.},
        title = "{DIVER: Nitrogen Enrichment and High-density Ionized Gas across Galaxies, AGNs and LRDs}",
      journal = {arXiv e-prints},
         year = 2026,
        month = dec,
          eid = {arXiv:2612.19264},
        pages = {arXiv:2612.19264},
archivePrefix = {arXiv},
       eprint = {2612.19264},
 primaryClass = {astro-ph.GA},
       adsurl = {https://scixplorer.org/abs/2026arXiv261219264C}
}

@ARTICLE{Kocevski2026c,
       author = {{Kocevski}, Dale D. and {Taylor}, Anthony J. and {Onoue}, Masafusa and {Inayoshi}, Kohei and {Finkelstein}, Steven L. and {Barro}, Guillermo and {Guo}, Jingsong and {Arrabal Haro}, Pablo and {Trump}, Jonathan R. and {Larson}, Rebecca L. and et al.},
        title = "{Skyfire: A Spectroscopic Census of Little Red Dots and Broad-Line AGN in the CEERS Field}",
      journal = {arXiv e-prints},
         year = 2026,
        month = aug,
          eid = {arXiv:2609.00112},
        pages = {arXiv:2609.00112},
          doi = {10.48550/arXiv.2609.00112},
archivePrefix = {arXiv},
       eprint = {2609.00112},
 primaryClass = {astro-ph.GA},
       adsurl = {https://scixplorer.org/abs/2026arXiv260900112K}
}

@ARTICLE{Rodriguez2026b,
       author = {{Rodriguez}, Luis F. and {Mirabel}, I. Felix},
        title = "{Radio Properties of BBQSORS: an Object in Advanced Transition from Little Red Dot to Quasar}",
      journal = {arXiv e-prints},
         year = 2026,
        month = dec,
          eid = {arXiv:2612.18864},
        pages = {arXiv:2612.18864},
archivePrefix = {arXiv},
       eprint = {2612.18864},
 primaryClass = {astro-ph.GA},
       adsurl = {https://scixplorer.org/abs/2026arXiv261218864R},
      note ={submitted to ApJ}
}

@ARTICLE{Rieke2023,
       author = {{Rieke}, Marcia J. and {Kelly}, Douglas M. and {Misselt}, Karl and {Stansberry}, John and {Boyer}, Martha and {Beatty}, Thomas and {Egami}, Eiichi and {Florian}, Michael and {Greene}, Thomas P. and {Hainline}, Kevin and {Leisenring}, Jarron and {Roellig}, Thomas and {Schlawin}, Everett and {Sun}, Fengwu and {Tinnin}, Lee and {Williams}, Christina C. and {Willmer}, Christopher N.~A. and {Wilson}, Debra and {Clark}, Charles R. and {Rohrbach}, Scott and {Brooks}, Brian and {Canipe}, Alicia and {Correnti}, Matteo and {DiFelice}, Audrey and {Gennaro}, Mario and {Girard}, Julien H. and {Hartig}, George and {Hilbert}, Bryan and {Koekemoer}, Anton M. and {Nikolov}, Nikolay K. and {Pirzkal}, Norbert and {Rest}, Armin and {Robberto}, Massimo and {Sunnquist}, Ben and {Telfer}, Randal and {Wu}, Chi Rai and {Ferry}, Malcolm and {Lewis}, Dan and {Baum}, Stefi and {Beichman}, Charles and {Doyon}, Ren{\'e} and {Dressler}, Alan and {Eisenstein}, Daniel J. and {Ferrarese}, Laura and {Hodapp}, Klaus and {Horner}, Scott and {Jaffe}, Daniel T. and {Johnstone}, Doug and {Krist}, John and {Martin}, Peter and {McCarthy}, Donald W. and {Meyer}, Michael and {Rieke}, George H. and {Trauger}, John and {Young}, Erick T.},
        title = "{Performance of NIRCam on JWST in Flight}",
      journal = {\pasp},
         year = 2023,
        month = feb,
       volume = {135},
       number = {1044},
          eid = {028001},
        pages = {028001},
          doi = {10.1088/1538-3873/acac53},
archivePrefix = {arXiv},
       eprint = {2212.12069},
 primaryClass = {astro-ph.IM},
       adsurl = {https://ui.adsabs.harvard.edu/abs/2023PASP..135b8001R}
}

@ARTICLE{Setton2025,
       author = {{Setton}, David J. and {Greene}, Jenny E. and {Spilker}, Justin S. and {Williams}, Christina C. and {Labb{\'e}}, Ivo and {Ma}, Yilun and {Wang}, Bingjie and {Whitaker}, Katherine E. and {Leja}, Joel and {de Graaff}, Anna and {Alberts}, Stacey and {Bezanson}, Rachel and {Boogaard}, Leindert A. and {Brammer}, Gabriel and {Cutler}, Sam E. and {Cleri}, Nikko J. and {Cooper}, Olivia R. and {Dayal}, Pratika and {Fujimoto}, Seiji and {Furtak}, Lukas J. and {Goulding}, Andy D. and {Hirschmann}, Michaela and {Kokorev}, Vasily and {Maseda}, Michael V. and {McConachie}, Ian and {Matthee}, Jorryt and {Miller}, Tim B. and {Naidu}, Rohan P. and {Oesch}, Pascal A. and {Pan}, Richard and {Price}, Sedona H. and {Suess}, Katherine A. and {Weaver}, John R. and {Xiao}, Mengyuan and {Zhang}, Yunchong and {Zitrin}, Adi},
        title = "{A Confirmed Deficit of Hot and Cold Dust Emission in the Most Luminous Little Red Dots}",
      journal = {\apjl},
         year = 2025,
        month = sep,
       volume = {991},
       number = {1},
          eid = {L10},
        pages = {L10},
          doi = {10.3847/2041-8213/ade78b},
       adsurl = {https://ui.adsabs.harvard.edu/abs/2025ApJ...991L..10S}
}

@ARTICLE{Brazzini2026,
       author = {{Brazzini}, M. and {D'Eugenio}, F. and {Maiolino}, R. and {Lyu}, J. and {DeCoursey}, C. and {{\"U}bler}, H. and {Ji}, X. and {Juod{\v{z}}balis}, I. and {Scholtz}, J. and {Jones}, G.~C. and et al.},
        title = "{The little blue and red dot Rosetta stones: Non-Gaussian broad lines, hot dust, and X-ray weakness}",
      journal = {\aap},
         year = 2026,
        month = sep,
       volume = {713},
          eid = {A332},
        pages = {A332},
          doi = {10.1051/0004-6361/202659249},
archivePrefix = {arXiv},
       eprint = {2601.22214},
 primaryClass = {astro-ph.GA},
       adsurl = {https://scixplorer.org/abs/2026A&A...713A.332B}
}

@software{Bradley2016,
       author = {{Bradley}, Larry and {Sipocz}, Brigitta and {Robitaille}, Thomas and {Tollerud}, Erik and {Deil}, Christoph and {Vin{\'\i}cius}, Z{\`e} and {Barbary}, Kyle and {G{\"u}nther}, Hans Moritz and {Bostroem}, Azalee and {Droettboom}, Michael and {Bray}, Erik and {Bratholm}, Lars Andersen and {Pickering}, T.~E. and {Craig}, Matt and {Pascual}, Sergio and {Greco}, Johnny and {Donath}, Axel and {Kerzendorf}, Wolfgang and {Littlefair}, Stuart and {Barentsen}, Geert and {D'Eugenio}, Francesco and {Weaver}, Benjamin Alan},
        title = "{Photutils: Photometry tools}",
 howpublished = {Astrophysics Source Code Library, record ascl:1609.011},
         year = 2016,
        month = sep,
          eid = {ascl:1609.011},
archivePrefix = {ascl},
       eprint = {1609.011},
       adsurl = {https://ui.adsabs.harvard.edu/abs/2016ascl.soft09011B}
}

@ARTICLE{Kapoor2026,
       author = {{Kapoor}, Shrriya and {Matthee}, Jorryt and {Torralba}, Alberto and {Kramarenko}, Ivan G. and {Bordoloi}, Rongmon and {Greene}, Jenny E. and {Iani}, Edoardo and {Kashino}, Daichi and {Liu}, Zhaoran and {Mackenzie}, Ruari and et al.},
        title = "{Little Red Dots at z\raisebox{-0.5ex}\textasciitilde2 in EIGER reveal a gentle decline with respect to their peak number density at z\raisebox{-0.5ex}\textasciitilde5}",
      journal = {arXiv e-prints},
         year = 2026,
        month = jun,
          eid = {arXiv:2607.00084},
        pages = {arXiv:2607.00084},
          doi = {10.48550/arXiv.2607.00084},
archivePrefix = {arXiv},
       eprint = {2607.00084},
 primaryClass = {astro-ph.GA},
       adsurl = {https://scixplorer.org/abs/2026arXiv260700084K},
      note = {Accepted for publication in A\&A}
}

@ARTICLE{Loiacono2026,
       author = {{Loiacono}, Federica and {Gilli}, Roberto and {Mignoli}, Marco and {Brusa}, Marcella and {Calura}, Francesco and {Chiaberge}, Marco and {Comastri}, Andrea and {D'Amato}, Quirino and {Decarli}, Roberto and {Delvecchio}, Ivan and et al.},
        title = "{No evolution in the number density of little red dots from cosmic dawn to cosmic noon}",
      journal = {arXiv e-prints},
         year = 2026,
        month = jun,
          eid = {arXiv:2606.30253},
        pages = {arXiv:2606.30253},
          doi = {10.48550/arXiv.2606.30253},
archivePrefix = {arXiv},
       eprint = {2606.30253},
 primaryClass = {astro-ph.GA},
       adsurl = {https://scixplorer.org/abs/2026arXiv260630253L},
      note = {Submitted to A\&A}
}

@ARTICLE{Ma2026c,
       author = {{Ma}, Yilun and {Lyon}, Daniel J. and {Greene}, Jenny E. and {Torralba}, Alberto and {Matthee}, Jorryt and {Labbe}, Ivo and {Goulding}, Andy D. and {Setton}, David J. and {Annunziatella}, Marianna and {Desai}, Aayush and et al.},
        title = "{Little Red Dots at Cosmic Noon: Spectroscopy Reveals Declining Abundance but a Non-Evolving Luminosity Function Shape}",
      journal = {arXiv e-prints},
         year = 2026,
        month = nov,
          eid = {arXiv:2611.26685},
        pages = {arXiv:2611.26685},
          doi = {10.48550/arXiv.2611.26685},
archivePrefix = {arXiv},
       eprint = {2611.26685},
 primaryClass = {astro-ph.GA},
       adsurl = {https://scixplorer.org/abs/2026arXiv261126685M},
      note = {Submitted to ApJ}
}

@ARTICLE{Evans2024,
       author = {{Evans}, Ian N. and {Evans}, Janet D. and {Mart{\'\i}nez-Galarza}, J. Rafael and {Miller}, Joseph B. and {Primini}, Francis A. and {Azadi}, Mojegan and {Burke}, Douglas J. and {Civano}, Francesca M. and {D'Abrusco}, Raffaele and {Fabbiano}, Giuseppina and et al.},
        title = "{The Chandra Source Catalog Release 2 Series}",
      journal = {\apjs},
         year = 2024,
        month = oct,
       volume = {274},
       number = {2},
          eid = {22},
        pages = {22},
          doi = {10.3847/1538-4365/ad6319},
archivePrefix = {arXiv},
       eprint = {2407.10799},
 primaryClass = {astro-ph.HE},
       adsurl = {https://scixplorer.org/abs/2024ApJS..274...22E}
}

@ARTICLE{Kocevski2024,
       author = {{Kocevski}, Dale D. and {Finkelstein}, Steven L. and {Barro}, Guillermo and {Taylor}, Anthony J. and {Calabr{\`o}}, Antonello and {Laloux}, Brivael and {Buchner}, Johannes and {Trump}, Jonathan R. and {Leung}, Gene C.~K. and {Yang}, Guang and {Dickinson}, Mark and {P{\'e}rez-Gonz{\'a}lez}, Pablo G. and {Pacucci}, Fabio and {Inayoshi}, Kohei and {Somerville}, Rachel S. and {McGrath}, Elizabeth J. and {Akins}, Hollis B. and {Bagley}, Micaela B. and {Bowler}, Rebecca A.~A. and {Bisigello}, Laura and {Carnall}, Adam and {Casey}, Caitlin M. and {Cheng}, Yingjie and {Cleri}, Nikko J. and {Costantin}, Luca and {Cullen}, Fergus and {Davis}, Kelcey and {Donnan}, Callum T. and {Dunlop}, James S. and {Ellis}, Richard S. and {Ferguson}, Henry C. and {Fujimoto}, Seiji and {Fontana}, Adriano and {Giavalisco}, Mauro and {Grazian}, Andrea and {Grogin}, Norman A. and {Hathi}, Nimish P. and {Hirschmann}, Michaela and {Huertas-Company}, Marc and {Holwerda}, Benne W. and {Illingworth}, Garth and {Juneau}, St{\'e}phanie and {Kartaltepe}, Jeyhan S. and {Koekemoer}, Anton M. and {Li}, Wenxiu and {Lucas}, Ray A. and {Magee}, Dan and {Mason}, Charlotte and {McLeod}, Derek J. and {McLure}, Ross J. and {Napolitano}, Lorenzo and {Papovich}, Casey and {Pirzkal}, Nor and {Rodighiero}, Giulia and {Santini}, Paola and {Wilkins}, Stephen M. and {Yung}, L.~Y. Aaron},
        title = "{The Rise of Faint, Red Active Galactic Nuclei at z > 4: A Sample of Little Red Dots in the JWST Extragalactic Legacy Fields}",
      journal = {\apj},
         year = 2025,
        month = jun,
       volume = {986},
       number = {2},
          eid = {126},
        pages = {126},
          doi = {10.3847/1538-4357/adbc7d},
archivePrefix = {arXiv},
       eprint = {2404.03576},
 primaryClass = {astro-ph.GA},
       adsurl = {https://ui.adsabs.harvard.edu/abs/2025ApJ...986..126K}
}

@ARTICLE{Tripodi2025,
       author = {{Tripodi}, Roberta and {Brada{\v{c}}}, Maru{\v{s}}a and {D'Eugenio}, Francesco and {Martis}, Nicholas and {Rihtar{\v{s}}i{\v{c}}}, Gregor and {Willott}, Chris and {Pentericci}, Laura and {Moreschini}, Bianca and {Markevitch}, Maxim and {Asada}, Yoshihisa and {Calabr{\'o}}, Antonello and {Desprez}, Guillaume and {Felicioni}, Giordano and {Gaspar}, Gaia and {Gonzalez}, Anthony H. and {Harshan}, Anishya and {Ji}, Xihan and {Jude{\v{z}}}, Jon and {Lemaux}, Brian C. and {Marconi}, Alessandro and {Markov}, Vladan and {Merida}, Rosa M. and {Napolitano}, Lorenzo and {Noirot}, Ga{\"e}l and {Parente}, Massimiliano and {Peter}, Annika H.~G. and {Robbins}, Luke and {Robertson}, Andrew and {Sarrouh}, Ghassan T.~E. and {Sawicki}, Marcin},
        title = "{A Deep Dive down the Broad-line Region: Permitted O I, Ca II, and Fe II Emission in an Active Galactic Nucleus Little Red Dot at z = 5.3}",
      journal = {\apjl},
         year = 2025,
        month = nov,
       volume = {994},
       number = {1},
          eid = {L6},
        pages = {L6},
          doi = {10.3847/2041-8213/ae13a9},
archivePrefix = {arXiv},
       eprint = {2507.20684},
 primaryClass = {astro-ph.GA},
       adsurl = {https://ui.adsabs.harvard.edu/abs/2025ApJ...994L...6T}
}

@ARTICLE{Killi2024,
       author = {{Killi}, Meghana and {Watson}, Darach and {Brammer}, Gabriel and {McPartland}, Conor and {Antwi-Danso}, Jacqueline and {Newshore}, Rosa and {Coe}, Dan and {Allen}, Natalie and {Fynbo}, Johan P.~U. and {Gould}, Katriona and {Heintz}, Kasper E. and {Rusakov}, Vadim and {Vejlgaard}, Simone},
        title = "{Deciphering the JWST spectrum of a 'little red dot' at z {\ensuremath{\sim}} 4.53: An obscured AGN and its star-forming host}",
      journal = {\aap},
         year = 2024,
        month = nov,
       volume = {691},
          eid = {A52},
        pages = {A52},
          doi = {10.1051/0004-6361/202348857},
archivePrefix = {arXiv},
       eprint = {2312.03065},
 primaryClass = {astro-ph.GA},
       adsurl = {https://ui.adsabs.harvard.edu/abs/2024A&A...691A..52K}
}

@ARTICLE{Madau2026c,
       author = {{Madau}, Piero and {Maiolino}, Roberto and {D'Eugenio}, Francesco},
        title = "{Connecting the little dots in polarized light}",
      journal = {arXiv e-prints},
         year = 2026,
        month = sep,
          eid = {arXiv:2609.06239},
        pages = {arXiv:2609.06239},
          doi = {10.48550/arXiv.2609.06239},
archivePrefix = {arXiv},
       eprint = {2609.06239},
 primaryClass = {astro-ph.GA},
       adsurl = {https://ui.adsabs.harvard.edu/abs/2026arXiv260906239M},
      note = {Accepted for publication in A\&A}
}

@ARTICLE{Ji2025b,
       author = {{Ji}, Xihan and {D'Eugenio}, Francesco and {Juod{\v{z}}balis}, Ignas and {Walton}, Dominic J. and {Fabian}, Andrew C. and {Maiolino}, Roberto and {Ramos Almeida}, Cristina and {Acosta Pulido}, Jose A. and {Belokurov}, Vasily A. and {Isobe}, Yuki and {Jones}, Gareth and {Maraston}, Claudia and {Scholtz}, Jan and {Simmonds}, Charlotte and {Tacchella}, Sandro and {Terlevich}, Elena and {Terlevich}, Roberto},
        title = "{Lord of LRDs: insights into a 'Little Red Dot' with a low-ionization spectrum at z = 0.1}",
      journal = {\mnras},
         year = 2026,
        month = jan,
       volume = {545},
       number = {3},
          eid = {staf2235},
        pages = {staf2235},
          doi = {10.1093/mnras/staf2235},
archivePrefix = {arXiv},
       eprint = {2507.23774},
 primaryClass = {astro-ph.GA},
       adsurl = {https://ui.adsabs.harvard.edu/abs/2026MNRAS.545S2235J}
}

@ARTICLE{Gregor2026,
       author = {{Rihtar{\v{s}}i{\v{c}}}, G. and {Brada{\v{c}}}, M. and {Desprez}, G. and {Harshan}, A. and {Martis}, N.~S. and {Willott}, C.~J. and {Asada}, Y. and {Sarrouh}, G.~T.~E. and {Cornil-Ba{\"\i}otto}, C. and {Biviano}, A. and et al.},
        title = "{Mapping dark matter in the Bullet Cluster using JWST imaging and spectroscopy}",
      journal = {\aap},
         year = 2026,
        month = jun,
       volume = {710},
          eid = {A207},
        pages = {A207},
          doi = {10.1051/0004-6361/202659214},
archivePrefix = {arXiv},
       eprint = {2601.22245},
 primaryClass = {astro-ph.CO},
       adsurl = {https://scixplorer.org/abs/2026A&A...710A.207R}
}

@ARTICLE{Scholtz2026,
       author = {{Scholtz}, J. and {D'Eugenio}, F. and {Maiolino}, R. and {Brazzini}, M. and {{\"U}bler}, H. and {Ji}, X. and {Perna}, M. and {Sun}, F. and {Brocchi}, G. and {Carniani}, S. and {Cresci}, G. and {Ivey}, L.~R. and {Juod{\v{z}}balis}, I. and {Marconi}, A. and {Mazzolari}, G. and {Risaliti}, G. and {Trefoloni}, B.},
        title = "{Little Red and Blue Dots: simply stratified Broad Line Regions}",
      journal = {arXiv e-prints},
         year = 2026,
        month = mar,
          eid = {arXiv:2603.22277},
        pages = {arXiv:2603.22277},
          doi = {10.48550/arXiv.2603.22277},
archivePrefix = {arXiv},
       eprint = {2603.22277},
 primaryClass = {astro-ph.GA},
       adsurl = {https://ui.adsabs.harvard.edu/abs/2026arXiv260322277S},
      note = {Submitted to MNRAS}
}

@ARTICLE{Wang2026,
       author = {{Wang}, Bingjie and {Leja}, Joel and {Labbe}, Ivo and {Greene}, Jenny E. and {Liu}, Hanpu and {de Graaff}, Anna and {Hviding}, Raphael E. and {Matthee}, Jorryt and {Quataert}, Eliot and {Bezanson}, Rachel and {Boogaard}, Leindert A. and {Brammer}, Gabriel and {Burgasser}, Adam J. and {Chen}, Yi-Xian and {Cleri}, Nikko J. and {Cutler}, Sam E. and {Dayal}, Pratika and {Furtak}, Lukas J. and {Fujimoto}, Seiji and {Glazebrook}, Karl and {Goulding}, Andy D. and {Helton}, Jakob M. and {Hirschmann}, Michaela and {Jiang}, Yan-Fei and {Kokorev}, Vasily and {Ma}, Yilun and {Miller}, Tim B. and {Naidu}, Rohan P. and {Oesch}, Pascal and {Pan}, Richard and {Papovich}, Casey and {Price}, Sedona H. and {Rix}, Hans-Walter and {Setton}, David J. and {Sun}, Wendy Q. and {Weaver}, John R. and {Whitaker}, Katherine E. and {Zitrin}, Adi},
        title = "{Water absorption confirms cool atmospheres in two little red dots}",
      journal = {arXiv e-prints},
         year = 2026,
        month = feb,
          eid = {arXiv:2602.06024},
        pages = {arXiv:2602.06024},
          doi = {10.48550/arXiv.2602.06024},
archivePrefix = {arXiv},
       eprint = {2602.06024},
 primaryClass = {astro-ph.GA},
       adsurl = {https://ui.adsabs.harvard.edu/abs/2026arXiv260206024W},
      note = {submitted}
}

@ARTICLE{Ando2026,
       author = {{Ando}, Makoto and {Harikane}, Yuichi and {Katz}, Harley and {Inayoshi}, Kohei and {Tanaka}, Takumi S.},
        title = "{The UV Side of Little Red Dots: Red, Compact, and Iron-Enhanced Rest-UV Emission with a Strong Downturn around Ly$α$}",
      journal = {arXiv e-prints},
         year = 2026,
        month = jun,
          eid = {arXiv:2606.03522},
        pages = {arXiv:2606.03522},
          doi = {10.48550/arXiv.2606.03522},
archivePrefix = {arXiv},
       eprint = {2606.03522},
 primaryClass = {astro-ph.GA},
       adsurl = {https://ui.adsabs.harvard.edu/abs/2026arXiv260603522A},
      note = {Submitted to ApJ}
}

@ARTICLE{Rodriguez2026,
       author = {{Rodriguez}, L.~F. and {Mirabel}, I.~F.},
        title = "{Radio detection of a local little red dot}",
      journal = {\aap},
         year = 2026,
        month = mar,
       volume = {707},
          eid = {L17},
        pages = {L17},
          doi = {10.1051/0004-6361/202558326},
archivePrefix = {arXiv},
       eprint = {2512.03331},
 primaryClass = {astro-ph.GA},
       adsurl = {https://ui.adsabs.harvard.edu/abs/2026A&A...707L..17R}
}

@ARTICLE{DEugenio2026b,
       author = {{D'Eugenio}, Francesco and {Pezzulli}, Gabriele and {Maiolino}, Roberto and {Marconi}, Alessandro and {Ji}, Xihan and {Ramos Almeida}, Cristina and {Ferrara}, Andrea and {Madau}, Piero and {Lin}, Xiaojing and {Acosta-Pulido}, Jos{\'e} A. and et al.},
        title = "{Misaligned or chaotic? A strong break of axial symmetry in the local LRD J1025 revealed with VLT/FORS2 spectropolarimetry}",
      journal = {arXiv e-prints},
         year = 2026,
        month = jul,
          eid = {arXiv:2607.28715},
        pages = {arXiv:2607.28715},
          doi = {10.48550/arXiv.2607.28715},
archivePrefix = {arXiv},
       eprint = {2607.28715},
 primaryClass = {astro-ph.GA},
       adsurl = {https://ui.adsabs.harvard.edu/abs/2026arXiv260728715D},
      note = {Submitted to MNRAS}
}

@ARTICLE{Taylor2025,
       author = {{Taylor}, Anthony J. and {Kokorev}, Vasily and {Kocevski}, Dale D. and {Akins}, Hollis B. and {Cullen}, Fergus and {Dickinson}, Mark and {Finkelstein}, Steven L. and {Arrabal Haro}, Pablo and {Bromm}, Volker and {Giavalisco}, Mauro and {Inayoshi}, Kohei and {Juneau}, St{\'e}phanie and {Leung}, Gene C.~K. and {P{\'e}rez-Gonz{\'a}lez}, Pablo G. and {Somerville}, Rachel S. and {Trump}, Jonathan R. and {Amor{\'\i}n}, Ricardo O. and {Barro}, Guillermo and {Burgarella}, Denis and {Brooks}, Madisyn and {Carnall}, Adam C. and {Casey}, Caitlin M. and {Cheng}, Yingjie and {Chisholm}, John and {Chworowsky}, Katherine and {Davis}, Kelcey and {Donnan}, Callum T. and {Dunlop}, James S. and {Ellis}, Richard S. and {Fern{\'a}ndez}, Vital and {Fujimoto}, Seiji and {Grogin}, Norman A. and {Gupta}, Ansh R. and {Hathi}, Nimish P. and {Jung}, Intae and {Hirschmann}, Michaela and {Kartaltepe}, Jeyhan S. and {Koekemoer}, Anton M. and {Larson}, Rebecca L. and {Leung}, Ho-Hin and {Llerena}, Mario and {Lucas}, Ray A. and {McLeod}, Derek J. and {McLure}, Ross and {Napolitano}, Lorenzo and {Papovich}, Casey and {Stanton}, Thomas M. and {Tripodi}, Roberta and {Wang}, Xin and {Wilkins}, Stephen M. and {Yung}, L.~Y. Aaron and {Zavala}, Jorge A.},
        title = "{CAPERS-LRD-z9: A Gas-enshrouded Little Red Dot Hosting a Broad-line Active Galactic Nucleus at z = 9.288}",
      journal = {\apjl},
         year = 2025,
        month = aug,
       volume = {989},
       number = {1},
          eid = {L7},
        pages = {L7},
          doi = {10.3847/2041-8213/ade789},
archivePrefix = {arXiv},
       eprint = {2505.04609},
 primaryClass = {astro-ph.GA},
       adsurl = {https://ui.adsabs.harvard.edu/abs/2025ApJ...989L...7T}
}

@ARTICLE{RLin2025,
       author = {{Lin}, Ruqiu and {Zheng}, Zhen-Ya and {Jiang}, Chunyan and {Yuan}, Fang-Ting and {Ho}, Luis C. and {Wang}, Junxian and {Jiang}, Linhua and {Rhoads}, James E. and {Malhotra}, Sangeeta and {Barrientos}, L. Felipe and {Wold}, Isak and {Infante}, Leopoldo and {Zhu}, Shuairu and {Ji}, Xiang and {Fu}, Xiaodan},
        title = "{Discovery of Local Analogs to JWST's Little Red Dots}",
      journal = {\apjl},
         year = 2025,
        month = feb,
       volume = {980},
       number = {2},
          eid = {L34},
        pages = {L34},
          doi = {10.3847/2041-8213/adaaf1},
archivePrefix = {arXiv},
       eprint = {2412.08396},
 primaryClass = {astro-ph.GA},
       adsurl = {https://ui.adsabs.harvard.edu/abs/2025ApJ...980L..34L}
}

@ARTICLE{Naidu2025,
       author = {{Naidu}, Rohan P. and {Matthee}, Jorryt and {Katz}, Harley and {de Graaff}, Anna and {Oesch}, Pascal A. and {Smith}, Aaron and {Greene}, Jenny E. and {Brammer}, Gabriel and {Weibel}, Andrea and {Hviding}, Raphael and et al.},
        title = "{A gas-enshrouded and gas-reddened black hole at cosmic dawn}",
      journal = {\nat},
         year = 2026,
        month = aug,
       volume = {656},
       number = {8127},
        pages = {329-333},
          doi = {10.1038/s41586-026-10846-4},
archivePrefix = {arXiv},
       eprint = {2503.16596},
 primaryClass = {astro-ph.GA},
       adsurl = {https://scixplorer.org/abs/2026Natur.656..329N}
}

@ARTICLE{Rusakov2025,
       author = {{Rusakov}, V. and {Watson}, D. and {Nikopoulos}, G.~P. and {Brammer}, G. and {Gottumukkala}, R. and {Harvey}, T. and {Heintz}, K.~E. and {Damgaard}, R. and {Sim}, S.~A. and {Sneppen}, A. and {Vijayan}, A.~P. and {Adams}, N. and {Austin}, D. and {Conselice}, C.~J. and {Goolsby}, C.~M. and {Toft}, S. and {Witstok}, J.},
        title = "{Little red dots as young supermassive black holes in dense ionized cocoons}",
      journal = {\nat},
         year = 2026,
        month = jan,
       volume = {649},
       number = {8097},
        pages = {574-579},
          doi = {10.1038/s41586-025-09900-4},
archivePrefix = {arXiv},
       eprint = {2503.16595},
 primaryClass = {astro-ph.GA},
       adsurl = {https://ui.adsabs.harvard.edu/abs/2026Natur.649..574R}
}

@ARTICLE{Zhuang2025,
       author = {{Zhuang}, Ming-Yang and {Li}, Junyao and {Shen}, Yue and {Lin}, Xiaojing and {Shapley}, Alice E. and {Wang}, Feige and {Wu}, Qiaoya and {Yang}, Qian},
        title = "{NEXUS: A Spectroscopic Census of Broad-line AGNs and Little Red Dots at 3 {\ensuremath{\lesssim}} z {\ensuremath{\lesssim}} 6}",
      journal = {\apj},
         year = 2026,
        month = mar,
       volume = {999},
       number = {1},
          eid = {31},
        pages = {31},
          doi = {10.3847/1538-4357/ae3612},
archivePrefix = {arXiv},
       eprint = {2505.20393},
 primaryClass = {astro-ph.GA},
       adsurl = {https://ui.adsabs.harvard.edu/abs/2026ApJ...999...31Z}
}

@ARTICLE{Inayoshic,
       author = {{Inayoshi}, Kohei and {Murase}, Kohta and {Kashiyama}, Kazumi},
        title = "{Spectral Uniformity of Little Red Dots: A Natural Outcome of Coevolving Seed Black Holes and Nascent Starbursts}",
      journal = {\apj},
         year = 2026,
        month = mar,
       volume = {1000},
       number = {1},
          eid = {90},
        pages = {90},
          doi = {10.3847/1538-4357/ae42ce},
archivePrefix = {arXiv},
       eprint = {2509.19422},
 primaryClass = {astro-ph.GA},
       adsurl = {https://ui.adsabs.harvard.edu/abs/2026ApJ..1000...90I}
}

@ARTICLE{Ma2025,
       author = {{Ma}, Yilun and {Greene}, Jenny E. and {Setton}, David J. and {Goulding}, Andy D. and {Annunziatella}, Marianna and {Fan}, Xiaohui and {Kokorev}, Vasily and {Labbe}, Ivo and {Li}, Jiaxuan and {Lin}, Xiaojing and {Marchesini}, Danilo and {Matthee}, Jorryt and {Robbins}, Luke and {Sajina}, Anna and {Sawicki}, Marcin and {Telford}, O. Grace},
        title = "{Counting Little Red Dots at z < 4 with Ground-based Surveys and Spectroscopic Follow-up}",
      journal = {\apj},
         year = 2026,
        month = mar,
       volume = {1000},
       number = {1},
          eid = {59},
        pages = {59},
          doi = {10.3847/1538-4357/ae4596},
archivePrefix = {arXiv},
       eprint = {2504.08032},
 primaryClass = {astro-ph.GA},
       adsurl = {https://ui.adsabs.harvard.edu/abs/2026ApJ..1000...59M}
}

@ARTICLE{Merida2025_ms,
       author = {{M{\'e}rida}, Rosa M. and {Sawicki}, Marcin and {Iyer}, Kartheik G. and {Noirot}, Ga{\"e}l and {Willott}, Chris J. and {Brada{\v{c}}}, Maru{\v{s}}a and {Desprez}, Guillaume and {Martis}, Nicholas S. and {Muzzin}, Adam and {Rihtar{\v{s}}i{\v{c}}}, Gregor and {Sarrouh}, Ghassan T.~E. and {Favaro}, Jeremy and {Gaspar}, Gaia and {Harshan}, Anishya and {Jude{\v{z}}}, Jon},
        title = "{Probing the star formation main sequence down to {}10$^{7}$ M$_{{\ensuremath{\odot}}}$ at 1 < z < 9}",
      journal = {\aap},
         year = 2026,
        month = feb,
       volume = {707},
          eid = {A5},
        pages = {A5},
          doi = {10.1051/0004-6361/202557448},
archivePrefix = {arXiv},
       eprint = {2509.22871},
 primaryClass = {astro-ph.GA},
       adsurl = {https://ui.adsabs.harvard.edu/abs/2026A&A...707A...5M}
}

@ARTICLE{Finkelstein2025,
       author = {{Finkelstein}, Steven L. and {Bagley}, Micaela B. and {Arrabal Haro}, Pablo and {Dickinson}, Mark and {Ferguson}, Henry C. and {Kartaltepe}, Jeyhan S. and {Kocevski}, Dale D. and {Koekemoer}, Anton M. and {Lotz}, Jennifer M. and {Papovich}, Casey and {P{\'e}rez-Gonz{\'a}lez}, Pablo G. and {Pirzkal}, Nor and {Somerville}, Rachel S. and {Trump}, Jonathan R. and {Yang}, Guang and {Yung}, L.~Y. Aaron and {Fontana}, Adriano and {Grazian}, Andrea and {Grogin}, Norman A. and {Kewley}, Lisa J. and {Kirkpatrick}, Allison and {Larson}, Rebecca L. and {Pentericci}, Laura and {Ravindranath}, Swara and {Wilkins}, Stephen M. and {Almaini}, Omar and {Amor{\'\i}n}, Ricardo O. and {Barro}, Guillermo and {Bhatawdekar}, Rachana and {Bisigello}, Laura and {Brooks}, Madisyn and {Buat}, V{\'e}ronique and {Buitrago}, Fernando and {Burgarella}, Denis and {Calabr{\`o}}, Antonello and {Castellano}, Marco and {Cheng}, Yingjie and {Cleri}, Nikko J. and {Cole}, Justin W. and {Cooper}, M.~C. and {Cooper}, Olivia R. and {Costantin}, Luca and {Cox}, Isa G. and {Croton}, Darren and {Daddi}, Emanuele and {Davis}, Kelcey and {Dekel}, Avishai and {Elbaz}, David and {Fern{\'a}ndez}, Vital and {Fujimoto}, Seiji and {Gandolfi}, Giovanni and {Gardner}, Jonathan P. and {Gawiser}, Eric and {Giavalisco}, Mauro and {G{\'o}mez-Guijarro}, Carlos and {Guo}, Yuchen and {Gupta}, Ansh R. and {Hathi}, Nimish P. and {Harish}, Santosh and {Henry}, Aur{\'e}lien and {Hirschmann}, Michaela and {Hu}, Weida and {Hutchison}, Taylor A. and {Iyer}, Kartheik G. and {Jaskot}, Anne E. and {Jha}, Saurabh W. and {Jung}, Intae and {Kassin}, Susan A. and {Kokorev}, Vasily and {Kurczynski}, Peter and {Leung}, Gene C.~K. and {Llerena}, Mario and {Long}, Arianna S. and {Lucas}, Ray A. and {Lu}, Shiying and {McGrath}, Elizabeth J. and {McIntosh}, Daniel H. and {Merlin}, Emiliano and {Mobasher}, Bahram and {Morales}, Alexa M. and {Napolitano}, Lorenzo and {Pacucci}, Fabio and {Pandya}, Viraj and {Rafelski}, Marc and {Rodighiero}, Giulia and {Rose}, Caitlin and {Santini}, Paola and {Seill{\'e}}, Lise-Marie and {Simons}, Raymond C. and {Shen}, Lu and {Straughn}, Amber N. and {Tacchella}, Sandro and {Taylor}, Anthony J. and {Vanderhoof}, Brittany N. and {Vega-Ferrero}, Jes{\'u}s and {Weiner}, Benjamin J. and {Willmer}, Christopher N.~A. and {Zhu}, Peixin and {Bell}, Eric F. and {Wuyts}, Stijn and {Holwerda}, Benne W. and {Wang}, Xin and {Wang}, Weichen and {Zavala}, Jorge A. and {CEERS Collaboration}},
        title = "{The Cosmic Evolution Early Release Science Survey (CEERS)}",
      journal = {\apjl},
         year = 2025,
        month = apr,
       volume = {983},
       number = {1},
          eid = {L4},
        pages = {L4},
          doi = {10.3847/2041-8213/adbbd3},
archivePrefix = {arXiv},
       eprint = {2501.04085},
 primaryClass = {astro-ph.GA},
       adsurl = {https://ui.adsabs.harvard.edu/abs/2025ApJ...983L...4F}
}

@ARTICLE{Kido2025,
       author = {{Kido}, Daisaburo and {Ioka}, Kunihito and {Hotokezaka}, Kenta and {Inayoshi}, Kohei and {Irwin}, Christopher M.},
        title = "{Black hole envelopes in Little Red Dots}",
      journal = {\mnras},
         year = 2025,
        month = dec,
       volume = {544},
       number = {4},
        pages = {3407-3416},
          doi = {10.1093/mnras/staf1898},
archivePrefix = {arXiv},
       eprint = {2505.06965},
 primaryClass = {astro-ph.HE},
       adsurl = {https://ui.adsabs.harvard.edu/abs/2025MNRAS.544.3407K}
}

@ARTICLE{deGraaf2025Rubies,
       author = {{de Graaff}, Anna and {Brammer}, Gabriel and {Weibel}, Andrea and {Lewis}, Zach and {Maseda}, Michael V. and {Oesch}, Pascal A. and {Bezanson}, Rachel and {Boogaard}, Leindert A. and {Cleri}, Nikko J. and {Cooper}, Olivia R. and {Gottumukkala}, Rashmi and {Greene}, Jenny E. and {Hirschmann}, Michaela and {Hviding}, Raphael E. and {Katz}, Harley and {Labb{\'e}}, Ivo and {Leja}, Joel and {Matthee}, Jorryt and {McConachie}, Ian and {Miller}, Tim B. and {Naidu}, Rohan P. and {Price}, Sedona H. and {Rix}, Hans-Walter and {Setton}, David J. and {Suess}, Katherine A. and {Wang}, Bingjie and {Whitaker}, Katherine E. and {Williams}, Christina C.},
        title = "{RUBIES: A complete census of the bright and red distant Universe with JWST/NIRSpec}",
      journal = {\aap},
         year = 2025,
        month = may,
       volume = {697},
          eid = {A189},
        pages = {A189},
          doi = {10.1051/0004-6361/202452186},
archivePrefix = {arXiv},
       eprint = {2409.05948},
 primaryClass = {astro-ph.GA},
       adsurl = {https://ui.adsabs.harvard.edu/abs/2025A&A...697A.189D}
}

@ARTICLE{deGraaf2025,
       author = {{de Graaff}, Anna and {Rix}, Hans-Walter and {Naidu}, Rohan P. and {Labb{\'e}}, Ivo and {Wang}, Bingjie and {Leja}, Joel and {Matthee}, Jorryt and {Katz}, Harley and {Greene}, Jenny E. and {Hviding}, Raphael E. and {Baggen}, Josephine and {Bezanson}, Rachel and {Boogaard}, Leindert A. and {Brammer}, Gabriel and {Dayal}, Pratika and {van Dokkum}, Pieter and {Goulding}, Andy D. and {Hirschmann}, Michaela and {Maseda}, Michael V. and {McConachie}, Ian and {Miller}, Tim B. and {Nelson}, Erica and {Oesch}, Pascal A. and {Setton}, David J. and {Shivaei}, Irene and {Weibel}, Andrea and {Whitaker}, Katherine E. and {Williams}, Christina C.},
        title = "{A remarkable ruby: Absorption in dense gas, rather than evolved stars, drives the extreme Balmer break of a little red dot at z = 3.5}",
      journal = {\aap},
         year = 2025,
        month = sep,
       volume = {701},
          eid = {A168},
        pages = {A168},
          doi = {10.1051/0004-6361/202554681},
archivePrefix = {arXiv},
       eprint = {2503.16600},
 primaryClass = {astro-ph.GA},
       adsurl = {https://ui.adsabs.harvard.edu/abs/2025A&A...701A.168D}
}

@ARTICLE{Ji2025,
       author = {{Ji}, Xihan and {Maiolino}, Roberto and {{\"U}bler}, Hannah and {Scholtz}, Jan and {D'Eugenio}, Francesco and {Sun}, Fengwu and {Perna}, Michele and {Turner}, Hannah and {Carniani}, Stefano and {Arribas}, Santiago and {Bennett}, Jake S. and {Bunker}, Andrew and {Charlot}, St{\'e}phane and {Cresci}, Giovanni and {Curti}, Mirko and {Egami}, Eiichi and {Fabian}, Andy and {Inayoshi}, Kohei and {Isobe}, Yuki and {Jones}, Gareth and {Juod{\v{z}}balis}, Ignas and {Kumari}, Nimisha and {Lyu}, Jianwei and {Mazzolari}, Giovanni and {Parlanti}, Eleonora and {Robertson}, Brant and {Rodr{\'\i}guez Del Pino}, Bruno and {Schneider}, Raffaella and {Sijacki}, Debora and {Tacchella}, Sandro and {Trinca}, Alessandro and {Valiante}, Rosa and {Venturi}, Giacomo and {Volonteri}, Marta and {Willott}, Chris and {Witten}, Callum and {Witstok}, Joris},
        title = "{BlackTHUNDER ─ A non-stellar Balmer break in a black hole-dominated little red dot at z = 7.04}",
      journal = {\mnras},
         year = 2025,
        month = dec,
       volume = {544},
       number = {4},
        pages = {3900-3935},
          doi = {10.1093/mnras/staf1867},
archivePrefix = {arXiv},
       eprint = {2501.13082},
 primaryClass = {astro-ph.GA},
       adsurl = {https://ui.adsabs.harvard.edu/abs/2025MNRAS.544.3900J}
}

@ARTICLE{Rinaldi2025,
       author = {{Rinaldi}, P. and {Bonaventura}, N. and {Rieke}, G.~H. and {Alberts}, S. and {Caputi}, K.~I. and {Baker}, W.~M. and {Baum}, S. and {Bhatawdekar}, R. and {Bunker}, A.~J. and {Carniani}, S. and et al.},
        title = "{Not Just a Dot: The Complex UV Morphology and Underlying Properties of Little Red Dots}",
      journal = {\apj},
         year = 2025,
        month = oct,
       volume = {992},
       number = {1},
          eid = {71},
        pages = {71},
          doi = {10.3847/1538-4357/adfa10},
archivePrefix = {arXiv},
       eprint = {2411.14383},
 primaryClass = {astro-ph.GA},
       adsurl = {https://scixplorer.org/abs/2025ApJ...992...71R}
}

@ARTICLE{Yanagisawa2026,
       author = {{Yanagisawa}, Hiroto and {Ouchi}, Masami and {Golubchik}, Miriam and {Oguri}, Masamune and {Fujimoto}, Seiji and {Kokorev}, Vasily and {Brammer}, Gabriel and {Sun}, Fengwu and {Nakane}, Minami and {Harikane}, Yuichi and et al.},
        title = "{VENUS: Two Faint Little Red Dots Separated by $\sim150\,\mathrm{pc}$ Hidden in a Single Lensed Galaxy at $z\sim7$}",
      journal = {arXiv e-prints},
         year = 2026,
        month = jan,
          eid = {arXiv:2601.06015},
        pages = {arXiv:2601.06015},
          doi = {10.48550/arXiv.2601.06015},
archivePrefix = {arXiv},
       eprint = {2601.06015},
 primaryClass = {astro-ph.GA},
       adsurl = {https://scixplorer.org/abs/2026arXiv260106015Y},
      note = {accepted for publication in ApJ}
}

@ARTICLE{Tanaka2026,
       author = {{Tanaka}, Takumi S. and {Silverman}, John D. and {Shimasaku}, Kazuhiro and {Arita}, Junya and {Akins}, Hollis B. and {Wang}, Feige and {Inayoshi}, Kohei and {Ding}, Xuheng and {Onoue}, Masafusa and {Liu}, Zhaoxuan and et al.},
        title = "{Hidden in Pixels. I. Discovery of dual ``little red dots'' indicates excess clustering on kilo-parsec scales}",
      journal = {\pasj},
         year = 2026,
        month = oct,
       volume = {78},
       number = {5},
        pages = {1684-1704},
          doi = {10.1093/pasj/psag092},
archivePrefix = {arXiv},
       eprint = {2412.14246},
 primaryClass = {astro-ph.GA},
       adsurl = {https://scixplorer.org/abs/2026PASJ...78.1684T}
}

@ARTICLE{Chen2025,
       author = {{Chen}, Chang-Hao and {Ho}, Luis C. and {Li}, Ruancun and {Inayoshi}, Kohei},
        title = "{The Physical Nature of the Off-center Extended Emission Associated with the Little Red Dots}",
      journal = {\apjl},
         year = 2025,
        month = aug,
       volume = {989},
       number = {1},
          eid = {L12},
        pages = {L12},
          doi = {10.3847/2041-8213/adee0a},
archivePrefix = {arXiv},
       eprint = {2505.03183},
 primaryClass = {astro-ph.GA},
       adsurl = {https://ui.adsabs.harvard.edu/abs/2025ApJ...989L..12C}
}

@ARTICLE{Williams2025,
       author = {{Williams}, Christina C. and {Oesch}, Pascal A. and {Weibel}, Andrea and {Brammer}, Gabriel and {Cloonan}, Aidan P. and {Whitaker}, Katherine E. and {Barrufet}, Laia and {Bezanson}, Rachel and {Bowler}, Rebecca A.~A. and {Dayal}, Pratika and {Franx}, Marijn and {Greene}, Jenny E. and {Hutter}, Anne and {Ji}, Zhiyuan and {Labb{\'e}}, Ivo and {Manning}, Sinclaire M. and {Maseda}, Michael V. and {Xiao}, Mengyuan},
        title = "{The PANORAMIC Survey: Pure Parallel Wide Area Legacy Imaging with JWST/NIRCam}",
      journal = {\apj},
         year = 2025,
        month = feb,
       volume = {979},
       number = {2},
          eid = {140},
        pages = {140},
          doi = {10.3847/1538-4357/ad97bc},
archivePrefix = {arXiv},
       eprint = {2410.01875},
 primaryClass = {astro-ph.GA},
       adsurl = {https://ui.adsabs.harvard.edu/abs/2025ApJ...979..140W}
}

@ARTICLE{Bezanson2024,
       author = {{Bezanson}, Rachel and {Labbe}, Ivo and {Whitaker}, Katherine E. and {Leja}, Joel and {Price}, Sedona H. and {Franx}, Marijn and {Brammer}, Gabriel and {Marchesini}, Danilo and {Zitrin}, Adi and {Wang}, Bingjie and {Weaver}, John R. and {Furtak}, Lukas J. and {Atek}, Hakim and {Coe}, Dan and {Cutler}, Sam E. and {Dayal}, Pratika and {van Dokkum}, Pieter and {Feldmann}, Robert and {F{\"o}rster Schreiber}, Natascha M. and {Fujimoto}, Seiji and {Geha}, Marla and {Glazebrook}, Karl and {de Graaff}, Anna and {Greene}, Jenny E. and {Juneau}, St{\'e}phanie and {Kassin}, Susan and {Kriek}, Mariska and {Khullar}, Gourav and {Maseda}, Michael and {Mowla}, Lamiya A. and {Muzzin}, Adam and {Nanayakkara}, Themiya and {Nelson}, Erica J. and {Oesch}, Pascal A. and {Pacifici}, Camilla and {Pan}, Richard and {Papovich}, Casey and {Setton}, David J. and {Shapley}, Alice E. and {Smit}, Renske and {Stefanon}, Mauro and {Taylor}, Edward N. and {Williams}, Christina C.},
        title = "{The JWST UNCOVER Treasury Survey: Ultradeep NIRSpec and NIRCam Observations before the Epoch of Reionization}",
      journal = {\apj},
         year = 2024,
        month = oct,
       volume = {974},
       number = {1},
          eid = {92},
        pages = {92},
          doi = {10.3847/1538-4357/ad66cf},
archivePrefix = {arXiv},
       eprint = {2212.04026},
 primaryClass = {astro-ph.GA},
       adsurl = {https://ui.adsabs.harvard.edu/abs/2024ApJ...974...92B}
}

@ARTICLE{Maseda2024,
       author = {{Maseda}, Michael V. and {de Graaff}, Anna and {Franx}, Marijn and {Rix}, Hans-Walter and {Carniani}, Stefano and {Laseter}, Isaac and {Dudzevi{\v{c}}i{\={u}}t{\.{e}}}, Ugn{\.{e}} and {Rawle}, Tim and {Parlanti}, Eleonora and {Arribas}, Santiago and {Bunker}, Andrew J. and {Cameron}, Alex J. and {Charlot}, Stephane and {Curti}, Mirko and {D'Eugenio}, Francesco and {Jones}, Gareth C. and {Kumari}, Nimisha and {Maiolino}, Roberto and {{\"U}bler}, Hannah and {Saxena}, Aayush and {Smit}, Renske and {Willott}, Chris and {Witstok}, Joris},
        title = "{The NIRSpec Wide GTO Survey}",
      journal = {\aap},
         year = 2024,
        month = sep,
       volume = {689},
          eid = {A73},
        pages = {A73},
          doi = {10.1051/0004-6361/202449914},
archivePrefix = {arXiv},
       eprint = {2403.05506},
 primaryClass = {astro-ph.GA},
       adsurl = {https://ui.adsabs.harvard.edu/abs/2024A&A...689A..73M}
}

@ARTICLE{Shen2024,
       author = {{Shen}, Yue and {Zhuang}, Ming-Yang and {Li}, Junyao and {Burgasser}, Adam J. and {Fan}, Xiaohui and {Greene}, Jenny E. and {Narayan}, Gautham and {Shapley}, Alice E. and {Sun}, Fengwu and {Wang}, Feige and {Yang}, Qian},
        title = "{NEXUS: the North ecliptic pole EXtragalactic Unified Survey}",
      journal = {arXiv e-prints},
         year = 2024,
        month = aug,
          eid = {arXiv:2408.12713},
        pages = {arXiv:2408.12713},
          doi = {10.48550/arXiv.2408.12713},
archivePrefix = {arXiv},
       eprint = {2408.12713},
 primaryClass = {astro-ph.GA},
       adsurl = {https://ui.adsabs.harvard.edu/abs/2024arXiv240812713S}
}

@ARTICLE{deGraaf_review,
       author = {{de Graaff}, Anna and {Hviding}, Raphael E. and {Naidu}, Rohan P. and {Greene}, Jenny E. and {Miller}, Tim B. and {Leja}, Joel and {Matthee}, Jorryt and {Brammer}, Gabriel and {Katz}, Harley and {Bezanson}, Rachel and et al.},
        title = "{Little red dots host black hole stars: a unified family of gas-reddened AGN revealed by JWST/NIRSpec spectroscopy}",
      journal = {\mnras},
         year = 2026,
        month = sep,
       volume = {551},
       number = {3},
          eid = {stag1567},
        pages = {stag1567},
          doi = {10.1093/mnras/stag1567},
archivePrefix = {arXiv},
       eprint = {2511.21820},
 primaryClass = {astro-ph.GA},
       adsurl = {https://scixplorer.org/abs/2026MNRAS.551g1567D}
}

@ARTICLE{Inayoshi2024,
       author = {{Inayoshi}, Kohei and {Maiolino}, Roberto},
        title = "{Extremely Dense Gas around Little Red Dots and High-redshift Active Galactic Nuclei: A Nonstellar Origin of the Balmer Break and Absorption Features}",
      journal = {\apjl},
         year = 2025,
        month = feb,
       volume = {980},
       number = {2},
          eid = {L27},
        pages = {L27},
          doi = {10.3847/2041-8213/adaebd},
archivePrefix = {arXiv},
       eprint = {2409.07805},
 primaryClass = {astro-ph.GA},
       adsurl = {https://ui.adsabs.harvard.edu/abs/2025ApJ...980L..27I}
}

@ARTICLE{Perez-Gonzalez2024,
       author = {{P{\'e}rez-Gonz{\'a}lez}, Pablo G. and {Barro}, Guillermo and {Rieke}, George H. and {Lyu}, Jianwei and {Rieke}, Marcia and {Alberts}, Stacey and {Williams}, Christina C. and {Hainline}, Kevin and {Sun}, Fengwu and {Pusk{\'a}s}, D{\'a}vid and {Annunziatella}, Marianna and {Baker}, William M. and {Bunker}, Andrew J. and {Egami}, Eiichi and {Ji}, Zhiyuan and {Johnson}, Benjamin D. and {Robertson}, Brant and {Rodr{\'\i}guez Del Pino}, Bruno and {Rujopakarn}, Wiphu and {Shivaei}, Irene and {Tacchella}, Sandro and {Willmer}, Christopher N.~A. and {Willott}, Chris},
        title = "{What Is the Nature of Little Red Dots and what Is Not, MIRI SMILES Edition}",
      journal = {\apj},
         year = 2024,
        month = jun,
       volume = {968},
       number = {1},
          eid = {4},
        pages = {4},
          doi = {10.3847/1538-4357/ad38bb},
archivePrefix = {arXiv},
       eprint = {2401.08782},
 primaryClass = {astro-ph.GA},
       adsurl = {https://ui.adsabs.harvard.edu/abs/2024ApJ...968....4P}
}

@ARTICLE{Kokorev2024,
       author = {{Kokorev}, Vasily and {Caputi}, Karina I. and {Greene}, Jenny E. and {Dayal}, Pratika and {Trebitsch}, Maxime and {Cutler}, Sam E. and {Fujimoto}, Seiji and {Labb{\'e}}, Ivo and {Miller}, Tim B. and {Iani}, Edoardo and {Navarro-Carrera}, Rafael and {Rinaldi}, Pierluigi},
        title = "{A Census of Photometrically Selected Little Red Dots at 4 < z < 9 in JWST Blank Fields}",
      journal = {\apj},
         year = 2024,
        month = jun,
       volume = {968},
       number = {1},
          eid = {38},
        pages = {38},
          doi = {10.3847/1538-4357/ad4265},
archivePrefix = {arXiv},
       eprint = {2401.09981},
 primaryClass = {astro-ph.GA},
       adsurl = {https://ui.adsabs.harvard.edu/abs/2024ApJ...968...38K}
}

@ARTICLE{Willott2022,
       author = {{Willott}, Chris J. and {Doyon}, Ren{\'e} and {Albert}, Loic and {Brammer}, Gabriel B. and {Dixon}, William V. and {Muzic}, Koraljka and {Ravindranath}, Swara and {Scholz}, Aleks and {Abraham}, Roberto and {Artigau}, {\'E}tienne and {Brada{\v{c}}}, Maru{\v{s}}a and {Goudfrooij}, Paul and {Hutchings}, John B. and {Iyer}, Kartheik G. and {Jayawardhana}, Ray and {LaMassa}, Stephanie and {Martis}, Nicholas and {Meyer}, Michael R. and {Morishita}, Takahiro and {Mowla}, Lamiya and {Muzzin}, Adam and {Noirot}, Ga{\"e}l and {Pacifici}, Camilla and {Rowlands}, Neil and {Sarrouh}, Ghassan and {Sawicki}, Marcin and {Taylor}, Joanna M. and {Volk}, Kevin and {Zabl}, Johannes},
        title = "{The Near-infrared Imager and Slitless Spectrograph for the James Webb Space Telescope. II. Wide Field Slitless Spectroscopy}",
      journal = {\pasp},
         year = 2022,
        month = feb,
       volume = {134},
       number = {1032},
          eid = {025002},
        pages = {025002},
          doi = {10.1088/1538-3873/ac5158},
archivePrefix = {arXiv},
       eprint = {2202.01714},
 primaryClass = {astro-ph.IM},
       adsurl = {https://ui.adsabs.harvard.edu/abs/2022PASP..134b5002W}
}

@ARTICLE{Merida2026b,
       author = {{M{\'e}rida}, Rosa M. and {Sawicki}, Marcin and {Willott}, Chris J. and {Gaspar}, Gaia and {Iyer}, Kartheik G.},
        title = "{UV-to-optical insights into the black hole star model in little red dots}",
      journal = {\aap},
         year = 2026,
        month = oct,
       volume = {714},
          eid = {A324},
        pages = {A324},
          doi = {10.1051/0004-6361/202661390},
archivePrefix = {arXiv},
       eprint = {2606.12355},
 primaryClass = {astro-ph.GA},
       adsurl = {https://ui.adsabs.harvard.edu/abs/2026A&A...714A.324M}
}

@ARTICLE{Ramos-Almeida2026,
       author = {{Ramos Almeida}, C. and {Maiolino}, R. and {Garc{\'\i}a-Bernete}, I. and {Alonso-Herrero}, A. and {Zhang}, L. and {Pereira-Santaella}, M. and {Asensio Ramos}, A. and {H{\"o}nig}, S. and {Levenson}, N. and {P{\'e}rez-Gonz{\'a}lez}, P. and et al.},
        title = "{The Galaxy Activity, Torus, and Outflow Survey: N. Little Red Dots are not dust deficient: constraints from Seyfert 1 JWST spectra}",
      journal = {arXiv e-prints},
         year = 2026,
        month = nov,
          eid = {arXiv:2611.26483},
        pages = {arXiv:2611.26483},
          doi = {10.48550/arXiv.2611.26483},
archivePrefix = {arXiv},
       eprint = {2611.26483},
 primaryClass = {astro-ph.GA},
       adsurl = {https://scixplorer.org/abs/2026arXiv261126483R},
      note = {Submitted to A\&A}
}

@ARTICLE{Sneppen2026c,
       author = {{Sneppen}, Albert and {Watson}, Darach and {Matthews}, James H. and {Nikopoulos}, Georgios},
        title = "{The nature of `little blue dots'}",
      journal = {\aap},
         year = 2026,
        month = oct,
       volume = {714},
          eid = {A465},
        pages = {A465},
          doi = {10.1051/0004-6361/202661427},
archivePrefix = {arXiv},
       eprint = {2606.12509},
 primaryClass = {astro-ph.GA},
       adsurl = {https://ui.adsabs.harvard.edu/abs/2026A&A...714A.465S}
}

@ARTICLE{Barrufet2026,
       author = {{Barrufet}, L. and {Dunlop}, J.~S. and {Hamadouche}, M.~L. and {Mezcua}, M. and {Herrero-Carrion}, D. and {Santos-Lleo}, M. and {Gottumukkala}, R. and {Spinoso}, D. and {Donnan}, C.~T.},
        title = "{Beyond orientation: Evidence for distinct physical regimes among Little Red Dots and Little Blue Dots}",
      journal = {arXiv e-prints},
         year = 2026,
        month = aug,
          eid = {arXiv:2608.21522},
        pages = {arXiv:2608.21522},
          doi = {10.48550/arXiv.2608.21522},
archivePrefix = {arXiv},
       eprint = {2608.21522},
 primaryClass = {astro-ph.GA},
       adsurl = {https://ui.adsabs.harvard.edu/abs/2026arXiv260821522B}
}

@ARTICLE{Windhorst2023,
       author = {{Windhorst}, Rogier A. and {Cohen}, Seth H. and {Jansen}, Rolf A. and {Summers}, Jake and {Tompkins}, Scott and {Conselice}, Christopher J. and {Driver}, Simon P. and {Yan}, Haojing and {Coe}, Dan and {Frye}, Brenda and {Grogin}, Norman and {Koekemoer}, Anton and {Marshall}, Madeline A. and {O'Brien}, Rosalia and {Pirzkal}, Nor and {Robotham}, Aaron and {Ryan}, Russell E. and {Willmer}, Christopher N.~A. and {Carleton}, Timothy and {Diego}, Jose M. and {Keel}, William C. and {Porto}, Paolo and {Redshaw}, Caleb and {Scheller}, Sydney and {Wilkins}, Stephen M. and {Willner}, S.~P. and {Zitrin}, Adi and {Adams}, Nathan J. and {Austin}, Duncan and {Arendt}, Richard G. and {Beacom}, John F. and {Bhatawdekar}, Rachana A. and {Bradley}, Larry D. and {Broadhurst}, Tom and {Cheng}, Cheng and {Civano}, Francesca and {Dai}, Liang and {Dole}, Herv{\'e} and {D'Silva}, Jordan C.~J. and {Duncan}, Kenneth J. and {Fazio}, Giovanni G. and {Ferrami}, Giovanni and {Ferreira}, Leonardo and {Finkelstein}, Steven L. and {Furtak}, Lukas J. and {Gim}, Hansung B. and {Griffiths}, Alex and {Hammel}, Heidi B. and {Harrington}, Kevin C. and {Hathi}, Nimish P. and {Holwerda}, Benne W. and {Honor}, Rachel and {Huang}, Jia-Sheng and {Hyun}, Minhee and {Im}, Myungshin and {Joshi}, Bhavin A. and {Kamieneski}, Patrick S. and {Kelly}, Patrick and {Larson}, Rebecca L. and {Li}, Juno and {Lim}, Jeremy and {Ma}, Zhiyuan and {Maksym}, Peter and {Manzoni}, Giorgio and {Meena}, Ashish Kumar and {Milam}, Stefanie N. and {Nonino}, Mario and {Pascale}, Massimo and {Petric}, Andreea and {Pierel}, Justin D.~R. and {Polletta}, Maria del Carmen and {R{\"o}ttgering}, Huub J.~A. and {Rutkowski}, Michael J. and {Smail}, Ian and {Straughn}, Amber N. and {Strolger}, Louis-Gregory and {Swirbul}, Andi and {Trussler}, James A.~A. and {Wang}, Lifan and {Welch}, Brian and {B. Wyithe}, J. Stuart and {Yun}, Min and {Zackrisson}, Erik and {Zhang}, Jiashuo and {Zhao}, Xiurui},
        title = "{JWST PEARLS. Prime Extragalactic Areas for Reionization and Lensing Science: Project Overview and First Results}",
      journal = {\aj},
         year = 2023,
        month = jan,
       volume = {165},
       number = {1},
          eid = {13},
        pages = {13},
          doi = {10.3847/1538-3881/aca163},
archivePrefix = {arXiv},
       eprint = {2209.04119},
 primaryClass = {astro-ph.CO},
       adsurl = {https://ui.adsabs.harvard.edu/abs/2023AJ....165...13W}
}

@ARTICLE{Speagle2014,
       author = {{Speagle}, J.~S. and {Steinhardt}, C.~L. and {Capak}, P.~L. and {Silverman}, J.~D.},
        title = "{A Highly Consistent Framework for the Evolution of the Star-Forming ``Main Sequence'' from z \raisebox{-0.5ex}\textasciitilde 0-6}",
      journal = {\apjs},
         year = 2014,
        month = oct,
       volume = {214},
       number = {2},
          eid = {15},
        pages = {15},
          doi = {10.1088/0067-0049/214/2/15},
archivePrefix = {arXiv},
       eprint = {1405.2041},
 primaryClass = {astro-ph.GA},
       adsurl = {https://scixplorer.org/abs/2014ApJS..214...15S}
}

@ARTICLE{Hsiao2023,
       author = {{Hsiao}, Tiger Yu-Yang and {Coe}, Dan and {Abdurro'uf} and {Whitler}, Lily and {Jung}, Intae and {Khullar}, Gourav and {Meena}, Ashish Kumar and {Dayal}, Pratika and {Barrow}, Kirk S.~S. and {Santos-Olmsted}, Lillian and et al.},
        title = "{JWST Reveals a Possible z {\ensuremath{\sim}} 11 Galaxy Merger in Triply Lensed MACS0647─JD}",
      journal = {\apjl},
         year = 2023,
        month = jun,
       volume = {949},
       number = {2},
          eid = {L34},
        pages = {L34},
          doi = {10.3847/2041-8213/acc94b},
archivePrefix = {arXiv},
       eprint = {2210.14123},
 primaryClass = {astro-ph.GA},
       adsurl = {https://scixplorer.org/abs/2023ApJ...949L..34H}
}

@ARTICLE{Welch2023,
       author = {{Welch}, Brian and {Coe}, Dan and {Zitrin}, Adi and {Diego}, Jose M. and {Windhorst}, Rogier and {Mandelker}, Nir and {Vanzella}, Eros and {Ravindranath}, Swara and {Zackrisson}, Erik and {Florian}, Michael and et al.},
        title = "{RELICS: Small-scale Star Formation in Lensed Galaxies at z = 6-10}",
      journal = {\apj},
         year = 2023,
        month = jan,
       volume = {943},
       number = {1},
          eid = {2},
        pages = {2},
          doi = {10.3847/1538-4357/aca8a8},
archivePrefix = {arXiv},
       eprint = {2207.03532},
 primaryClass = {astro-ph.GA},
       adsurl = {https://scixplorer.org/abs/2023ApJ...943....2W}
}

@ARTICLE{Muzzin2025,
       author = {{Muzzin}, Adam and {Suess}, Katherine A. and {Marchesini}, Danilo and {Robbins}, Luke and {Willott}, Chris J. and {Alberts}, Stacey and {Antwi-Danso}, Jacqueline and {Asada}, Yoshihisa and {Brammer}, Gabriel and {Cutler}, Sam E. and et al.},
        title = "{MINERVA: A NIRCam Medium Band and MIRI Imaging Survey to Unlock the Hidden Gems of the Distant Universe}",
      journal = {arXiv e-prints},
         year = 2025,
        month = jul,
          eid = {arXiv:2507.19706},
        pages = {arXiv:2507.19706},
          doi = {10.48550/arXiv.2507.19706},
archivePrefix = {arXiv},
       eprint = {2507.19706},
 primaryClass = {astro-ph.GA},
       adsurl = {https://scixplorer.org/abs/2025arXiv250719706M},
      note = {submitted to ApJS}
}

@ARTICLE{Schindler2026,
       author = {{Schindler}, Jan-Torge and {Hennawi}, Joseph F. and {Davies}, Frederick B. and {Bosman}, Sarah E.~I. and {Wang}, Feige and {Yang}, Jinyi and {Eilers}, Anna-Christina and {Fan}, Xiaohui and {Kakiichi}, Koki and {Pizzati}, Elia and et al.},
        title = "{A first look at quasar-galaxy clustering at z ≃ 7.3}",
      journal = {\aap},
         year = 2026,
        month = apr,
       volume = {708},
          eid = {A160},
        pages = {A160},
          doi = {10.1051/0004-6361/202557623},
archivePrefix = {arXiv},
       eprint = {2510.08455},
 primaryClass = {astro-ph.GA},
       adsurl = {https://scixplorer.org/abs/2026A&A...708A.160S}
}

@ARTICLE{Eisenstein2026,
       author = {{Eisenstein}, Daniel J. and {Willott}, Chris and {Alberts}, Stacey and {Arribas}, Santiago and {Bonaventura}, Nina and {Bunker}, Andrew J. and {Cameron}, Alex J. and {Carniani}, Stefano and {Charlot}, Stephane and {Curtis-Lake}, Emma and {D'Eugenio}, Francesco and {Ferruit}, Pierre and {Giardino}, Giovanna and {Hainline}, Kevin and {Hausen}, Ryan and {Jakobsen}, Peter and {Johnson}, Benjamin D. and {Maiolino}, Roberto and {Rauscher}, Bernard J. and {Rieke}, Marcia and {Rieke}, George and {Rix}, Hans-Walter and {Robertson}, Brant and {Stark}, Daniel P. and {Tacchella}, Sandro and {Williams}, Christina C. and {Willmer}, Christopher N.~A. and {Baker}, William M. and {Baum}, Stefi and {Bhatawdekar}, Rachana and {Boyett}, Kristan and {Chen}, Zuyi and {Chevallard}, Jacopo and {Circosta}, Chiara and {Curti}, Mirko and {Danhaive}, A. Lola and {DeCoursey}, Christa and {Endsley}, Ryan and {de Graaff}, Anna and {Dressler}, Alan and {Egami}, Eiichi and {Helton}, Jakob M. and {Hviding}, Raphael E. and {Ji}, Zhiyuan and {Jones}, Gareth C. and {Kumari}, Nimisha and {L{\"u}tzgendorf}, Nora and {Laseter}, Isaac and {Looser}, Tobias J. and {Lyu}, Jianwei and {Maseda}, Michael V. and {Nelson}, Erica and {Parlanti}, Eleonora and {Perna}, Michele and {Pusk{\'a}s}, D{\'a}vid and {Rawle}, Tim and {Rodr{\'\i}guez Del Pino}, Bruno and {Rujopakarn}, Wiphu and {Sandles}, Lester and {Saxena}, Aayush and {Scholtz}, Jan and {Sharpe}, Katherine and {Shivaei}, Irene and {Silcock}, Maddie S. and {Simmonds}, Charlotte and {Skarbinski}, Maya and {Smit}, Renske and {Stone}, Meredith and {Suess}, Katherine A. and {Sun}, Fengwu and {Tang}, Mengtao and {Topping}, Michael W. and {{\"U}bler}, Hannah and {Villanueva}, Natalia C. and {Wallace}, Imaan E.~B. and {Whitler}, Lily and {Witstok}, Joris and {Woodrum}, Charity},
        title = "{Overview of the JWST Advanced Deep Extragalactic Survey (JADES)}",
      journal = {\apjs},
         year = 2026,
        month = mar,
       volume = {283},
       number = {1},
          eid = {6},
        pages = {6},
          doi = {10.3847/1538-4365/ae3163},
archivePrefix = {arXiv},
       eprint = {2306.02465},
 primaryClass = {astro-ph.GA},
       adsurl = {https://ui.adsabs.harvard.edu/abs/2026ApJS..283....6E}
}

@dataset{Brammer2025,
  author       = {Brammer, Gabriel and
                  Valentino, Francesco},
  title        = {The DAWN JWST Archive: Compilation of Public
                   NIRSpec Spectra
                  },
  month        = may,
  year         = 2025,
  publisher    = {Zenodo},
  version      = {4.4},
  doi          = {10.5281/zenodo.15472354},
  url          = {https://doi.org/10.5281/zenodo.15472354},
}

@ARTICLE{Asada2026,
       author = {{Asada}, Yoshihisa and {Inayoshi}, Kohei and {Fei}, Qinyue and {Fujimoto}, Seiji and {Willott}, Chris},
        title = "{Origins of the UV continuum and Balmer emission lines in Little Red Dots: observational validation of dense gas envelope models enshrouding the AGN}",
      journal = {arXiv e-prints},
         year = 2026,
        month = jan,
          eid = {arXiv:2601.10573},
        pages = {arXiv:2601.10573},
          doi = {10.48550/arXiv.2601.10573},
archivePrefix = {arXiv},
       eprint = {2601.10573},
 primaryClass = {astro-ph.GA},
       adsurl = {https://ui.adsabs.harvard.edu/abs/2026arXiv260110573A},
      note = {Accepted for publication in ApJL}
}

@ARTICLE{Sarrouh2025,
       author = {{Sarrouh}, Ghassan T.~E. and {Asada}, Yoshihisa and {Martis}, Nicholas S. and {Willott}, Chris J. and {Iyer}, Kartheik G. and {Noirot}, Ga{\"e}l and {Muzzin}, Adam and {Sawicki}, Marcin and {Brammer}, Gabriel and {Desprez}, Guillaume and {Rihtar{\v{s}}i{\v{c}}}, Gregor and {Zabl}, Johannes and {Abraham}, Roberto and {Brada{\v{c}}}, Maru{\v{s}}a and {Doyon}, Ren{\'e} and {Antwi-Danso}, Jacqueline and {Berek}, Samantha and {Brown}, Westley and {Estrada-Carpenter}, Vince and {Favaro}, Jeremy and {Felicioni}, Giordano and {Forrest}, Ben and {Gaspar}, Gaia and {Gould}, Katriona M.~L. and {Gledhill}, Rachel and {Harshan}, Anishya and {Jahan}, Nusrath and {Jagga}, Naadiyah and {Jude{\v{z}}}, Jon and {Marchesini}, Danilo and {Markov}, Vladan and {Matharu}, Jasleen and {MacFarland}, Shannon and {Merchant}, Maya and {M{\'e}rida}, Rosa M. and {Mowla}, Lamiya and {Myers}, Katherine and {Omori}, Kiyoaki C. and {Pacifici}, Camilla and {Ravindranath}, Swara and {Robbins}, Luke and {Strait}, Victoria and {Sok}, Visal and {Tan}, Vivian Yun Yan and {Tripodi}, Roberta and {Wilson}, Gillian and {Withers}, Sunna},
        title = "{CANUCS/Technicolor Data Release 1: Imaging, Photometry, Slit Spectroscopy, and Stellar Population Parameters}",
      journal = {\apjs},
         year = 2026,
        month = jan,
       volume = {282},
       number = {1},
          eid = {3},
        pages = {3},
          doi = {10.3847/1538-4365/ae1611},
archivePrefix = {arXiv},
       eprint = {2506.21685},
 primaryClass = {astro-ph.GA},
       adsurl = {https://ui.adsabs.harvard.edu/abs/2026ApJS..282....3S}
}

@ARTICLE{Scholtz2025,
       author = {{Scholtz}, Jan and {Maiolino}, Roberto and {D'Eugenio}, Francesco and {Curtis-Lake}, Emma and {Carniani}, Stefano and {Charlot}, Stephane and {Curti}, Mirko and {Silcock}, Maddie S. and {Arribas}, Santiago and {Baker}, William and {Bhatawdekar}, Rachana and {Boyett}, Kristan and {Bunker}, Andrew J. and {Chevallard}, Jacopo and {Circosta}, Chiara and {Eisenstein}, Daniel J. and {Hainline}, Kevin and {Hausen}, Ryan and {Ji}, Xihan and {Ji}, Zhiyuan and {Johnson}, Benjamin D. and {Kumari}, Nimisha and {Looser}, Tobias J. and {Lyu}, Jianwei and {Maseda}, Michael V. and {Parlanti}, Eleonora and {Perna}, Michele and {Rieke}, Marcia and {Robertson}, Brant and {Del Pino}, Bruno Rodr{\'\i}guez and {Sun}, Fengwu and {Tacchella}, Sandro and {{\"U}bler}, Hannah and {Venturi}, Giacomo and {Williams}, Christina C. and {Willmer}, Christopher N.~A. and {Willott}, Chris and {Witstok}, Joris},
        title = "{JADES: A large population of obscured, narrow-line active galactic nuclei at high redshift}",
      journal = {\aap},
         year = 2025,
        month = may,
       volume = {697},
          eid = {A175},
        pages = {A175},
          doi = {10.1051/0004-6361/202348804},
archivePrefix = {arXiv},
       eprint = {2311.18731},
 primaryClass = {astro-ph.GA},
       adsurl = {https://ui.adsabs.harvard.edu/abs/2025A&A...697A.175S},
      note={Published in A\&A}
}

@ARTICLE{Akins2025,
       author = {{Akins}, Hollis B. and {Casey}, Caitlin M. and {Lambrides}, Erini and {Allen}, Natalie and {Andika}, Irham T. and {Brinch}, Malte and {Champagne}, Jaclyn B. and {Cooper}, Olivia and {Ding}, Xuheng and {Drakos}, Nicole E. and et al.},
        title = "{COSMOS-Web: The Overabundance and Physical Nature of ``Little Red Dots''{\textemdash}Implications for Early Galaxy and SMBH Assembly}",
      journal = {\apj},
         year = 2025,
        month = sep,
       volume = {991},
       number = {1},
          eid = {37},
        pages = {37},
          doi = {10.3847/1538-4357/ade984},
archivePrefix = {arXiv},
       eprint = {2406.10341},
 primaryClass = {astro-ph.GA},
       adsurl = {https://scixplorer.org/abs/2025ApJ...991...37A}
}

@ARTICLE{Andreani1999,
       author = {{Andreani}, Paola and {Franceschini}, Alberto and {Granato}, Gianluigi},
        title = "{Dust emission from quasars and quasar host galaxies}",
      journal = {\mnras},
         year = 1999,
        month = jun,
       volume = {306},
       number = {1},
        pages = {161-180},
          doi = {10.1046/j.1365-8711.1999.02518.x},
archivePrefix = {arXiv},
       eprint = {astro-ph/9902066},
 primaryClass = {astro-ph},
       adsurl = {https://scixplorer.org/abs/1999MNRAS.306..161A}
}

@ARTICLE{Nguyen2020,
       author = {{Nguyen}, Nathen H. and {Lira}, Paulina and {Trakhtenbrot}, Benny and {Netzer}, Hagai and {Cicone}, Claudia and {Maiolino}, Roberto and {Shemmer}, Ohad},
        title = "{ALMA Observations of Quasar Host Galaxies at z ≃ 4.8}",
      journal = {\apj},
         year = 2020,
        month = may,
       volume = {895},
       number = {1},
          eid = {74},
        pages = {74},
          doi = {10.3847/1538-4357/ab8bd3},
archivePrefix = {arXiv},
       eprint = {2003.00525},
 primaryClass = {astro-ph.GA},
       adsurl = {https://scixplorer.org/abs/2020ApJ...895...74N}
}

@ARTICLE{Schumacher2012,
       author = {{Schumacher}, Hana and {Mart{\'\i}nez-Sansigre}, Alejo and {Lacy}, Mark and {Rawlings}, Steve and {Schinnerer}, Eva},
        title = "{Gas and dust in a z= 2.8 obscured quasar}",
      journal = {\mnras},
         year = 2012,
        month = jul,
       volume = {423},
       number = {3},
        pages = {2132-2146},
          doi = {10.1111/j.1365-2966.2012.21024.x},
archivePrefix = {arXiv},
       eprint = {1204.5480},
 primaryClass = {astro-ph.CO},
       adsurl = {https://scixplorer.org/abs/2012MNRAS.423.2132S}
}

@ARTICLE{Banerji2017,
       author = {{Banerji}, M. and {Carilli}, C.~L. and {Jones}, G. and {Wagg}, J. and {McMahon}, R.~G. and {Hewett}, P.~C. and {Alaghband-Zadeh}, S. and {Feruglio}, C.},
        title = "{The discovery of gas-rich, dusty starbursts in luminous reddened quasars at z {\ensuremath{\sim}} 2.5 with ALMA}",
      journal = {\mnras},
         year = 2017,
        month = mar,
       volume = {465},
       number = {4},
        pages = {4390-4405},
          doi = {10.1093/mnras/stw3019},
archivePrefix = {arXiv},
       eprint = {1610.04907},
 primaryClass = {astro-ph.GA},
       adsurl = {https://scixplorer.org/abs/2017MNRAS.465.4390B}
}

@ARTICLE{Pacucci2026b,
       author = {{Pacucci}, Fabio and {Urry}, C. Megan},
        title = "{More Numerous and Bluer: Companions of the Brightest Little Red Dots Differ from Control Galaxies at > 3{\ensuremath{\sigma}}, Hinting at Synchronized Black Hole Seed Formation}",
      journal = {\apjl},
         year = 2026,
        month = oct,
       volume = {1010},
       number = {1},
          eid = {L2},
        pages = {L2},
          doi = {10.3847/2041-8213/aeaa52},
archivePrefix = {arXiv},
       eprint = {2608.23671},
 primaryClass = {astro-ph.GA},
       adsurl = {https://scixplorer.org/abs/2026ApJ..1010L...2P}
}

@ARTICLE{Perez-Gonzalez2023,
       author = {{P{\'e}rez-Gonz{\'a}lez}, Pablo G. and {Barro}, Guillermo and {Annunziatella}, Marianna and {Costantin}, Luca and {Garc{\'\i}a-Argum{\'a}nez}, {\'A}ngela and {McGrath}, Elizabeth J. and {M{\'e}rida}, Rosa M. and {Zavala}, Jorge A. and {Arrabal Haro}, Pablo and {Bagley}, Micaela B. and {Backhaus}, Bren E. and {Behroozi}, Peter and {Bell}, Eric F. and {Bisigello}, Laura and {Buat}, V{\'e}ronique and {Calabr{\`o}}, Antonello and {Casey}, Caitlin M. and {Cleri}, Nikko J. and {Coogan}, Rosemary T. and {Cooper}, M.~C. and {Cooray}, Asantha R. and {Dekel}, Avishai and {Dickinson}, Mark and {Elbaz}, David and {Ferguson}, Henry C. and {Finkelstein}, Steven L. and {Fontana}, Adriano and {Franco}, Maximilien and {Gardner}, Jonathan P. and {Giavalisco}, Mauro and {G{\'o}mez-Guijarro}, Carlos and {Grazian}, Andrea and {Grogin}, Norman A. and {Guo}, Yuchen and {Huertas-Company}, Marc and {Jogee}, Shardha and {Kartaltepe}, Jeyhan S. and {Kewley}, Lisa J. and {Kirkpatrick}, Allison and {Kocevski}, Dale D. and {Koekemoer}, Anton M. and {Long}, Arianna S. and {Lotz}, Jennifer M. and {Lucas}, Ray A. and {Papovich}, Casey and {Pirzkal}, Nor and {Ravindranath}, Swara and {Somerville}, Rachel S. and {Tacchella}, Sandro and {Trump}, Jonathan R. and {Wang}, Weichen and {Wilkins}, Stephen M. and {Wuyts}, Stijn and {Yang}, Guang and {Yung}, L.~Y. Aaron},
        title = "{CEERS Key Paper. IV. A Triality in the Nature of HST-dark Galaxies}",
      journal = {\apjl},
         year = 2023,
        month = mar,
       volume = {946},
       number = {1},
          eid = {L16},
        pages = {L16},
          doi = {10.3847/2041-8213/acb3a5},
archivePrefix = {arXiv},
       eprint = {2211.00045},
 primaryClass = {astro-ph.GA},
       adsurl = {https://ui.adsabs.harvard.edu/abs/2023ApJ...946L..16P}
}

@ARTICLE{Perger2024,
       author = {{Perger}, K. and {Fogasy}, J. and {Frey}, S. and {Gab{\'a}nyi}, K. {\'E}.},
        title = "{Deep silence: Radio properties of little red dots}",
      journal = {\aap},
         year = 2025,
        month = jan,
       volume = {693},
          eid = {L2},
        pages = {L2},
          doi = {10.1051/0004-6361/202452422},
archivePrefix = {arXiv},
       eprint = {2411.19518},
 primaryClass = {astro-ph.GA},
       adsurl = {https://ui.adsabs.harvard.edu/abs/2025A&A...693L...2P}
}

@ARTICLE{Sun2026,
       author = {{Sun}, Wendy Q. and {Naidu}, Rohan P. and {Matthee}, Jorryt and {de Graaff}, Anna and {Chisholm}, John and {Greene}, Jenny E. and {Oesch}, Pascal A. and {Torralba}, Alberto and {Hviding}, Raphael E. and {Brammer}, Gabriel and {Simcoe}, Robert A. and {Bose}, Sownak and {Bouwens}, Rychard and {Dayal}, Pratika and {Eilers}, Anna-Christina and {Fei}, Qinyue and {Furtak}, Lukas J. and {Gottumukkala}, Rashmi and {Goulding}, Andy and {Heintz}, Kasper E. and {Hirschmann}, Michaela and {Kokorev}, Vasily and {Leja}, Joel and {Liu}, Zhaoran and {Natarajan}, Priyamvada and {Santarelli}, Andrew D. and {Setton}, David J. and {Smith}, Aaron and {Tacchella}, Sandro and {Volonteri}, Marta and {Walter}, Fabian and {Weibel}, Andrea and {Williams}, Christina C.},
        title = "{Little Red Dot {\ensuremath{-}} Host Galaxy = Black Hole Star: A Gas-Enshrouded Heart at the Center of Every Little Red Dot}",
      journal = {The Open Journal of Astrophysics},
         year = 2026,
        month = may,
       volume = {9},
        pages = {62505},
          doi = {10.33232/001c.162505},
archivePrefix = {arXiv},
       eprint = {2601.20929},
 primaryClass = {astro-ph.GA},
       adsurl = {https://ui.adsabs.harvard.edu/abs/2026OJAp....962505S}
}

\appendix
\onecolumn

\section{JWST photometric surveys}
\label{app0}

\begin{table*}[htp!]
\caption{JWST surveys and observing programs used for the compactness assessment in Sect.~\ref{sec:spec_sel}.}
\label{tab:surveys}
\centering
\begin{tabular}{lllll}
\hline\hline
Survey & JWST programme & PI(s) & Publication \\
\hline
CANUCS$^1$& GTO-1208 & Willott, & \cite{Willott2022}, \\
& GO-3362 & Muzzin & \citetco{Sarrouh2025} \\ \hline

PRIMER$^2$& GO-1837 & Dunlop & \citet{Dunlop2021}\\ \hline
MINERVA UDS$^3$& GO-7814&Muzzin,  Marchesini, Suess&\cite{Muzzin2025}\\ \hline
UNCOVER$^4$ & GO-2561 & Labb\'e, Bezanson, & \citet{Bezanson2024} \\ 
&GO-4111&Suess&\citet{Suess2024}\\\hline
NEXUS$^5$ & GO-5105 & Shen & \citet{Shen2024} \\ \hline
PANORAMIC$^6$ & GO-2514 & Williams & \citet{Williams2025} \\ \hline
JADES$^7$ & GTO-1180, 1181&Eisenstein, Lützgendorf,& \citet{Eisenstein2026} \\
 &1210, 1286;&Oesch, Williams,&\\
 &GO-1895, 1963 &Maseda, Tacchella& \\ \hline
CEERS$^8$ & ERS-1345 & Finkelstein & \citet{Finkelstein2025} \\ \hline
SAPPHIRES$^9$ & GO-4750; GO-6434 & Nakajima, Egami, Fan,& \citet{Sun2025} \\
&&Sun, Wang& \\ \hline
POPPIES$^{10}$ & GO-5398 & Kartaltepe, Rafelski & \citet{Kartaltepe2024} \\ \hline
NGDEEP$^{11}$ & GO-2079 & Finkelstein, Papovich & \citet{Bagley2024} \\

\hline
VENUS$^{12}$&GO-6882&Fujimoto, Coe&\cite{Fujimoto2025}\\ \hline
&GO-2282&Coe&\cite{Welch2023}\\ \hline
&GO-1433&Coe&\cite{Hsiao2023}\\ \hline
&GO-2073&Hennawi& \cite{Schindler2026}\\
\hline
GLASS-JWST$^{13}$&ERS-1324&Treu&\cite{Treu2022}\\ \hline
 &GO-2028&Wang&\cite{Wang2024b}\\
 \hline
PEARLS$^{14}$&GTO-1176, 2738&Windhorst&\cite{Windhorst2023}\\ \hline
\end{tabular}
\tablefoot{$^1$ The Canadian NIRISS Unbiased Cluster Survey. $^2$ The Public Release Imaging for Extragalactic Research. $^3$ Medium-band Imaging with NIRCam to Explore ReVolutionary Astrophysics. $^4$ The Ultradeep NIRSpec and NIRCam Observations before the Epoch of Reionization. $^5$ The North Ecliptic Pole Extragalactic Unified Survey. $^6$ The Parallel wide-Area Nircam Observations to Reveal And Measure the Invisible Cosmos. $^7$ The JWST Advanced Deep Extragalactic Survey. $^8$ The Cosmic Evolution Early Release Science Survey. $^9$ Slitless Areal Pure-Parallel HIgh-Redshift Emission Survey. $^{10}$ The Public Observation Pure Parallel Infrared Emission-Line Survey. $^{11}$ The Next Generation Deep Extragalactic Exploratory Public Survey. $^{12}$ Vast Exploration for Nascent, Unexplored Sources. $^{13}$ Grism Lens-Amplified Survey from Space. $^{14}$ Prime Extragalactic Areas for Reionization and Lensing Science.}
\end{table*}

\section{\texttt{Bagpipes} priors}
\label{app1}

Table~\ref{tab:priors1} shows the priors used for \texttt{Bagpipes} for the screening described in Sect.~\ref{sec:spec_sel}. In Sect.~\ref{sec:test}, we used these same priors, adding a condition for the AGN component and the redshift:
AGN[\texttt{sigma}] = [30, 4000] and \texttt{redshift} = [$z\,-\,0.5, \,z\,+\,0.5$]. These additional conditions account for the greater flexibility required when fitting photometric rather than spectroscopic data. The $z$ used in Sect.~\ref{sec:spec_bp} is the spectroscopic redshift, whereas in Sect.~\ref{sec:phot_bp} we used the photo-$z$s.

\begin{table*}[htp]
\setlength{\tabcolsep}{1.6pt}  
\tiny
    \centering
    \caption{Priors used in Sect.~\ref{sec:spec_sel} and \ref{sec:test} for the screening of tLRD candidates.}
    \begin{tabular}{c|c|c|c|c}
    \hline
         SFH&Nebular&Dust&AGN&BB\\ \hline\hline
         If $1\leq z<2:$&\texttt{log U} = [$-4, 0$]& $A_V$ = [0, 5]&\texttt{alphalam} = [$-2.5, \,3$]&\texttt{T} = [1000, 10,000]\\
         \texttt{bin$\_$edges} = [0, 10, 100, 250, 500, 800, 1100, 1700, 2500, 3500, 4500]&&&\texttt{betalam} = [-1.5, 2.3]&\texttt{log A} = [$-25, -16$]\\
         If $2\leq z<3$&&&\texttt{hanorm} = $[0, \,10^{-15}]$&\\
         \texttt{bin$\_$edges} = [0, 10, 100, 250, 500, 800, 1100, 1700, 2100]&&&\texttt{f5100A} = [0, 2.5$\times10^{-15}$]&\\   
         If $3\leq z<4$:&&&&\\
         \texttt{bin$\_$edges} = [0, 10, 100, 250, 500, 800, 1100, 1300, 1450]&&&&\\
         If $4\leq z<5$:&&&&\\
         \texttt{bin$\_$edges} = [0, 10, 100, 250, 500, 800, 1000, 1150]&&&&\\
         If $5\leq z<6$:&&&&\\
         \texttt{bin$\_$edges} = [0, 10, 100, 250, 500, 650, 800, 900]&&&&\\
         If $6\leq z<7$:&&&&\\
         \texttt{bin$\_$edges} = [0, 10, 100, 250, 400, 550, 650, 750]&&&&\\
         
         If $7\leq z<8$:&&&&\\
         \texttt{bin$\_$edges} = [0, 10, 100, 200, 300, 400, 500, 600]&&&&\\
         If $z\geq8$:&&&&\\
         \texttt{bin$\_$edges} = [0, 10, 80, 150, 220, 290, 360, 450]&&&&\\
         \texttt{massformed} = [6, 13]&&&&\\
         \texttt{metallicity} = [0.001, 2.5]&&&& \\\hline
          
    \end{tabular}
    \label{tab:priors1}
    \tablefoot{The SFH was set to the \texttt{continuity} mode, and the bins are expressed in Myr. dSFR$_i$, which represents the change in log SFR between two consecutive SFH bins, was set to $[-10, 10]$ following a Student-t distribution. The priors for the SFH are set depending on the spectroscopic redshift of the galaxy. The \texttt{massformed} parameter is logarithmic and in $M_\odot$ units; the metallicity is logarithmic and in $Z_\odot$ units; $A_V$ is in magnitudes; \texttt{hanorm} has units of erg/s/cm$^2$ and \texttt{f5100A} is in erg/s/cm$^2/\AA$. The normalization factor of the BB, A, is expressed in erg/s/cm$^2/\AA,$ and the temperature is in K.}
\end{table*}

\section{Discarded candidates}
\label{app1b}

\begin{figure}[htp]
    \centering
    \includegraphics[width=0.4\linewidth]{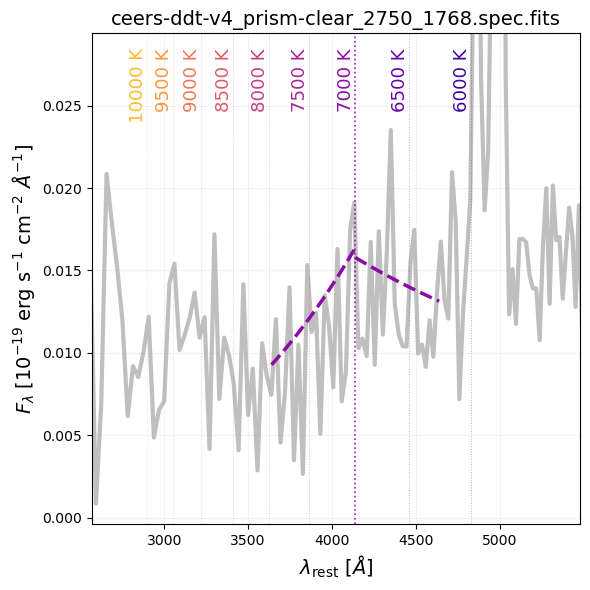}
    \caption{Spectrum of LRD with DJA ID 1768. Vertical lines show the peak temperatures of BB spectra ranging 6,000 to 10,000~K. This object passed our screening due to the changes in the slopes in the vicinity of a putative BB component peaking at 7,000~K.}
    \label{fig:lrd}
\end{figure}

As discussed in Sect.~\ref{sec:spec_sel}, populations such as BBGs, LRDs, star-forming galaxies exhibiting prominent blends of nebular emission lines in the vicinity of the Balmer break, and evolved quiescent galaxies can mimic the targeted slope change at these redshifts. 
Some LRDs can pass our selection in cases where the optical slope shows local variations compatible with a declining slope, as is the case of CEERS DJA ID 1768, displayed in Fig.~\ref{fig:lrd}.

\begin{figure}[htp]
    \centering
    \includegraphics[width=0.48\linewidth]{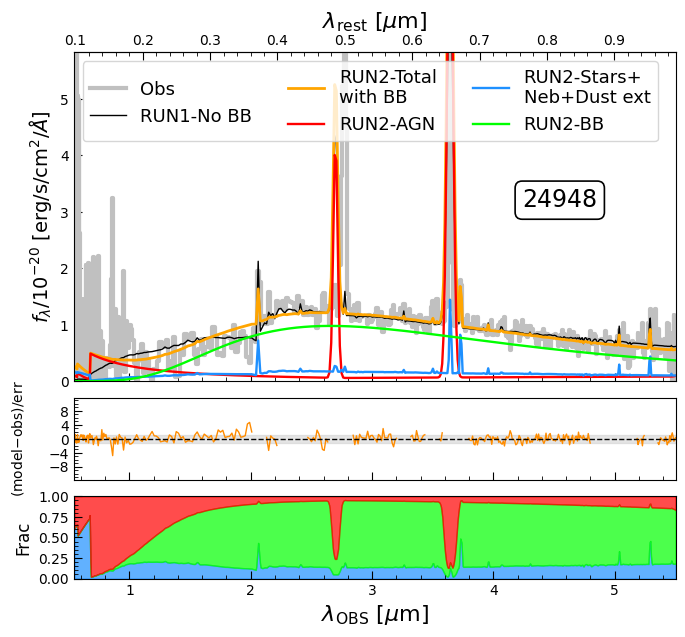}
    \includegraphics[width=0.48\linewidth]{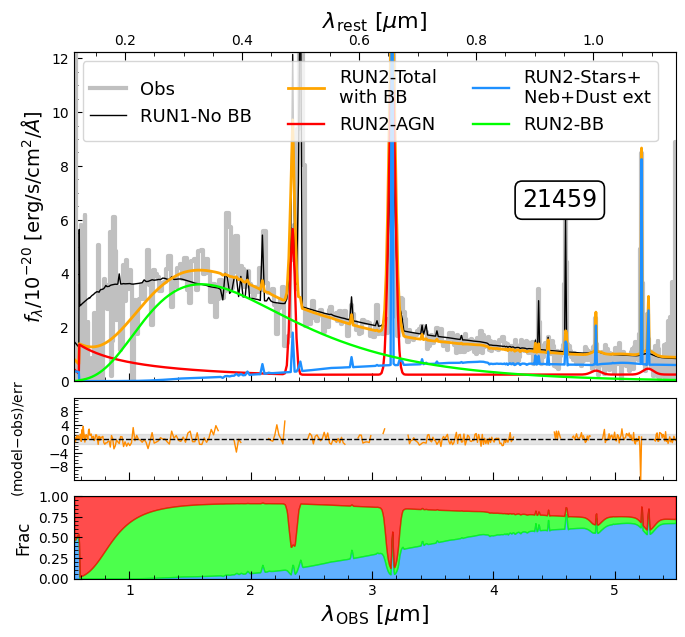}
    \caption{Examples of galaxies that were discarded through spectral fitting. For each galaxy, the top panel shows the observed PRISM spectrum (gray), the Bagpipes best-fitting model from the first run (i.e., stars + nebular emission + dust + AGN; black), and the best-fitting model from the second run (i.e., incorporating the BB component; orange). The best-fitting model from the second run is decomposed into its stellar (blue), AGN (red), and BB (green) components. The middle panels display the residuals of the second-run fits relative to the observed continuum, with the $\pm1\sigma$ region shaded in gray. The bottom panels show the fractional contribution of each component to the total best-fitting model from the second run, using the same color coding as in the top panel. The flux excess in the UV that we observe for the candidates in Fig.~\ref{fig:spectra} is not detected in any of these cases.}
    \label{fig:discarded}
\end{figure}

In order to discard the remaining contaminants, we performed an additional screening based on spectral fitting using \texttt{Bagpipes}.
Figure~\ref{fig:discarded} shows two galaxies that were not selected on the basis of this fitting. The first one, galaxy 24948 is included in the Red Unknowns: Bright Infrared Extragalactic Survey (RUBIES; GO-4233; PIs: de Graaff \& Brammer; \citealt{deGraaf2025Rubies}). It is located at $z=4.55$, and was selected due to its continuum shape around the peak of a putative BB of $\sim7,000$~K. Spectral fitting provides $\chi^2_\nu\sim1$ for both runs (i.e., including and excluding the BB component from the fit). \texttt{Bagpipes} assigns a $\sim5,700$~K BB to this object in the second run. The second object, galaxy 21459 is from NEXUS. Its spectroscopic redshift is $z=3.82$. It was selected due to its shape close to the peak of a putative BB component of 9,000~K. Again, both solutions yield similar $\chi^2$ statistics ($\chi^2_\nu=1.7-1.9$). The temperature assigned by \texttt{Bagpipes} was also $\sim9,000$~K in this case. While these galaxies are compatible with a solution including a BB component, neither of these objects exhibits the UV excess that we observe in Fig.~\ref{fig:spectra}, which cannot be accounted for by stellar+nebular+AGN templates.

\begin{figure}
    \centering
    \includegraphics[width=0.48\linewidth]{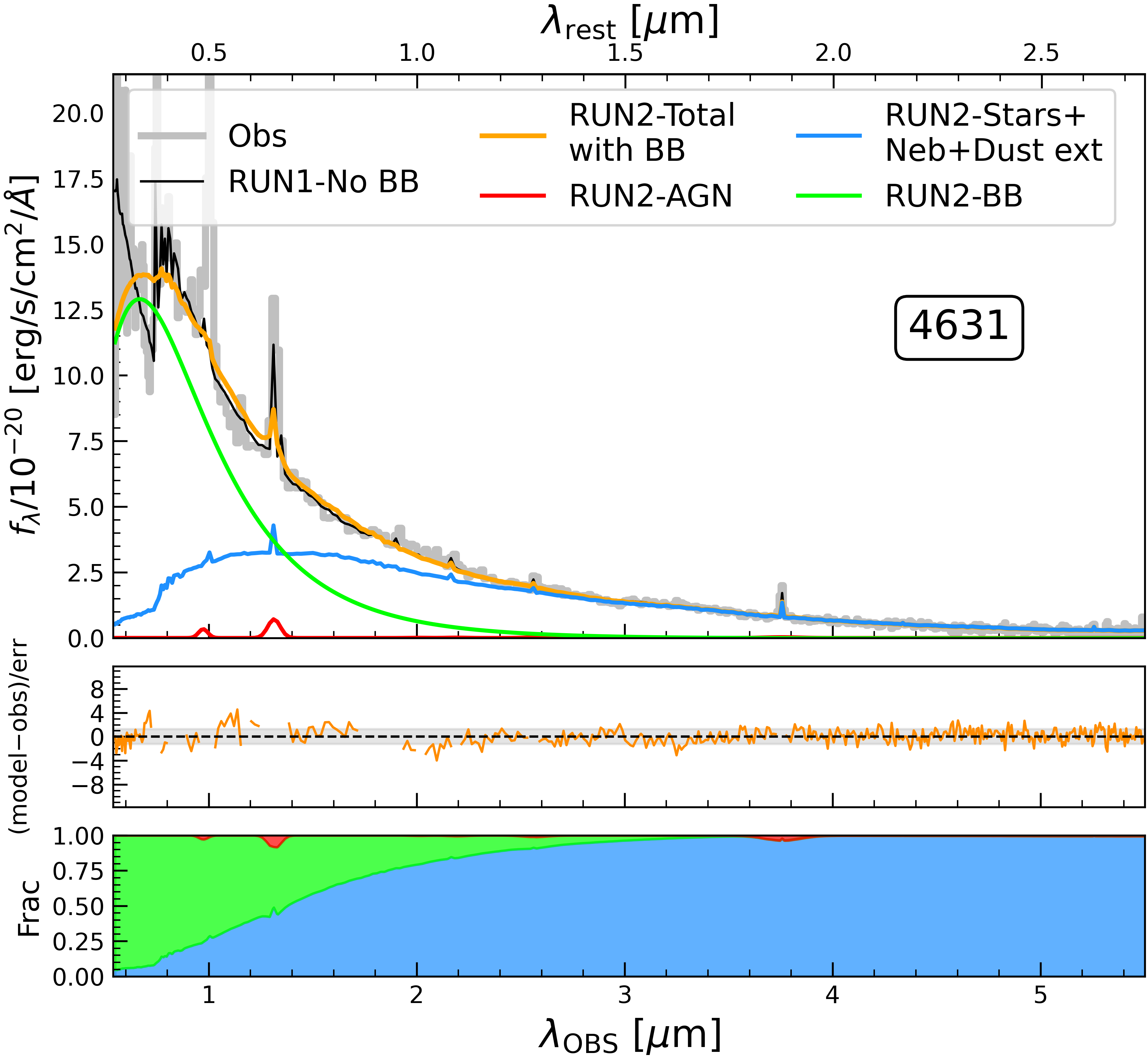}
    \includegraphics[width=0.48\linewidth]{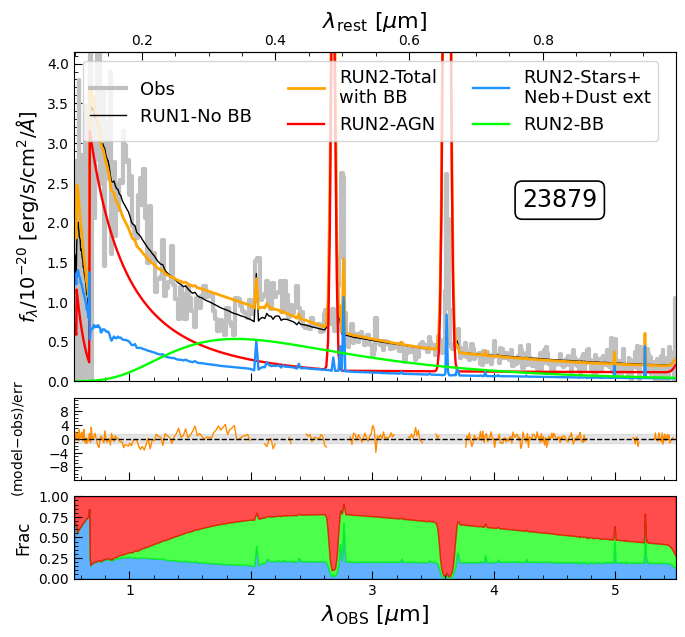}
    \caption{Examples of tLRD candidates identified as a BBG and a star-forming galaxy, respectively. See Fig.~\ref{fig:discarded} for a description of the markers and color codes used here.}
    \label{fig:discarded2}
\end{figure}

Other candidates are more clearly non-tLRD-like objects. Figure~\ref{fig:discarded2} shows an example of a BBG and a galaxy showing a blend of nebular emission lines in the vicinity of the Balmer break. Galaxy 4631 ($z=1.00$) is included in the CANDELS-Area Prism Epoch of Reionization Survey (CAPERS; GO-6368; PI: Dickinson) and was selected on the basis of a 7,500~K BB. Object 23879 ($z=4.50$) belongs to UNCOVER and was selected on the basis of a 7,500~K BB as well. For this last galaxy, both runs fail at fitting this blend of nebular lines, as part of the wavelength range in that part of the spectrum was masked to remove the contribution from emission lines.

\section{Local environment}
\label{app2}

\begin{figure*}[htp]
    \centering
    \includegraphics[width=0.33\linewidth]{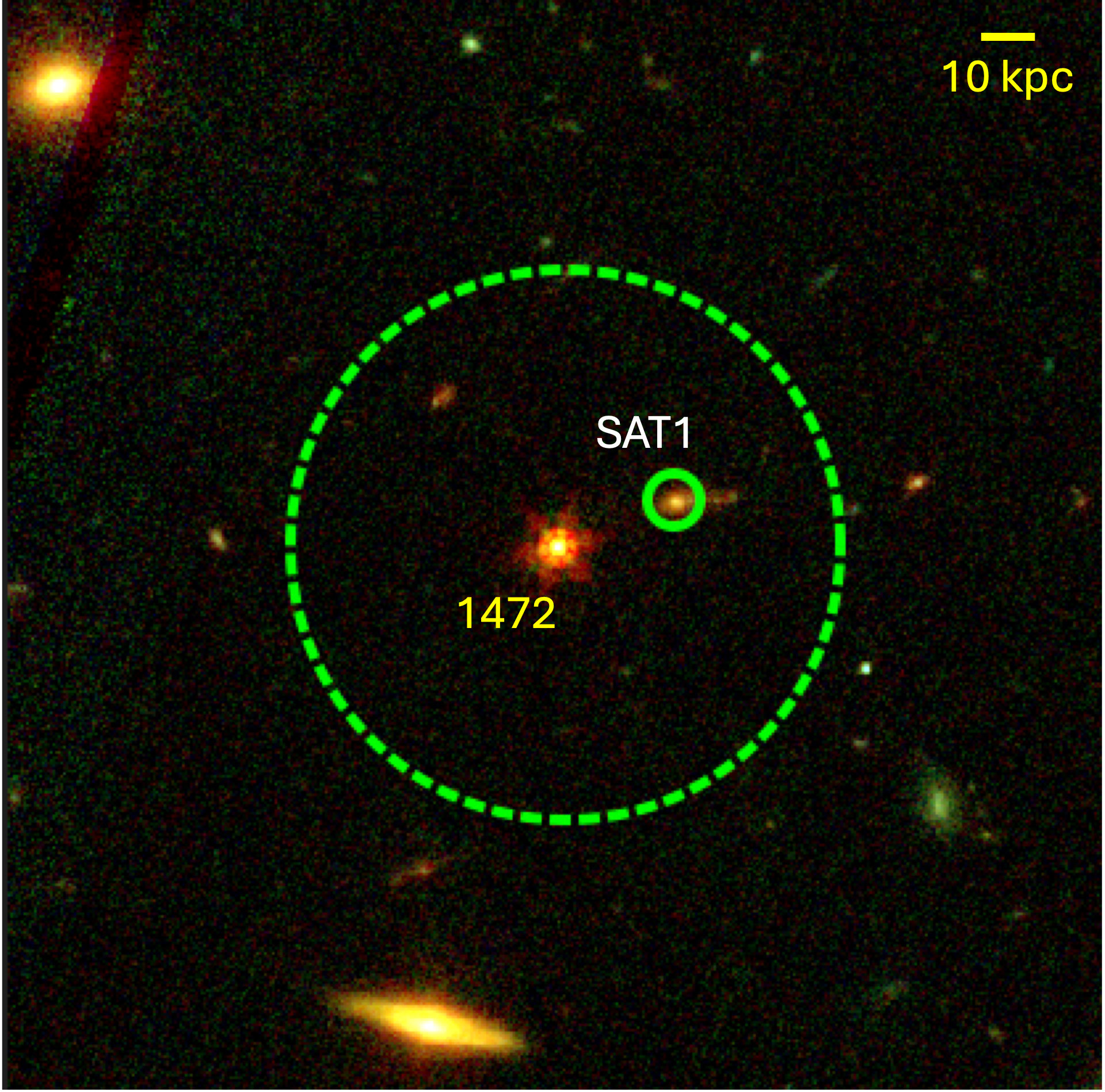}
    \includegraphics[width=0.33\linewidth]{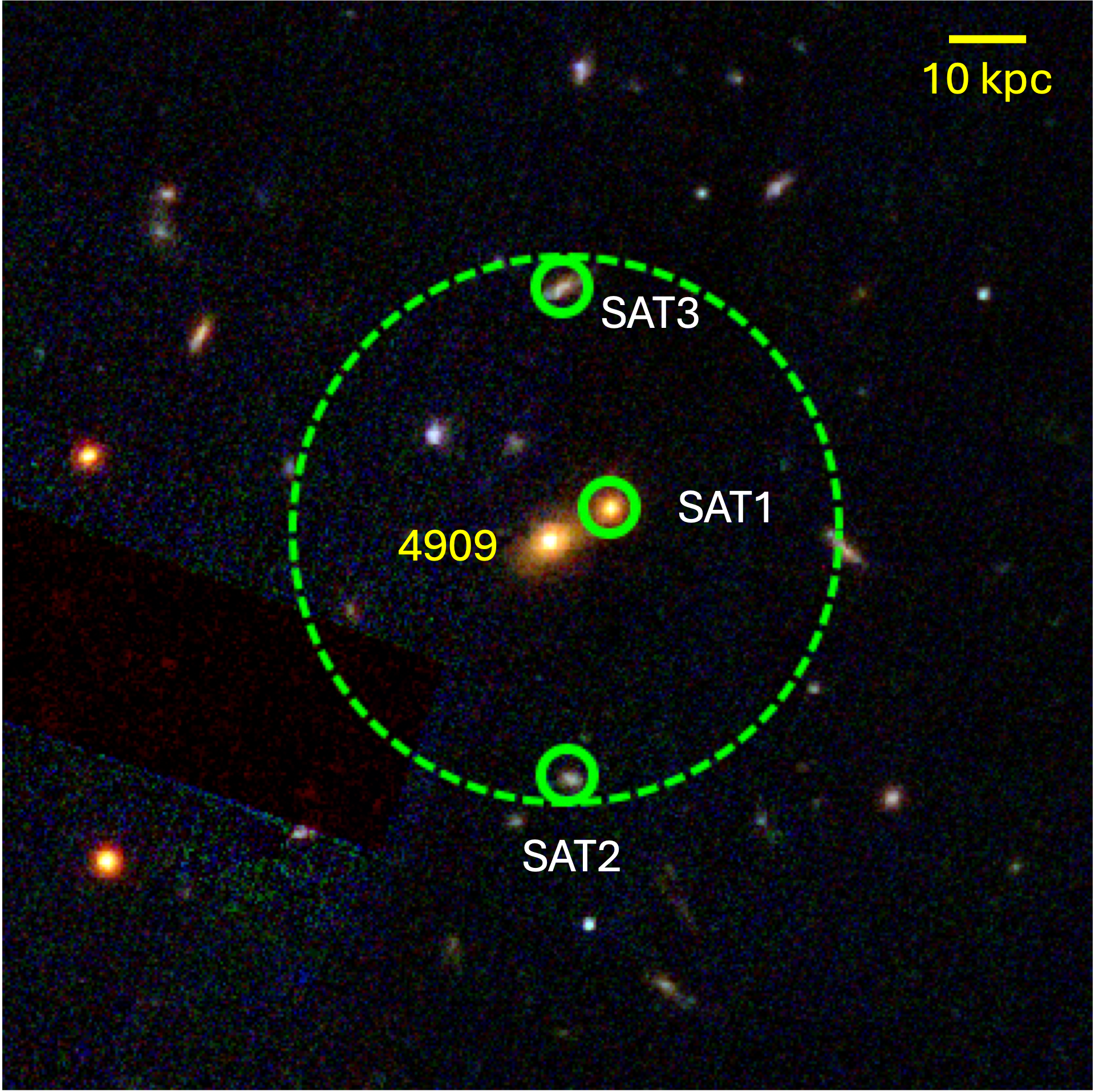}
    \includegraphics[width=0.33\linewidth]{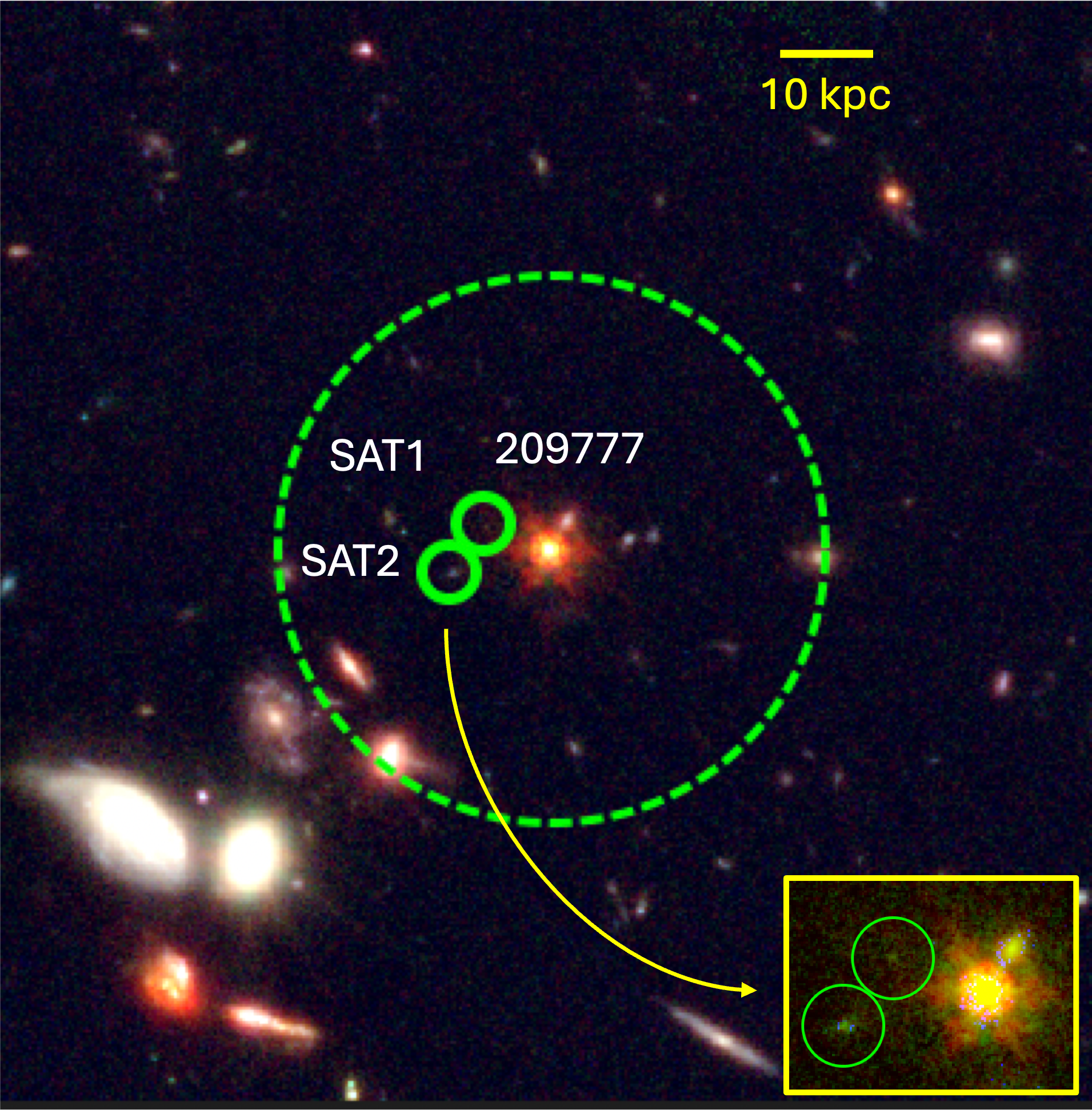}
    \caption{$10\times10$~arcsec$^2$ cutouts centered around tLRD candidates 1472 (left), 4909 (middle), and 209777 (right), based on $F115W$, $F200W$, and $F444W$ NIRCam imaging. The dashed aperture highlights the 5\arcsec\, search radius. Companion candidates are encircled in 0.5\arcsec\, apertures in green. The inset in the rightmost panel shows a $3.6\times2.6$ arcsec$^2$ zoomed-in view of the system in a more saturated scale. More information regarding these companions can be consulted in Sect.~\ref{sec:environment} and in Table~\ref{tab:coordinates}.}
    \label{fig:environment}
\end{figure*}

Figure~\ref{fig:environment} shows the companions described in Sect.~\ref{sec:environment} for our three tLRD candidates selected through spectroscopy. Table~\ref{tab:coordinates} shows the coordinates and photo-$z$s of these companions.

\begin{table}[htp]
    \centering
    \caption{Coordinates of the spectroscopically selected tLRD and their potential companions.}
    \begin{tabular}{c|c|c|c}
         ID&$z$&RA&DEC\\ \hline
         1472&4.55&2:17:20.956&$-$5:08:37.225\\
         SAT1&$4.57-4.85$&2:17:20.813&$-$5:08:36.385 \\ \hline
         4909&2.21&2:17:29.669&$-$5:11:06.012\\
         SAT1&$2.09-2.29$&2:17:29.598&$-$5:11:05.461 \\
         SAT2&$1.85-2.24$&2:17:29.650&$-$5:11:10.405 \\
         SAT3&$2.31-2.44$&2:17:29.655&$-$5:11:01.336\\\hline
         209777&3.71&3:32:38.033&$-$27:46:26.566\\
         SAT1&3.62&3:32:38.167&$-$27:46:27.040 \\
         SAT2&3.70&3:32:38.121&$-$27:46:26.191\\
         \hline
    \end{tabular}
    \tablefoot{Coordinates for the tLRDs were extracted from DJA. Redshifts have been truncated to two decimal places. The ranges highlight the variation in $z$ depending on the aperture and configuration used in \texttt{EAzY}.}
    \label{tab:coordinates}
\end{table}

\section{Photometric tLRD candidates}

Table~\ref{tab:phot} shows a list of the photometric candidates selected in Sect.~\ref{sec:phot_sel}. It includes information on the best- and second-best-fitting models from Sect.~\ref{sec:test}. As specified in that section, the presence of a BB component in the fit does not necessarily imply a tLRD nature for the objects, as this contribution is sometimes negligible, non-physical, or provides degenerate results compared to a fit without a BB component. As a result, spectroscopic follow-up becomes key. Table~\ref{tab:phot_dja} shows the DJA counterparts found for 15 of these candidates, presented in Sect.~\ref{sec:dja}.

\begin{figure}
    \centering
    \includegraphics[width=0.9\linewidth]{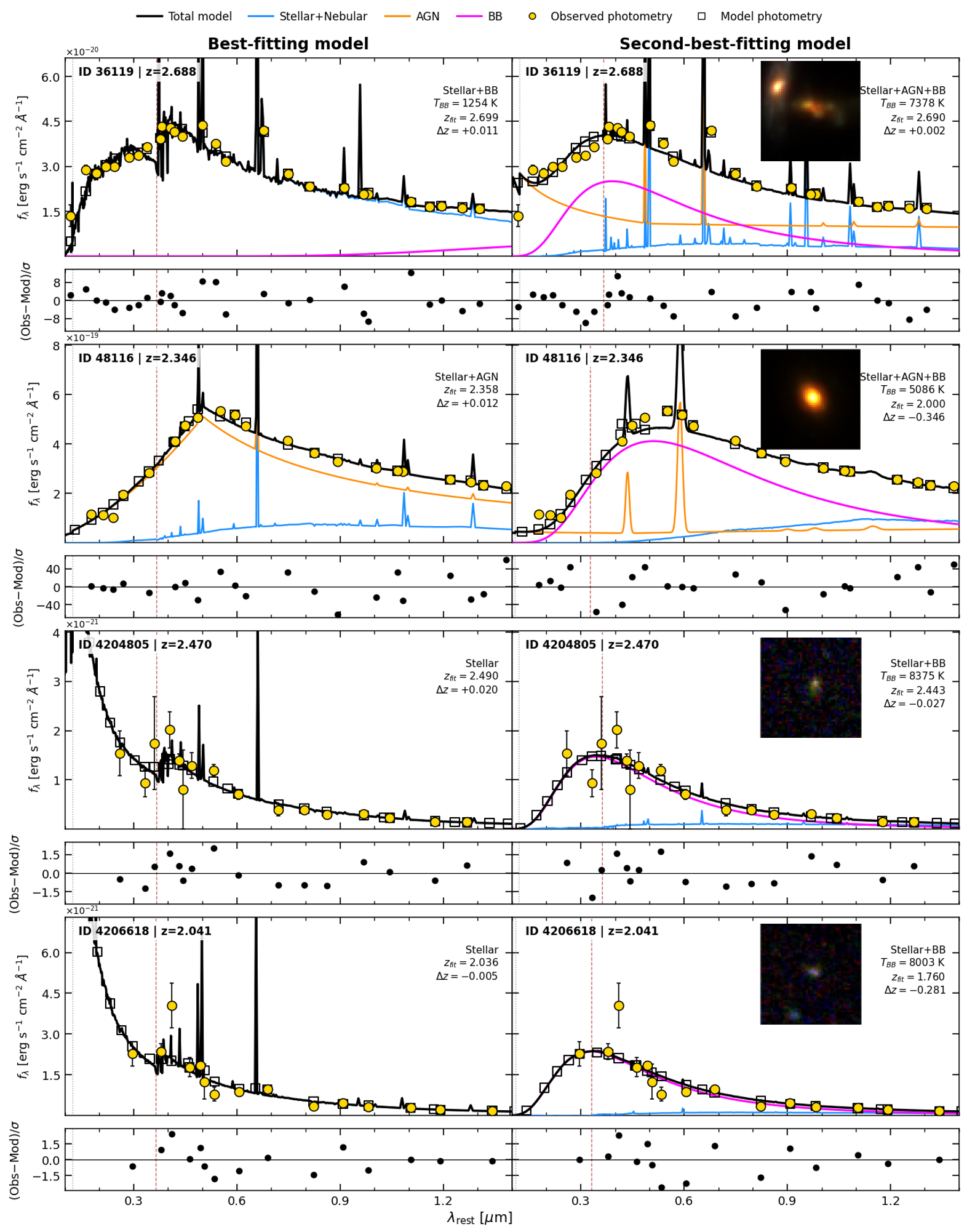}
    \caption{SED fitting of photometrically selected tLRDs candidates based on the $\beta'_{\rm blue} - \beta'_{\rm red}$ diagram. The first and second columns show the best- and second-best-fitting models for each galaxy, respectively. The total model is shown in black, decomposed into the stellar + nebular (blue), AGN (orange), and BB (magenta) components, if applicable. The observed photometry is displayed as yellow points, while the photometry from the model is represented as black squares. The lower panels show the residuals associated with each model. The dashed vertical lines highlight the Balmer break at the redshift fitted by Bagpipes, whose difference with respect to the photo-$z$ from the original catalogs is displayed in the legend ($\Delta z$). The right panels include a $2 \times 2$ arcsec$^2$ cutout of the galaxies based on the $F115W$, $F200W$, and $F444W$ NIRCam bands.}
    \label{fig:candidates_phot_bp1}
\end{figure}

\begin{figure}
    \centering
    \includegraphics[width=0.8\linewidth]{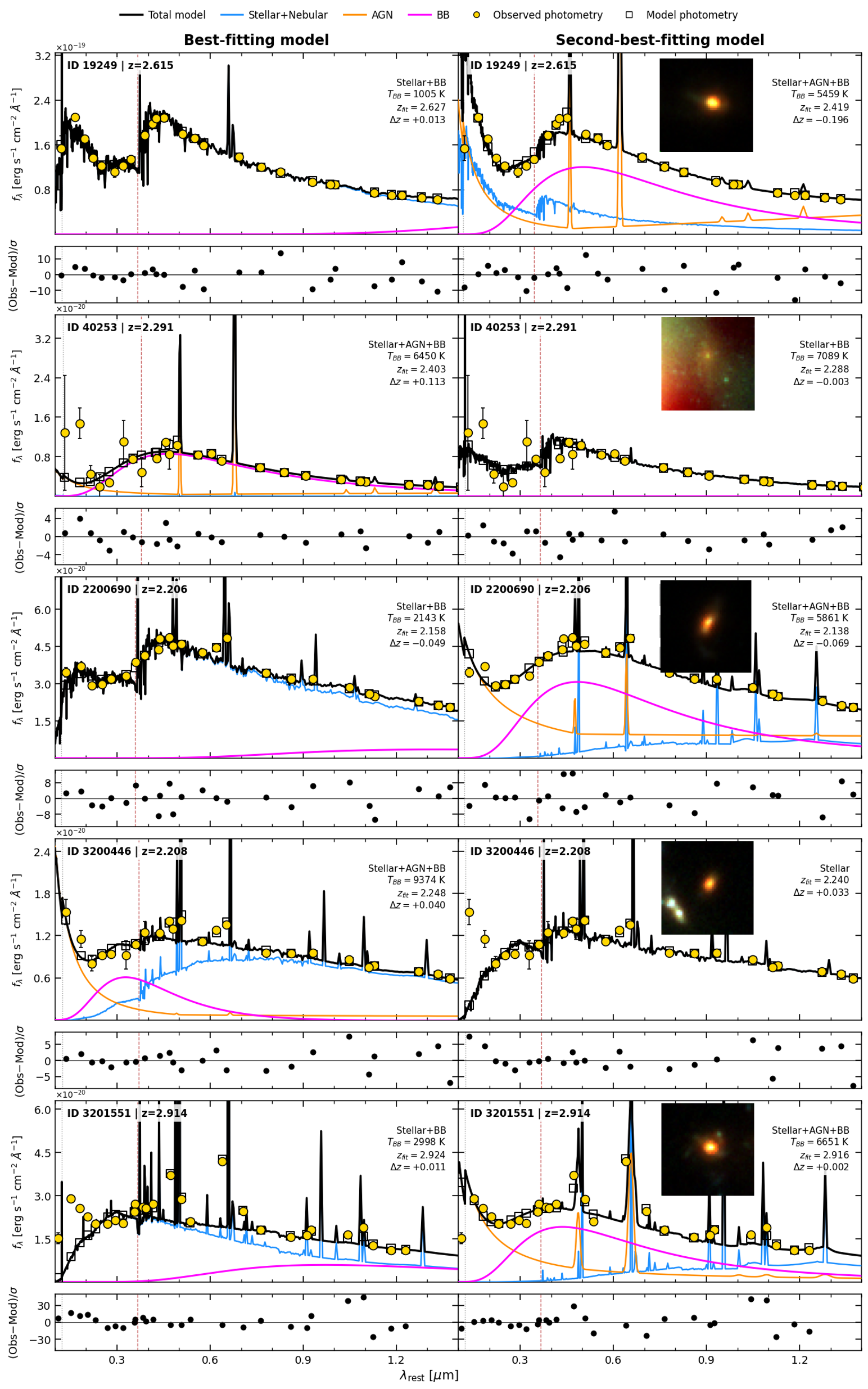}
    \caption{SED fitting of photometrically selected tLRDs candidates based on the $\beta'_{\rm blue} - \beta'_{\rm red}$ diagram. See Fig.~\ref{fig:candidates_phot_bp1} for a description of the markers and color codes used here.}
    \label{fig:candidates_phot_bp2}
\end{figure}

Figures~\ref{fig:candidates_phot_bp1} and \ref{fig:candidates_phot_bp2} show candidates for which the best-fitting model requires only stars or stars + AGN components, but whose second-best-fitting model includes a non-negligible BB component. They also show cases where the best-fitting model includes a BB but the quality of the photometry is worse than in the galaxies displayed in Fig.~\ref{fig:candidates_phot_bp}.

\begingroup
\footnotesize
\setlength{\tabcolsep}{2.5pt}
\renewcommand{\arraystretch}{1.05}
\begin{longtable}{rccc|@{\hspace{0.8em}}rccc|@{\hspace{0.8em}}rccc}
\caption{Best- and second-best-fitting models for the 242 photometrically selected tLRD candidates with valid SED fits. Models are ranked according to their BIC values.}\label{tab:phot}\\
\toprule
\textbf{ID} & \textbf{Survey} & \textbf{Best} & \textbf{2nd} & \textbf{ID} & \textbf{Survey} & \textbf{Best} & \textbf{2nd} & \textbf{ID} & \textbf{Survey} & \textbf{Best} & \textbf{2nd} \\ \hline
\midrule
\endfirsthead
\multicolumn{12}{c}{\tablename\ \thetable{} -- continued}\\
\toprule
\textbf{ID} & \textbf{Survey} & \textbf{Best} & \textbf{2nd} & \textbf{ID} & \textbf{Survey} & \textbf{Best} & \textbf{2nd} & \textbf{ID} & \textbf{Survey} & \textbf{Best} & \textbf{2nd} \\ \hline
\midrule
\endhead
\midrule
\multicolumn{12}{r}{Continued on next page}\\
\endfoot
\bottomrule
\endlastfoot
2100745 & CANUCS & S+BB & S & 3213725 & CANUCS & S & S+BB & 25197 & UNCOVER & S+BB & S \\
2200180 & CANUCS & S+BB & S & 3214724 & CANUCS & S & S+BB & 25321 & UNCOVER & S+BB & S \\
2200251 & CANUCS & S+BB & S+A+BB & 3215485 & CANUCS & S & S+BB & 25714 & UNCOVER & S & S+BB \\
2200690 & CANUCS & S+BB & S+A+BB & 3215897 & CANUCS & S & S+BB & 27430 & UNCOVER & S+A+BB & S+BB \\
2200693 & CANUCS & S+A & S+A+BB & 3216000 & CANUCS & S & S+BB & 29599 & UNCOVER & S+A & S+BB \\
2201209 & CANUCS & S+A & S+BB & 3216307 & CANUCS & S & S+BB & 30001 & UNCOVER & S+A+BB & S+BB \\
2204916 & CANUCS & S & S+BB & 3220974 & CANUCS & S & S+BB & 30004 & UNCOVER & S & S+A \\
2205915 & CANUCS & S & S+BB & 3221512 & CANUCS & S & S+A & 30316 & UNCOVER & S & S+BB \\
2208454 & CANUCS & S & S+BB & 1200621 & CANUCS & S & -- & 30415 & UNCOVER & S & S+BB \\
2214909 & CANUCS & S & S+BB & 1200767 & CANUCS & S & -- & 30895 & UNCOVER & S & S+BB \\
2216695 & CANUCS & S & S+BB & 1200822 & CANUCS & S & -- & 32180 & UNCOVER & S+A+BB & S \\
2220257 & CANUCS & S & S+BB & 1200865 & CANUCS & S & -- & 32405 & UNCOVER & S & S+BB \\
2220733 & CANUCS & S & S+BB & 1200870 & CANUCS & S & -- & 32926 & UNCOVER & S+A+BB & S \\
2228843 & CANUCS & S & S+BB & 1201593 & CANUCS & S & -- & 33012 & UNCOVER & S & S+BB \\
2229047 & CANUCS & S & S+BB & 1201700 & CANUCS & S & -- & 33095 & UNCOVER & S & S+BB \\
2229750 & CANUCS & S & S+BB & 1202480 & CANUCS & S & -- & 33117 & UNCOVER & S & S+BB \\
1006179 & JADES & S & S+BB & 1202771 & CANUCS & S & -- & 33158 & UNCOVER & S & S+BB \\
1006686 & JADES & S+BB & S & 1204713 & CANUCS & S & -- & 33325 & UNCOVER & S & S+BB \\
1007214 & JADES & S+BB & S & 1206158 & CANUCS & S & -- & 33575 & UNCOVER & S+BB & S+A \\
1008362 & JADES & S+BB & S & 1206684 & CANUCS & S & -- & 33646 & UNCOVER & S+A+BB & S+BB \\
1008727 & JADES & S+BB & S & 1206937 & CANUCS & S & -- & 33712 & UNCOVER & S & S+BB \\
1008878 & JADES & S+BB & S+A & 1209179 & CANUCS & S & -- & 34641 & UNCOVER & S & S+BB \\
1009835 & JADES & S & S+BB & 1209561 & CANUCS & S & -- & 35532 & UNCOVER & S & S+BB \\
1012861 & JADES & S & S+BB & 1209727 & CANUCS & S & -- & 35654 & UNCOVER & S & S+BB \\
1013015 & JADES & S & S+BB & 1209984 & CANUCS & S & -- & 36119 & UNCOVER & S+BB & S+A+BB \\
1013071 & JADES & S & S+BB & 1212710 & CANUCS & S & -- & 36511 & UNCOVER & S & S+BB \\
1013077 & JADES & S & S+BB & 5200800 & CANUCS & S+BB & S+A & 36726 & UNCOVER & S+A & S \\
1013089 & JADES & S & S+BB & 5206401 & CANUCS & S & S+BB & 37156 & UNCOVER & S+BB & S+A \\
1014414 & JADES & S+A & S+BB & 5207005 & CANUCS & S & S+BB & 37157 & UNCOVER & S+BB & S+A \\
1019715 & JADES & S+BB & S & 5209402 & CANUCS & S+A+BB & S & 37284 & UNCOVER & S & S+BB \\
1020666 & JADES & S & S+BB & 5211862 & CANUCS & S+BB & S+A & 38033 & UNCOVER & S+BB & S+A \\
1021473 & JADES & S & S+BB & 5212151 & CANUCS & S & S+BB & 38527 & UNCOVER & S & S+BB \\
1024586 & JADES & S+BB & S & 5213948 & CANUCS & S & S+BB & 38620 & UNCOVER & S & S+BB \\
1025335 & JADES & S & S+BB & 5214288 & CANUCS & S & S+BB & 38990 & UNCOVER & S & S+A \\
1027174 & JADES & S & S+BB & 4200063 & CANUCS & S & -- & 39131 & UNCOVER & S+BB & S \\
1029372 & JADES & S+A & S & 4200098 & CANUCS & S & -- & 40240 & UNCOVER & S+BB & S \\
1031066 & JADES & S & S+BB & 4200107 & CANUCS & S & -- & 40253 & UNCOVER & S+A+BB & S+BB \\
1031992 & JADES & S+BB & S & 4200108 & CANUCS & S & -- & 40925 & UNCOVER & S & S+BB \\
1032777 & JADES & S+A & S & 4200178 & CANUCS & S & S+BB & 41384 & UNCOVER & S & S+BB \\
1032918 & JADES & S+A & S+BB & 4200259 & CANUCS & S & S+BB & 41751 & UNCOVER & S & S+BB \\
1035423 & JADES & S+BB & S+A & 4200315 & CANUCS & S & S+BB & 42092 & UNCOVER & S & S+BB \\
1057589 & JADES & S & S+BB & 4200577 & CANUCS & S & S+BB & 42557 & UNCOVER & S & S+BB \\
1057598 & JADES & S & S+BB & 4200612 & CANUCS & S & S+BB & 42812 & UNCOVER & S & S+A+BB \\
1058108 & JADES & S+A & S+BB & 4200624 & CANUCS & S & -- & 43067 & UNCOVER & S+BB & S \\
1058881 & JADES & S+A & S & 4200831 & CANUCS & S & -- & 43068 & UNCOVER & S+BB & S+A \\
1059160 & JADES & S & S+BB & 4200847 & CANUCS & S & -- & 43070 & UNCOVER & S & S+BB \\
1061503 & JADES & S+BB & S & 4202090 & CANUCS & S & -- & 43302 & UNCOVER & S & S+BB \\
1064563 & JADES & S+BB & S+A & 4204805 & CANUCS & S & S+BB & 44373 & UNCOVER & S & S+BB \\
1065818 & JADES & S & S+BB & 4205805 & CANUCS & S & S+BB & 44638 & UNCOVER & S & S+BB \\
1066712 & JADES & S+BB & S+A & 4206618 & CANUCS & S & S+BB & 45051 & UNCOVER & S & S+BB \\
1068716 & JADES & S+BB & S & 4206951 & CANUCS & S+BB & S & 45370 & UNCOVER & S+BB & S \\
1073757 & JADES & S+BB & S & 4211284 & CANUCS & S & -- & 45373 & UNCOVER & S+A & S \\
1073778 & JADES & S+BB & S & 4211309 & CANUCS & S & -- & 45398 & UNCOVER & S+A+BB & S+BB \\
1075109 & JADES & S+BB & S & 4214634 & CANUCS & S & -- & 46367 & UNCOVER & S+A+BB & S+BB \\
1078966 & JADES & S+BB & S+A & 4215517 & CANUCS & S & -- & 46436 & UNCOVER & S+A+BB & S+BB \\
1080312 & JADES & S+BB & S & 4217033 & CANUCS & S & -- & 46578 & UNCOVER & S & S+BB \\
1082239 & JADES & S+BB & S & 4222009 & CANUCS & S & S+BB & 46590 & UNCOVER & S & S+BB \\
1115091 & JADES & S & S+BB & 9395 & UNCOVER & S & S+BB & 46940 & UNCOVER & S+BB & S \\
1121745 & JADES & S+A & S+BB & 10137 & UNCOVER & S & S+BB & 46948 & UNCOVER & S & S+BB \\
1177936 & JADES & S & S+BB & 10155 & UNCOVER & S+BB & S & 47874 & UNCOVER & S+A & S+BB \\
1183832 & JADES & S & S+BB & 13106 & UNCOVER & S & S+BB & 48105 & UNCOVER & S+A & S+A+BB \\
3200189 & CANUCS & S+A & S+A+BB & 13294 & UNCOVER & S+A & S+BB & 48116 & UNCOVER & S+A & S+A+BB \\
3200220 & CANUCS & S+BB & S+A+BB & 14207 & UNCOVER & S+BB & S & 49708 & UNCOVER & S & S+BB \\
3200297 & CANUCS & S & S+BB & 14701 & UNCOVER & S+A & S & 50310 & UNCOVER & S+BB & S \\
3200446 & CANUCS & S+A+BB & S & 14703 & UNCOVER & S+BB & S & 50973 & UNCOVER & S & S+A+BB \\
3200486 & CANUCS & S+BB & S & 15230 & UNCOVER & S+BB & S+A+BB & 50996 & UNCOVER & S & S+BB \\
3200497 & CANUCS & S+BB & S & 16274 & UNCOVER & S+BB & S+A+BB & 51663 & UNCOVER & S & S+BB \\
3200782 & CANUCS & S+A & S+A+BB & 16818 & UNCOVER & S+BB & S & 52720 & UNCOVER & S+BB & S+A \\
3201055 & CANUCS & S & S+A & 17181 & UNCOVER & S & S+BB & 53161 & UNCOVER & S & S+BB \\
3201179 & CANUCS & S+A+BB & S+A & 17868 & UNCOVER & S & S+BB & 53210 & UNCOVER & S & S+BB \\
3201190 & CANUCS & S+A+BB & S+A & 19249 & UNCOVER & S+BB & S+A+BB & 53239 & UNCOVER & S & S+BB \\
3201255 & CANUCS & S+BB & S & 20222 & UNCOVER & S+A+BB & S+A & 53409 & UNCOVER & S & S+BB \\
3201448 & CANUCS & S+A+BB & S+BB & 20697 & UNCOVER & S+A+BB & S+BB & 56412 & UNCOVER & S & S+BB \\
3201551 & CANUCS & S+BB & S+A+BB & 20699 & UNCOVER & S+A & S+BB & 57249 & UNCOVER & S & S+A \\
3207194 & CANUCS & S & S+BB & 21762 & UNCOVER & S & S+BB & 57250 & UNCOVER & S & S+BB \\
3207939 & CANUCS & S & S+BB & 23515 & UNCOVER & S & S+BB & 57618 & UNCOVER & S+BB & S \\
3207940 & CANUCS & S & S+BB & 23699 & UNCOVER & S & S+BB & 61827 & UNCOVER & S+BB & S \\
3208094 & CANUCS & S & S+BB & 23713 & UNCOVER & S+BB & S & 62921 & UNCOVER & S+BB & S \\
3208596 & CANUCS & S & S+BB & 24453 & UNCOVER & S+A+BB & S+BB & 68318 & UNCOVER & S & S+BB \\
3210799 & CANUCS & S & S+BB & 24865 & UNCOVER & S+A+BB & S+BB & 69177 & UNCOVER & S & S+BB \\
3211073 & CANUCS & S & S+BB & 24866 & UNCOVER & S+A+BB & S+BB &  &  &  &  \\

\end{longtable}
\tablefoot{S: stellar component; A: AGN component; BB: blackbody component. -- indicates that no second valid model is available.}
\par
\endgroup

\begin{table}[]
    \centering
    \caption{Photometrically selected tLRD candidates with DJA PRISM counterparts.}
    \begin{tabular}{c|c|c} 
        Phot ID&FIELD&DJA ID\\ \hline
         48116&UNCOVER&12542  \\ 
         13106&UNCOVER&13106 \\
         57618&UNCOVER&57618 \\
         23515&UNCOVER&12524 \\
         46948&UNCOVER&11543 \\
         50966&UNCOVER&38607 \\
         23699&UNCOVER&12697 \\
         45398&UNCOVER&39351 \\
         46940&UNCOVER&10850 \\
         1006179&JADES&6179 \\
         1008727&JADES&8727 \\
         1013089&JADES&27058 \\
         1019715&JADES&19175 \\
         1031992&JADES&29023 \\
         1068716&JADES&68716 \\
         1115091&JADES&7983 \\
         \hline
    \end{tabular}
    \label{tab:phot_dja}
    \tablefoot{DJA PRISM counterparts were identified within a matching radius of 0.2\arcsec.}
\end{table}
%

\end{document}